\documentclass[aps,prd,twocolumn,superscriptaddress,nofootinbib,longbibliography]{revtex4-2}

\usepackage{amsmath,amssymb}
\usepackage{graphicx}
\usepackage{xcolor}
\usepackage[colorlinks=true,linkcolor=black,citecolor=black,urlcolor=black]{hyperref}
\usepackage{orcidlink}

\begin{document}

\title{Acoustic Charged Black Holes in an ABG Spacetime: Energy Conditions, Thermodynamics, and Topological Properties}

 \author{Leonardo Balart\orcidlink{0000-0002-2425-4369}}
    \email{leonardo.balart@ufrontera.cl}
    \affiliation{Departamento de Ciencias Físicas, Facultad de Ingeniería y Ciencias, Universidad de La Frontera, Casilla 54-D Temuco, Chile}
    
    \author{Simon Fonseca\orcidlink{0009-0002-9483-0082}}
    \email{sfonsecah@usm.cl}
    \affiliation{Departamento de F\'{i}sica, Universidad Santa María, Avenida España 1680, Casilla 110-V, Valpara\'{i}so, Chile}
    
    \author{Carlos E. Romero-Figueroa\orcidlink{0000-0001-5548-7766}}
    \email{carlosed.romero@correo.nucleares.unam.mx}
    \affiliation{Instituto de Ciencias Nucleares, Universidad Nacional Aut\'{o}noma de M\'{e}xico (UNAM), Mexico City, Mexico}
    
    \author{Francisco Tello-Ortiz\orcidlink{0000-0002-7104-5746
    }}
    \email{francisco.tello@ufrontera.cl}
    \affiliation{Departamento de Ciencias Físicas, Facultad de Ingeniería y Ciencias, Universidad de La Frontera, Casilla 54-D Temuco, Chile}
    
    \author{J. R. Villanueva\orcidlink{0000-0002-6726-492X}}
    \email{jose.villanueva@uv.cl}
    \affiliation{Instituto de F\'{i}sica y Astronom\'{i}a, Universidad de Valpara\'{i}so, Avenida Gran Breta\~na 1111, Valpara\'{i}so, Chile}

\begin{abstract}
{We construct acoustic charged black holes by embedding a relativistic superfluid flow in the regular Ay\'on-Beato--Garc\'{\i}a spacetime and study their horizon structure, the energy conditions of the effective source of the acoustic geometry, and their thermodynamics. The acoustic metric inherits the regular de Sitter core of the background, although the flow itself is not hydrodynamically regular at the center. Using an exact root-counting method based on Sturm sequences, we map the regions of the charge--tuning-parameter plane where the effective source satisfies the weak and dominant energy conditions on the whole domain where the flow is defined. In a broad region the acoustic flow restores the dominant energy condition that the background violates asymptotically, whereas the conditions fail for every tuning parameter on Schwarzschild and horizonless Reissner--Nordstr\"om backgrounds. For the outer acoustic horizon we obtain the acoustic Hawking temperature, the mass representation of the fundamental relation, a Komar--Smarr relation, and the geometrothermodynamic curvature, whose singularities follow the divergences of the response functions with tuning-independent critical exponents and amplitudes that grow with the tuning parameter. Treating the acoustic horizons as topological defects of a generalized free energy built with the acoustic Hawking temperature, we show that charged configurations share the topological class of the Reissner--Nordstr\"om black hole, the neutral limit falls into the Schwarzschild class, and the tuning parameter selects the flow that maximizes the temperature of stable acoustic horizons.}
\end{abstract}


\maketitle

\section{Introduction}
\label{sec:intro}

Acoustic black holes were proposed by W. G. Unruh as an analogue of astrophysical black holes~\cite{Unruh:1980cg}. The acoustic black hole model consists of a converging fluid flow that gets to move faster than the local speed of sound waves. The analog of the event horizon in this case is where the speed of flow is equal to the speed of sound waves. In general, in these works a flat spacetime is used as a background for the fluid flow. Although they are not solutions of the Einstein field equations, analogue models of gravity exhibit all the characteristics of their general relativistic counterparts. This has garnered considerable interest in analogue models of gravity, as they offer a bridge between cosmological phenomena and reproducible laboratory conditions.

For this reason, experimental setups are in development to obtain insights into various general relativity occurrences such as Hawking radiation~\cite{Hawking:1974rv}, wave propagation, scattering, and the Penrose process~\cite{Solnyshkov:2019}, among others. In the domain of acoustic black hole models, many different setups have emerged over time, with recent examples from just the last five years, including proposals involving reactive molecules~\cite{Zhang:2023}, deformed graphene membranes~\cite{Morresi:2020}, and two-dimensional black phosphorous~\cite{Liu:2020}. More specifically, acoustic experimental models of different natures have been developed from Bose-Einstein condensates~\cite{Garay:1999sk,Barcelo:2001ca,Fedichev:2003id,Visser:2004zs}, Helium-3 superfluids~\cite{Volovik:2002ci,Jacobson:1998ms}, abelian Higgs models~\cite{Ge:2010eu,Anacleto:2010cr,Anacleto:2011bv}, supercurrent tunneling by Josephson effect~\cite{Ge:2010wx}, one-dimensional ion rings~\cite{Giovanazzi:2004zv}, black D3-branes in type IIB string theory~\cite{Yu:2017bnv}, light condensates~\cite{Liao:2019} and type-II Weyl fermions~\cite{Volovik:2016kid}. Some of these ideas have been brought to a real lab and successfully returned valuable insights on black hole physics. The most recent outside the field of sonic black holes being light pulses in non-linear fiber optics~\cite{Drori:2018ivu} and reaction-diffusion waves modeling gravitational lensing~\cite{CohenCobos:2024}. On the other hand, acoustic black holes have been directly created in Bose-Einstein condensates~\cite{Lahav:2009wx}, which has been used to observe Hawking radiation effects~\cite{MunozdeNova:2018fxv,Kolobov:2019qfs}, and exciton-polariton condensates~\cite{Nguyen:2015}. Furthermore, black hole properties have been observed and measured in fluid systems such as water tanks~\cite{Rousseaux:2007is}.

In Ref.~\cite{Ge:2019our}, a class of acoustic solutions was obtained considering the relativistic theories of Gross-Pitaevskii~\cite{Gross:1961,Pitaevskii:1961} and Yang-Mills in a general curved spacetime background. Based on the results presented in this paper, some characteristics of acoustic black holes were studied considering as background a Schwarzschild spacetime in Ref.~\cite{Guo:2020blq}, a Reissner-Nordstr\"om spacetime in Ref.~\cite{Ling:2021vgk}, a Lense-Thirring spacetime in Ref.~\cite{Vieira:2021ozg} and a black-bounce in Ref.~\cite{Pal:2022}{, while their geometry, quasibound states, gravitational lensing and greybody factors have been analyzed in Refs.~\cite{Wang:2020,Vieira:2021xqw,Qiao:2023,Ditta:2023,Kanzi:2023,Molla:2023}}. More recently, acoustic black hole solutions in a Kiselev spacetime were studied in Ref.~\cite{Santos:2025sun}. The island structure of an acoustic black hole in Schwarzschild spacetime was investigated in Ref.~\cite{Cheng:2025bnj}. An acoustic black hole in regular Hayward spacetime has also been constructed within the relativistic Gross-Pitaevskii framework~\cite{Hui:2026tsn}. Other studies have examined circular orbits and chaotic dynamics around slowly rotating, curved acoustic black holes~\cite{Singh:2024qfw}, mass accretion onto charged acoustic black holes~\cite{Mukherjee:2025gmr}, and acoustic black holes in an accelerated Schwarzschild spacetime~\cite{Lekbich:2025yni}.
In particular, a part of Ref.~\cite{Ling:2021vgk} has been devoted to the analysis of horizons. There it is shown that a charged acoustic black hole can have up to six horizons, which depend on three parameters, the mass of the black hole, the electric charge of the background metric and a tuning parameter. Of these horizons, one is called the optical horizon and the other the Cauchy horizon, which are equivalent to the external and internal horizons, respectively, of the background metric. Two other horizons lie within the Cauchy horizon, which is why they are destroyed, while the other two are outside the optical horizon, so they are considered physical. The extreme case is considered when these last two horizons coincide for a certain value of the tuning parameter.

Various black hole solutions have been obtained by coupling General Relativity with nonlinear electrodynamics models, which are considered a generalization of Maxwell model{~\cite{Bardeen:1968,AyonBeato:2000zs,Bronnikov:2022ofk,Lan:2023cvz,Canate:2023}}. Both the metric function and the curvature invariants of these solutions are characterized by not presenting singularities. In the case of purely electric solution, these models are rather described by Hamiltonian-like functions $H$ that depend on the invariant $P=P_{\mu\nu}P^{\mu\nu}$, $P$-framework, instead of Lagrangian-like functions which depend on the traditional invariant $F=F_{\mu\nu}F^{\mu\nu}$, $F$-framework~\cite{AyonBeato:1998ub,Bronnikov:2000vy}. Both frameworks are related by the so-called $FP$ duality~\cite{Salazar:1987}, where $H=2L_{F}F-L$ and $P_{\mu\nu}=L_{F}F_{\mu\nu}$. From the purely electric solution presented in Ref.~\cite{AyonBeato:1998ub}, others have been obtained, for example those of Refs.~\cite{AyonBeato:1999rg,Dymnikova:2004zc,Balart:2014jia,Balart:2014cga,Culetu:2015,Rodrigues:2017,Sajadi:2021}{, and their physical properties have been examined from several viewpoints~\cite{Asl:2021}}.

The energy conditions are requirements demanded from the momentum-energy tensor of a model that generates a gravitational field which are expressed through inequalities that satisfy such tensors{~\cite{Hawking:1973uf,Maeda:2018hqu}}. Some of these inequalities are known as: the weak energy condition (WEC) which guarantees that the energy density measured by any observer is non-negative; the dominant energy condition (DEC) implies both the WEC and that the speed of the energy density flow measured by any observer cannot exceed the speed of light; and the strong energy condition (SEC) implies attractive gravity. {Their role in the construction and classification of regular black holes has been discussed extensively~\cite{Maeda:2021jdc,Frolov:2016pav,Sebastiani:2022,Lan:2023,Toshmatov:2017kmw}.}

Motivated by the potential of regular black hole solutions as a scenario to study how energy conditions influence some properties of a system, we consider the analysis of acoustic black holes using regular spacetime solutions obtained with nonlinear electrodynamics as spacetime background.

{The paper is organized as follows. We first construct the acoustic black hole on the ABG background and analyze its horizon structure and regularity. We then study the energy conditions of the effective source of the acoustic geometry and compare them with those of the background. Next, we investigate the thermodynamics of the outer acoustic horizon, including its phase structure, the Smarr relation obtained from the Komar integral, and its thermodynamic topology. We then employ geometrothermodynamics (GTD) to examine the thermodynamic microstructure and critical behavior, and close with our conclusions. The derivation of the acoustic metric in a curved background is summarized in the Appendix.}

\section{Acoustic black holes with the ABG background}
\label{sec:acousticBH}

\subsection{Acoustic metric and regular background}
\label{subsec:metric}

{Following Ref.~\cite{Ge:2019our}, a relativistic superfluid described by the Gross--Pitaevskii theory~\cite{Gross:1961,Pitaevskii:1961} propagating on a static, spherically symmetric background with $-g_{tt}=g_{rr}^{-1}=f(r)=1-2m(r)/r$, where $m(r)$ is the mass function of the background, gives rise to phase fluctuations that propagate on an effective acoustic metric (see Appendix~\ref{app:acoustic} for the derivation).} The time velocity and radial velocity of the fluid, normalized so that $v_{\mu}v^{\mu}=-1$, are respectively
\begin{equation}
v_{t}=\sqrt{\left(1-\frac{2m(r)}{r}\right)\left[1+\zeta\,\frac{2m(r)}{r}\left(1-\frac{2m(r)}{r}\right)\right]},
\label{eq:vt}
\end{equation}
\begin{equation}
v_{r}=\sqrt{\frac{2m(r)}{r}\,\zeta}\quad\text{or}\quad v^{r}=\left(1-\frac{2m(r)}{r}\right)\sqrt{\frac{2m(r)}{r}\,\zeta}.
\label{eq:vr}
\end{equation}
The parameter $\zeta\geq0$ is known as the tuning parameter~\cite{Guo:2020blq}. Ref.~\cite{Ling:2021vgk} further requires $\zeta\geq1$, so that $v_{r}$ is not smaller than the escape velocity $\sqrt{2m(r)/r}$. The resulting acoustic line element is
\begin{equation}
ds_{ac}^{2}=-F(r)dt^{2}+\frac{1}{F(r)}dr^{2}+r^{2}\left(d\vartheta^{2}+\sin^{2}\vartheta\, d\phi^{2}\right),
\label{eq:acmetric}
\end{equation}
where the acoustic metric function is given by
\begin{equation}
\begin{split}
F(r)&=-(1-v_{r}v^{r})g_{tt}\\
&=\left[1-\zeta\,\frac{2m(r)}{r}\left(1-\frac{2m(r)}{r}\right)\right]\left(1-\frac{2m(r)}{r}\right).
\end{split}
\label{eq:Fgeneral}
\end{equation}
In the limit $\zeta\to0$ one gets $F(r)=f(r)$.

In this article, we consider the regular black hole solution provided in Ref.~\cite{AyonBeato:1998ub} as a spacetime background. This background metric is given by the following expression
\begin{equation}
ds_{b}^{2}=-f(r)dt^{2}+f^{-1}(r)dr^{2}+r^{2}\left(d\vartheta^{2}+\sin^{2}\vartheta\, d\phi^{2}\right),
\label{eq:ABGmetric}
\end{equation}
where
\begin{equation}
f(r)=1-\frac{2Mr^{2}}{(r^{2}+q^{2})^{3/2}}+\frac{q^{2}r^{2}}{(r^{2}+q^{2})^{2}}.
\label{eq:fABG}
\end{equation}
When the electric charge is $q_{\mathrm{ext}}=0.6342M$ one obtains the extremal solution.

\subsection{Horizon structure}
\label{subsec:horizons}

\begin{figure}[t]
\centering
\includegraphics[width=\columnwidth]{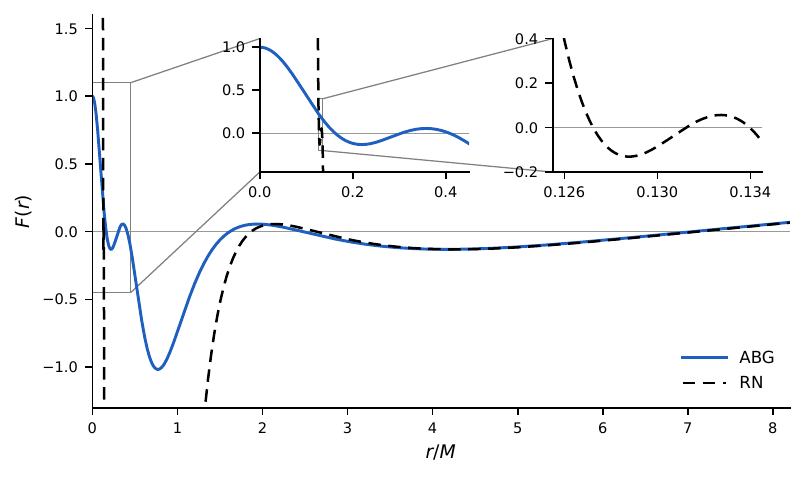}
\caption{Comparison between the metric functions of acoustic black holes considering different backgrounds. The first inset expands the range near the origin, and the second magnifies the three innermost Reissner-Nordstr\"om horizons. The blue and dashed black curves represent the ABG and Reissner-Nordstr\"om backgrounds, respectively. In both cases the parameters are chosen as $M=1$, $q=0.5$ and $\zeta=5$.}
\label{fig:F}
\end{figure}

\begin{figure}[t]
\centering
\includegraphics[width=0.9\columnwidth]{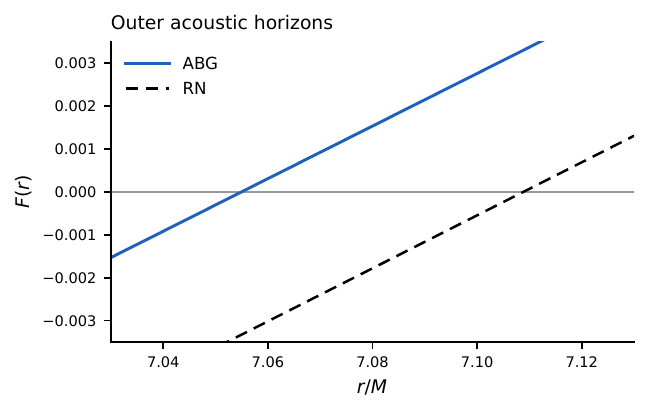}
\caption{Acoustic metric functions with the ABG (blue) and Reissner-Nordstr\"om (dashed black) backgrounds. The roots that represent the outer acoustic horizons of the acoustic black holes studied are represented for $M=1$, $q=0.5$ and $\zeta=5$.}
\label{fig:outer}
\end{figure}

\begin{figure}[t]
\centering
\includegraphics[width=0.9\columnwidth]{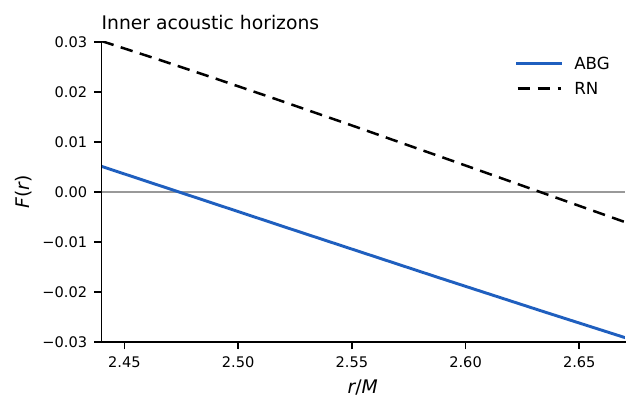}
\caption{In the range shown, the roots represent the inner acoustic horizons of the acoustic black holes being studied for $M=1$, $q=0.5$, and $\zeta=5$. The blue and dashed black curves correspond to the ABG and Reissner-Nordstr\"om backgrounds, respectively.}
\label{fig:inner}
\end{figure}

By substituting the metric function~\eqref{eq:fABG} into Eq.~\eqref{eq:Fgeneral} and considering the line element~\eqref{eq:acmetric}, we obtain
\begin{equation}
\begin{split}
F(r)=&\left[1-\zeta\left(\frac{2Mr^{2}}{(r^{2}+q^{2})^{3/2}}-\frac{q^{2}r^{2}}{(r^{2}+q^{2})^{2}}\right)\right.\\
&\left.\times\left(1-\frac{2Mr^{2}}{(r^{2}+q^{2})^{3/2}}+\frac{q^{2}r^{2}}{(r^{2}+q^{2})^{2}}\right)\right]\\
&\times\left(1-\frac{2Mr^{2}}{(r^{2}+q^{2})^{3/2}}+\frac{q^{2}r^{2}}{(r^{2}+q^{2})^{2}}\right).
\end{split}
\label{eq:FABG}
\end{equation}
Similar to the case outlined in Ref.~\cite{Ling:2021vgk}, which refers to an acoustic charged black hole where the Reissner-Nordstr\"om solution is used as spacetime background, if we examine the roots obtained from $F(r)=0$, we find that the solutions~\eqref{eq:FABG} also exhibit up to six horizons, dependent on $M$, $q$ and $\zeta$. Likewise, following the terminology of Ref.~\cite{Ling:2021vgk}, there are two horizons, namely the Cauchy horizon and the optical horizon, whose values coincide with the internal and external horizons of the black hole solution considered as the spacetime background. Two horizons also appear that are destroyed as they are located within the Cauchy horizon, and two other horizons that, being located outside the optical horizon, are considered to be physical and are called inner and outer acoustic horizons. The acoustic metric function~\eqref{eq:FABG}, along with the case in which the Reissner-Nordstr\"om acoustic solution is considered, is represented in Fig.~\ref{fig:F}. The horizons correspond to the zeros of each function. In the magnification shown in Fig.~\ref{fig:outer}, the zeros of the acoustic metric function that represent the outer acoustic horizons are displayed, for the same values that are indicated in the caption. The inner acoustic horizons are displayed in the magnification shown in Fig.~\ref{fig:inner}.

The extremal case, which is defined by the coincidence of the acoustic horizons, occurs when $\zeta=4$ in our background, as in the case of an acoustic black hole in a Reissner-Nordstr\"om background. This holds for any background, since the acoustic horizons are given by $f=\frac{1}{2}\left(1\pm\sqrt{1-4/\zeta}\right)$, which is real only if $\zeta\geq4$. We also note that, in the formal limit $\zeta\to0$, $F\to f$, and the background black hole is recovered.

\begin{figure}[t]
\centering
\includegraphics[width=0.9\columnwidth]{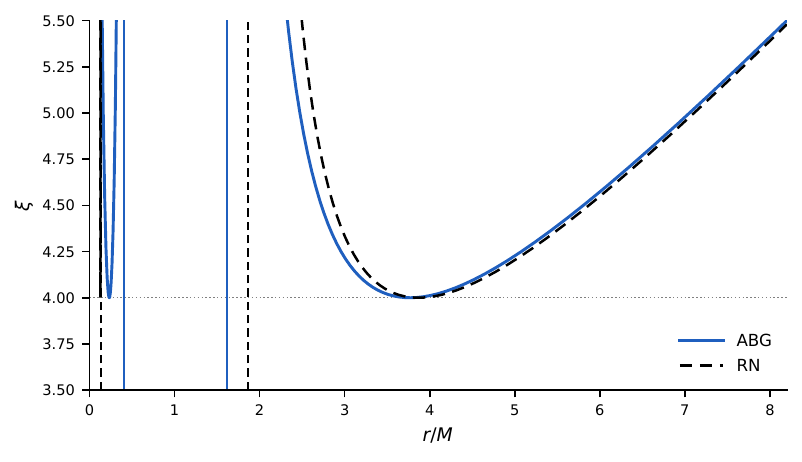}
\caption{The optical, Cauchy and acoustic event horizons of Eq.~\eqref{eq:FABG} (blue) and of the Reissner-Nordstr\"om case (dashed black) as a function of $\zeta$. The number and positions of the solutions of $F(r)=0$ depend strongly on $\zeta$. For $\zeta>4$, we have 4 acoustic solutions and 2 independent optical solutions, while in the extreme case $\zeta=4$, each pair of acoustic horizons coincide on the same point. For this image we set $M=1$ and $q=0.5$.}
\label{fig:horizons}
\end{figure}

\begin{figure}[t]
\centering
\includegraphics[width=0.9\columnwidth]{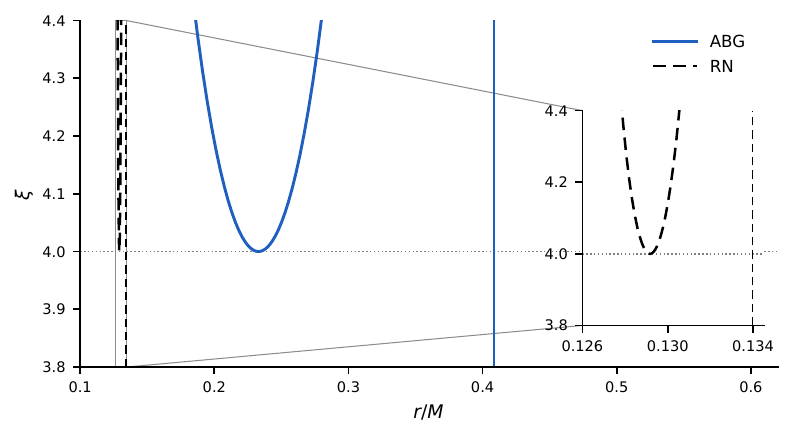}
\caption{Enlargement of Fig.~\ref{fig:horizons} for the Cauchy root and the first two acoustic horizons on a small range of $r$, for the ABG (blue) and Reissner-Nordstr\"om (dashed black) backgrounds. The inset magnifies the Reissner-Nordstr\"om case. Each model follows the same pattern on different positions.}
\label{fig:horizonszoom}
\end{figure}

Figure~\ref{fig:horizons} depicts the zeros of the metric function in terms of the parameter $\zeta$. The vertical lines represent the Cauchy and optical horizons. Note that the inner acoustic horizon approaches the optical horizon as $\zeta\to\infty$. An enlargement for the Cauchy root and the first two acoustic zeros is shown in Fig.~\ref{fig:horizonszoom}.

\subsection{Geometric regularity and hydrodynamic non-regularity}
\label{subsec:regularity}

For $\zeta\geq4$, numerical results show that the Ricci and Kretschmann scalars of the ABG acoustic black hole solution are regular for all $r$. In particular, as $r\to0$, we obtain
\begin{equation}
{\begin{split}R\to&\;\frac{12(1+\zeta)(2M-q)}{q^{3}}\\&-\frac{30\left[8\zeta M^{2}-(5\zeta-3)Mq-2q^{2}\right]r^{2}}{q^{6}}+\mathcal{O}(r^{4}),\end{split}}
\label{eq:Ricci0}
\end{equation}
\begin{equation}
{\begin{split}K\to&\;\frac{24(1+\zeta)^{2}(2M-q)^{2}}{q^{6}}-\frac{120(1+\zeta)(2M-q)}{q^{9}}\\&\times\left[8\zeta M^{2}-(5\zeta-3)Mq-2q^{2}\right]r^{2}+\mathcal{O}(r^{4}).\end{split}}
\label{eq:Kretsch0}
\end{equation}
{The leading terms coincide with those of a de Sitter core whose effective curvature scale is set by $(1+\zeta)(2M-q)/q^{3}$.}

For acoustic regularity, it is required that the density of the background fluid must be regular. In particular, we can show that for the background under consideration, the condition $\rho_{0}\to0$ is not satisfied as $r\to0$. To demonstrate this, let us consider the continuity equation~\eqref{eq:continuity}, from which we obtain
\begin{equation}
r^{2}f(r)\rho_{0}v_{r}=C,
\label{eq:continuityABG}
\end{equation}
where $f(r)$ is the metric function of the background and $C$ is a constant. Taking $v_{r}$ as given by Eq.~\eqref{eq:vr}, we find that for the ABG background (and, in general, for those with a de Sitter center), $f(r)\sim1$ and $v_{r}\sim r$ and therefore $\rho_{0}\sim1/r^{3}$ as $r\to0$. Thus, we show that a regular acoustic black hole, from a hydrodynamic perspective, is not obtained for the regular black holes under consideration.

It should be noted that constructing an acoustic black hole using a regular black hole as a background allows us to study the effect of geometric regularity on its acoustic counterpart, regardless of whether a corresponding hydrodynamically regular realization exists. In this way, a criterion for comparison is established. Specifically, the results obtained using Ling's prescription~\cite{Ling:2021vgk} for the regular black holes considered (horizon structure and thermodynamics) are properties of the effective geometry. When models incorporating both geometric and hydrodynamic regularity become available, our results will help to distinguish which features of the acoustic physics arise from geometric regularization and which depend on hydrodynamic regularity conditions.

\section{Energy conditions of the effective acoustic source}
\label{sec:EC}

\subsection{Energy conditions and the effective energy-momentum tensor}
\label{subsec:ECgeneral}

In this paper we study if, where and how both a spacetime with a nonlinear electrodynamics source and the effective source of the acoustic geometry comply or fail to comply with the energy conditions. If $T^{\mu\nu}$ is an energy-momentum tensor and $t^{\mu}$ and $k^{\mu}$ are arbitrary timelike and null vectors, respectively, then the null energy condition (NEC) requires that $T_{\mu\nu}k^{\mu}k^{\nu}\geq0$ and the WEC is expressed by the inequality
\begin{equation}
T_{\mu\nu}t^{\mu}t^{\nu}\geq0.
\label{eq:WEC}
\end{equation}
Meanwhile, the DEC includes the previous inequality and the following
\begin{equation}
T_{\mu\nu}T^{\nu}{}_{\lambda}t^{\mu}t^{\lambda}\leq0,
\label{eq:DEC}
\end{equation}
requiring that the energy flux measured by any observer is causal. Finally, the SEC requires that $\left(T_{\mu\nu}-\frac{1}{2}Tg_{\mu\nu}\right)t^{\mu}t^{\nu}\geq0$.

In order to study how these conditions are satisfied or violated we adopt the following form of a static line element with spherical symmetry
\begin{equation}
\begin{split}
ds^{2}=&-\left(1-\frac{2m(r)}{r}\right)dt^{2}+\left(1-\frac{2m(r)}{r}\right)^{-1}dr^{2}\\
&+r^{2}\left(d\vartheta^{2}+\sin^{2}\vartheta\, d\phi^{2}\right),
\end{split}
\label{eq:mlineelement}
\end{equation}
where $m(r)$ is the mass function, which depends on the mass $M$, the electric charge $q$ and the radial coordinate $r$. Then, we can compute the components of the Einstein tensor $G^{0}{}_{0}=G^{1}{}_{1}$ and $G^{2}{}_{2}=G^{3}{}_{3}$ and through Einstein equations obtain
\begin{equation}
\begin{split}
&T^{0}{}_{0}=T^{1}{}_{1}=-\frac{2}{8\pi r^{2}}\frac{dm(r)}{dr},\\
&T^{2}{}_{2}=T^{3}{}_{3}=-\frac{1}{8\pi r}\frac{d^{2}m(r)}{dr^{2}}.
\end{split}
\label{eq:Tmunu}
\end{equation}
Thus the WEC, or the inequality~\eqref{eq:WEC}, takes the form
\begin{equation}
\frac{1}{r^{2}}\frac{dm(r)}{dr}\geq0
\label{eq:WEC1}
\end{equation}
and
\begin{equation}
\frac{2}{r}\frac{dm(r)}{dr}-\frac{d^{2}m(r)}{dr^{2}}\geq0.
\label{eq:WEC2}
\end{equation}
For its part, the DEC requires that the last two inequalities be satisfied along with the inequality
\begin{equation}
\frac{2}{r}\frac{dm(r)}{dr}+\frac{d^{2}m(r)}{dr^{2}}\geq0.
\label{eq:DEC2}
\end{equation}
Finally, the NEC reduces to inequality~\eqref{eq:WEC2} alone, and the SEC to inequality~\eqref{eq:WEC2} together with $-d^{2}m/dr^{2}\geq0$. Since the $(t,r)$ block of $T^{\mu}{}_{\nu}$ is proportional to the identity, these inequalities will also hold inside a horizon, where $t$ and $r$ exchange their causal character.

For subsequent analysis, we define the following functions
\begin{align}
H_{1}(r)&\equiv\frac{1}{r^{2}}\frac{dm(r)}{dr},\label{eq:H1def}\\
H_{2}(r)&\equiv\frac{2}{r}\frac{dm(r)}{dr}-\frac{d^{2}m(r)}{dr^{2}},\label{eq:H2def}\\
H_{3}(r)&\equiv\frac{2}{r}\frac{dm(r)}{dr}+\frac{d^{2}m(r)}{dr^{2}}.\label{eq:H3def}
\end{align}
The acoustic line element~\eqref{eq:acmetric} has the form~\eqref{eq:mlineelement} with $F(r)=1-2m_{ac}(r)/r$. Following the idea of an analogue energy-momentum tensor~\cite{Lan:2022}, and the treatment of the canonical acoustic black hole as a general-relativistic geometry in Ref.~\cite{Canate:2021}, we define the effective energy-momentum tensor of the acoustic geometry as
\begin{equation}
\mathcal{T}^{\mu}{}_{\nu}\equiv\frac{1}{8\pi}\,\mathcal{G}^{\mu}{}_{\nu}\left[ds_{ac}^{2}\right],
\label{eq:Teff}
\end{equation}
where $\mathcal{G}^{\mu}{}_{\nu}$ is the Einstein tensor of the line element~\eqref{eq:acmetric}. Equation~\eqref{eq:Fgeneral} gives
\begin{equation}
m_{ac}(r)=m(r)\left[1+\zeta f(r)^{2}\right],
\label{eq:mac}
\end{equation}
so that $m_{ac}=m$ on the horizons of the background ($f=0$) and $m_{ac}\to(1+\zeta)M$ as $r\to\infty$. From Eq.~\eqref{eq:Tmunu}, we obtain that the tensor has the form of an anisotropic fluid
\begin{equation}
\begin{split}
&\mathcal{T}^{\mu}{}_{\nu}=\mathrm{diag}\left(-\rho_{ac},-\rho_{ac},p_{ac},p_{ac}\right),\\
&\rho_{ac}=\frac{m'_{ac}}{4\pi r^{2}},\qquad p_{ac}=-\frac{m''_{ac}}{8\pi r},
\end{split}
\label{eq:Teffdiag}
\end{equation}
and that its energy conditions are given by $H_{i}^{ac}\equiv H_{i}[m_{ac}]$ of Eqs.~\eqref{eq:H1def}--\eqref{eq:H3def} evaluated on $m_{ac}$. Because they are linear with respect to the mass function, they can be split into background and flow,
\begin{equation}
H_{i}^{ac}=H_{i}[m]+\zeta H_{i}[\mu],\qquad \mu(r)\equiv m(r)f(r)^{2}.
\label{eq:Hsplit}
\end{equation}
We can also obtain two identities for any background. First, considering a zero $r_{h}$ of $f$ we get $m_{ac}=m$, $m'_{ac}=m'$ and $m''_{ac}=m''+\zeta r_{h}f'(r_{h})^{2}$, then
\begin{equation}
\begin{split}
&H_{1}^{ac}(r_{h})=H_{1}(r_{h}),\quad H_{2}^{ac}(r_{h})=H_{2}(r_{h})-4\zeta r_{h}\kappa^{2},\\
&H_{3}^{ac}(r_{h})=H_{3}(r_{h})+4\zeta r_{h}\kappa^{2},
\end{split}
\label{eq:identity1}
\end{equation}
where $\kappa=f'(r_{h})/2$ is the surface gravity of the background horizon. Hence for $H_{2}$, the acoustic flow will reduce it at a non-degenerate horizon and the NEC at the optical horizon will require that $\zeta\leq H_{2}(r_{h})/(4r_{h}\kappa^{2})$. For the second identity, at a point where $m=0$ (so that $f=1$ and the flow velocity~\eqref{eq:vr} vanishes), we get instead
\begin{equation}
H_{3}^{ac}=(1+\zeta)H_{3}-\frac{8\zeta m'^{2}}{r}.
\label{eq:identity2}
\end{equation}

It is worth clarifying that the tensor~\eqref{eq:Teff} is the effective source of the acoustic geometry, that is, the matter content required to produce $ds_{ac}^{2}$, which does not need to coincide with the energy-momentum tensor of the superfluid. Therefore, its energy conditions do not say whether the fluid has a negative energy density; they instead determine whether the effective spacetime experienced by the phonons admits a source compatible with the energy conditions of General Relativity.

\subsection{Energy conditions of the ABG background}
\label{subsec:ECABG}

For $q\leq q_{\mathrm{ext}}$, the ABG background satisfies the WEC in all space but does not satisfy the DEC in an unbounded region. Specifically, it does not satisfy the inequality~\eqref{eq:DEC2} within this region. In this case, to analyze the conditions that this solution satisfies and the range in which it does so, it is convenient to consider the definitions given by Eqs.~\eqref{eq:H1def}--\eqref{eq:H3def}. Then for this solution, we have
\begin{equation}
H_{1}(r)=\frac{q^{2}\left(6M\sqrt{q^{2}+r^{2}}-3q^{2}+r^{2}\right)}{2\left(q^{2}+r^{2}\right)^{3}}>0.
\label{eq:H1ABG}
\end{equation}
This result follows by noting that $6M\sqrt{q^{2}+r^{2}}-3q^{2}+r^{2}>0$ for all $r$ when $q\leq q_{\mathrm{ext}}$. Likewise, the second inequality is also satisfied, as can be seen in the following relation
\begin{equation}
H_{2}(r)=\frac{q^{2}r^{3}\left(15M\sqrt{q^{2}+r^{2}}-10q^{2}+2r^{2}\right)}{\left(q^{2}+r^{2}\right)^{4}}>0,
\label{eq:H2ABG}
\end{equation}
since it also holds that $15M\sqrt{q^{2}+r^{2}}-10q^{2}+2r^{2}>0$ for all $r$ when $q<3M/2$, and, in particular, when $q\leq q_{\mathrm{ext}}$. Computing the remaining combination, we obtain
\begin{equation}
H_{3}(r)=\frac{3M\left(4q^{4}r-q^{2}r^{3}\right)}{\left(q^{2}+r^{2}\right)^{7/2}}+\frac{6q^{4}r\left(r^{2}-q^{2}\right)}{\left(q^{2}+r^{2}\right)^{4}}.
\label{eq:H3ABG}
\end{equation}
In the limit $r\to\infty$, we have
\begin{equation}
H_{3}(r)\to-\frac{3Mq^{2}}{r^{4}}+\frac{6q^{4}}{r^{5}}+\mathcal{O}\left(\frac{1}{r^{6}}\right),
\label{eq:H3ABGasym}
\end{equation}
which implies that the DEC is violated in the asymptotic region. Let $q_{0}=0.5727M$; then if $q<q_{0}$ one can conclude from numerical analysis that the DEC is not satisfied in the range $r_{*}<r<\infty$, where $r_{*}<r_{h}$ is the zero of $H_{3}$. If $q_{0}\leq q\leq q_{\mathrm{ext}}$, then the DEC does not hold for the range $r_{*}<r<\infty$, with $r_{*}\geq r_{h}$.

\subsection{Energy conditions of the acoustic geometry}
\label{subsec:ECacoustic}

Taking the equations of Sec.~\ref{subsec:ECgeneral} and applying them to the acoustic geometry~\eqref{eq:FABG}, we can compare it to the geometries built on Schwarzschild and Reissner-Nordstr\"om (RN) backgrounds~\cite{Guo:2020blq,Ling:2021vgk}.

The flow velocities described in Eqs.~\eqref{eq:vt} and~\eqref{eq:vr} are imposed from an ansatz, and they are real only where $m\geq0$ and $f\left[1+\zeta f(1-f)\right]\geq0$. We then evaluate the energy conditions for all $r\geq0$ on ABG backgrounds without horizons and with $q\leq2M$ (so that $m\geq0$), for $r\geq q^{2}/2M$ on horizonless RN backgrounds, and for $r\geq r_{h}$ on black-hole backgrounds, since $v_{t}$ becomes imaginary just inside the optical horizon~\cite{Ge:2019our}. Results for $r<r_{h}$ refer to a formal continuation of the acoustic metric.

For the ABG background, with $s\equiv\sqrt{r^{2}+q^{2}}$, the background density and tangential pressure and the flow mass function of Eq.~\eqref{eq:Hsplit} are
\begin{equation}
\rho=\frac{q^{2}\left(6Ms+r^{2}-3q^{2}\right)}{8\pi s^{6}},
\label{eq:rhoABG}
\end{equation}
\begin{equation}
\begin{split}
p_{\perp}=&\;\frac{1}{8\pi s^{8}}\left(-15Mr^{4}s+21Mr^{2}s^{3}-6Ms^{5}\right.\\
&\left.+12q^{2}r^{4}-14q^{2}r^{2}s^{2}+3q^{2}s^{4}\right),
\end{split}
\label{eq:pABG}
\end{equation}
\begin{equation}
\mu=\frac{r^{3}\left(2Ms-q^{2}\right)\left(s^{4}-2Mr^{2}s+q^{2}r^{2}\right)^{2}}{2s^{12}},
\label{eq:muABG}
\end{equation}
with $\rho_{ac}=\rho+\zeta\mu'/(4\pi r^{2})$ and $p_{ac}=p_{\perp}-\zeta\mu''/(8\pi r)$. We can then obtain four closed-form limits, described below.

(i) \textit{Large $r$.} The acoustic geometry approaches RN with mass $(1+\zeta)M$ and charge squared $(1+\zeta)q^{2}+8\zeta M^{2}$ (cf. Sec.~\ref{subsec:Komar}), and
\begin{equation}
H_{3}^{ac}\simeq\frac{M\left[8\zeta M^{2}+(5\zeta-3)q^{2}\right]}{r^{4}}+\frac{6q^{2}\left(6\zeta M^{2}+q^{2}\right)}{r^{5}},
\label{eq:H3aclarge}
\end{equation}
which is non-negative for $\zeta\geq3q^{2}/(8M^{2}+5q^{2})$, in particular for all $\zeta\geq3/5$. Since $H_{1}^{ac}$ and $H_{2}^{ac}$ are positive at large $r$ for every $\zeta>0$, for these values of $\zeta$ the acoustic geometry will satisfy the DEC asymptotically, unlike the ABG background [Eq.~\eqref{eq:H3ABGasym}].

(ii) \textit{Regular center.} Near $r=0$ the acoustic metric function behaves as
\begin{equation}
\begin{split}
&F(r)\simeq1-c\,r^{2}+d\,r^{4},\qquad c=\frac{(1+\zeta)(2M-q)}{q^{3}},\\
&d=\frac{8\zeta M^{2}-(5\zeta-3)Mq-2q^{2}}{q^{6}},
\end{split}
\label{eq:Fcenter}
\end{equation}
so that $m_{ac}\simeq(c\,r^{3}-d\,r^{5})/2$ and
\begin{equation}
H_{1}^{ac}\simeq\frac{3c}{2},\quad H_{2}^{ac}\simeq5d\,r^{3},\quad H_{3}^{ac}\simeq6c\,r,\quad -m''_{ac}\simeq-3c\,r.
\label{eq:Hcenter}
\end{equation}
We can then conclude that $H_{1}^{ac}$ and $H_{3}^{ac}$ are positive near the center if and only if $q<2M$, i.e. the core is de Sitter-like. In that case $-m''_{ac}<0$, so the SEC is violated at the core, as it is for the ABG background itself. The WEC holds at the core if and only if $d\geq0$, i.e. $q\leq q_{\mathrm{core}}(\zeta)\equiv\frac{1}{4}\left[-(5\zeta-3)+\sqrt{(5\zeta-3)^{2}+64\zeta}\right]M$. This charge goes from $1.586M$ at $\zeta=4$ to $8M/5$ as $\zeta\to\infty$. At $\zeta=0$ it reduces to $3M/2$, the charge below which $H_{2}$ of the ABG background is positive [Eq.~\eqref{eq:H2ABG}]. {In terms of these coefficients, the curvature invariants~\eqref{eq:Ricci0} and~\eqref{eq:Kretsch0} read $R\simeq12c-30d\,r^{2}$ and $K\simeq24c^{2}-120cd\,r^{2}$.}

(iii) \textit{Optical horizons.} From Eq.~\eqref{eq:identity1}, the NEC at a non-degenerate optical horizon requires that $\zeta\leq H_{2}(r_{h})/(4r_{h}\kappa^{2})$, and, as the background approaches extremality and $\kappa\to0$, this bound becomes weaker. For Schwarzschild ($H_{2}\equiv0$) the NEC is violated at the horizon for every $\zeta>0$. Explicitly,
\begin{equation}
\begin{split}
&H_{1}^{ac}=\frac{4\zeta M^{2}(r-2M)}{r^{5}},\qquad H_{2}^{ac}=\frac{8\zeta M^{2}(2r-5M)}{r^{4}},\\
&H_{3}^{ac}=\frac{8\zeta M^{3}}{r^{4}},
\end{split}
\label{eq:HSchw}
\end{equation}
so the NEC, and therefore the WEC and the DEC, fail in the shell $2M\leq r<5M/2$. For RN the horizon bound reads $\zeta\leq q^{2}/[2(M^{2}-q^{2})]$.

(iv) \textit{Vanishing flow.} For RN, $H_{3}\equiv0$, so Eq.~\eqref{eq:identity2} gives $H_{3}^{ac}<0$ near $r=q^{2}/2M$ for every $\zeta>0$ and $q>0$. For horizonless RN backgrounds this point lies in the domain where the flow is defined, so the DEC is violated there; while for RN black holes it lies inside the horizon, in the formal continuation of the acoustic metric.

For intermediate radial distances, we introduce a new variable, $u=q/\sqrt{r^{2}+q^{2}}\in(0,1]$, for which the ABG metric function becomes a polynomial, $f=1-(2M/q)\,u(1-u^{2})+u^{2}(1-u^{2})$. Each $H_{i}^{ac}$ then factorizes into a clearly positive factor times a polynomial $P_{i}(u)$ of degree at most 12, which is linear in $\zeta$ and whose coefficients are polynomials in $q/M$. Therefore, we are able to obtain exactly the sign of $H_{i}^{ac}$ within a radial interval by counting, through Sturm sequences, the real roots of $P_{i}$ within the corresponding $u$ interval. We apply a similar approach to RN by using the variable $x=1/r$. The critical charge values are identified where any $P_{i}$ exhibits either a double root, or a single root at $r=0$ or at $r\to\infty$. These critical points correspond to the real roots of the discriminant of $P_{i}$, or of its value at $r=0$ or of its leading coefficient.

\begin{figure*}[t]
\centering
\includegraphics[width=0.9\textwidth]{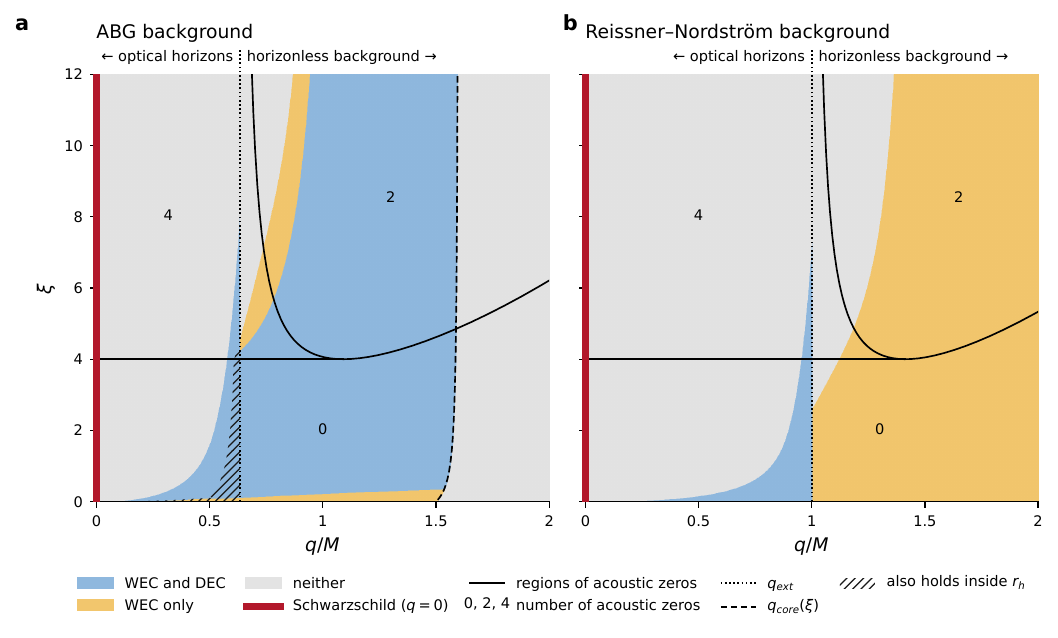}
\caption{Energy conditions for the effective source of the acoustic metric in the $(q/M,\zeta)$ plane, with (a) the ABG and (b) the Reissner-Nordstr\"om backgrounds. Blue: both the WEC and the DEC hold; amber: only the WEC holds; gray: neither. The dotted line $q=q_{\mathrm{ext}}$ separates backgrounds that contain a black hole (left), where the energy conditions are evaluated for $r\geq r_{h}$, from horizonless backgrounds (right), evaluated on the whole domain of the flow (all $r$ for ABG, $r\geq q^{2}/2M$ for Reissner-Nordstr\"om). Hatching marks black-hole backgrounds for which the condition shown in color also holds inside $r_{h}$, in the formal continuation of the acoustic metric. The numbers give the acoustic zeros, i.e. the zeros of $F$ with $f=f_{\pm}$, over all $r$, and the solid lines are the borders between these regions. For black-hole backgrounds with $\zeta>4$, two of the four acoustic zeros lie inside the Cauchy horizon and two outside the optical horizon. The dashed line in (a) is $q_{\mathrm{core}}(\zeta)$. The edge $q=0$ (red) is the Schwarzschild case, for which the NEC fails at every $\zeta>0$.}
\label{fig:EC}
\end{figure*}

Considering a background without optical horizons ($q>q_{\mathrm{ext}}$), we find a single region of the $(q/M,\zeta)$ plane where the effective source satisfies both the WEC and the DEC at every radius, including the regular center (blue in Fig.~\ref{fig:EC}a). This region is bounded at the bottom by the curve $\zeta=3q^{2}/(8M^{2}+5q^{2})$, obtained from Eq.~\eqref{eq:H3aclarge}, below which the DEC fails at large $r$ values and only the WEC holds. This curve starts from $\zeta_{\min}\equiv3q_{\mathrm{ext}}^{2}/(8M^{2}+5q_{\mathrm{ext}}^{2})\simeq0.1205$ at $q_{\mathrm{ext}}$ and goes to $\zeta\simeq0.3577$ at $q\simeq1.54M$, where it joins with $q_{\mathrm{core}}(\zeta)$. On the right, the region is bounded by $q_{\mathrm{core}}(\zeta)$, beyond which the WEC fails at the center, and since $q_{\mathrm{core}}$ stays between $1.54M$ and $8M/5$, the region is an almost vertical strip. On the other hand, its left edge is $q_{\mathrm{ext}}$ itself up to $\zeta=4.2417$, and grows with $\zeta$ beyond that value (Table~\ref{tab:horizonless}). Between $q_{\mathrm{ext}}$ and this left edge, the WEC still holds, but the DEC fails on a single bounded shell where $H_{3}^{ac}<0$, and for $\zeta>4.5839$ the WEC fails closer to $q_{\mathrm{ext}}$ as well.

Within this region, the number of acoustic horizons changes across a curve that has its lowest point at $q\simeq1.09M$ with $\zeta=4$, and rises in both directions (solid line in Fig.~\ref{fig:EC}a). Above this curve, we get only two acoustic horizons, while below it there are none for $q\gtrsim1.09M$ and four for smaller charges and $\zeta>4$, which, within the region, happens only close to its left edge and up to $\zeta\simeq5.70$.

By contrast, the horizonless RN acoustic geometry violates the DEC for every $\zeta>0$ [limit (iv)], even when only the region $r\geq q^{2}/2M$, where the flow is defined, is considered. This violation requires a point where $m=0$: the RN mass function vanishes at $r=q^{2}/2M$, whereas the ABG mass function is positive for every $r>0$ when $q<2M$. Moreover, near the de Sitter core of ABG, $H_{1}^{ac}$ and $H_{3}^{ac}$ are positive and $H_{2}^{ac}$ is non-negative for $q\leq q_{\mathrm{core}}$ [limit (ii)].

We finally consider backgrounds that do contain black holes ($q\leq q_{\mathrm{ext}}$), for which the energy conditions are evaluated outside the outer horizon. In this case, limit (iii) gives us an initial restriction based on a NEC violation condition. For a Schwarzschild background, the conditions fail for every $\zeta>0$ [Eq.~\eqref{eq:HSchw}]. For the RN and ABG backgrounds, both conditions hold for $r\geq r_{h}$ only above a certain charge which approaches extremality as $\zeta$ grows (blue regions left of $q_{\mathrm{ext}}$ in Fig.~\ref{fig:EC}). Exact values of these boundaries are listed in Table~\ref{tab:BHbackgrounds}. For RN and $\zeta\leq2$, this charge that defines the left edge coincides with the horizon bound $q^{2}\geq2\zeta M^{2}/(1+2\zeta)$ of limit (iii). In units of the extremal charge, the ABG region is wider than the RN one, and it continues up to $\zeta\simeq8.06$, while the RN region ends at $\zeta\simeq7.30$. On the other hand, if we also include the formal continuation inside the optical horizon, we find that the RN acoustic geometry violates the DEC for every $\zeta$ [limit (iv)], while for ABG both conditions still hold in a small region near extremality for $\zeta_{\min}<\zeta<4.2417$ (hatched in Fig.~\ref{fig:EC}a).

\begin{table}[t]
\caption{Ranges of the charge in which the effective source of the ABG acoustic geometry satisfies neither condition, only the WEC, or both the WEC and the DEC at every radius, for horizonless backgrounds ($q>q_{\mathrm{ext}}=0.6342M$). For larger charges, above $q_{\mathrm{core}}(\zeta)$, neither condition holds. For $0.3577\leq\zeta\leq4.2417$, both conditions hold for every $q_{\mathrm{ext}}<q\leq q_{\mathrm{core}}(\zeta)$.}
\label{tab:horizonless}
\begin{ruledtabular}
\begin{tabular}{cccc}
 & \multicolumn{3}{c}{Range of $q/M$}\\
$\zeta$ & Neither & WEC only & WEC and DEC\\
\hline
4.5 & -- & $q_{\mathrm{ext}}$--0.6730 & 0.6730--1.5876\\
5 & $q_{\mathrm{ext}}$--0.6519 & 0.6519--0.7286 & 0.7286--1.5887\\
6 & $q_{\mathrm{ext}}$--0.6926 & 0.6926--0.7991 & 0.7991--1.5904\\
8 & $q_{\mathrm{ext}}$--0.7687 & 0.7687--0.8745 & 0.8745--1.5926\\
10 & $q_{\mathrm{ext}}$--0.8287 & 0.8287--0.9158 & 0.9158--1.5940\\
12 & $q_{\mathrm{ext}}$--0.8671 & 0.8671--0.9424 & 0.9424--1.5950\\
\end{tabular}
\end{ruledtabular}
\end{table}

\begin{table}[t]
\caption{Black-hole backgrounds: lowest charge from which the effective source satisfies both the WEC and the DEC for every $r\geq r_{h}$, up to extremality ($q_{\mathrm{ext}}=0.6342M$ for ABG and $M$ for RN). Below this charge, neither condition holds.}
\label{tab:BHbackgrounds}
\begin{ruledtabular}
\begin{tabular}{ccccc}
 & \multicolumn{2}{c}{ABG} & \multicolumn{2}{c}{RN}\\
$\zeta$ & $q/M$ & $q/q_{\mathrm{ext}}$ & $q/M$ & $q/q_{\mathrm{ext}}$\\
\hline
0.5 & 0.3699 & 0.583 & 0.7071 & 0.707\\
1 & 0.4508 & 0.711 & 0.8165 & 0.816\\
2 & 0.5186 & 0.818 & 0.8944 & 0.894\\
3 & 0.5528 & 0.872 & 0.9288 & 0.929\\
4 & 0.5764 & 0.909 & 0.9521 & 0.952\\
5 & 0.5946 & 0.938 & 0.9697 & 0.970\\
6 & 0.6095 & 0.961 & 0.9841 & 0.984\\
7 & 0.6222 & 0.981 & 0.9965 & 0.996\\
\end{tabular}
\end{ruledtabular}
\end{table}

\section{Thermodynamic properties and acoustic characterization of phase transitions}
\label{sec:thermo}

In this section, we analyze the thermodynamic properties of the acoustic black holes and explore their phase structure from complementary perspectives. We first examine the standard thermodynamic quantities and their associated stability properties. We then investigate the acoustic characterization of these phenomena, aiming to identify possible signatures of thermodynamic instabilities and critical behavior in the underlying acoustic geometry.

\subsection{Thermodynamics and phase structure}
\label{subsec:thermoA}

We focus on the acoustic solution whose lapse function is given by $F(r)$ in Eq.~\eqref{eq:FABG}. The horizon condition reads
\begin{equation}
F(r)=f(r)\left[1-\zeta f(r)\left(1-f(r)\right)\right]=0,
\label{eq:horizoncond}
\end{equation}
where $f(r)$ is the background metric function given in Eq.~\eqref{eq:fABG}. As discussed in Sec.~\ref{subsec:horizons}, the zeros of $f(r)$ correspond to the Cauchy and optical horizons, whereas the additional four roots of the acoustic factor comprise two roots located inside the Cauchy horizon and two physical roots corresponding to the inner and outer acoustic horizons, $r_{-}^{\mathrm{ac}}$ and $r_{+}^{\mathrm{ac}}$, respectively. Since the thermodynamic properties and phase structure of the ABG black hole have already been investigated (see, e.g., Ref.~\cite{Rahmatov:2026}), we focus exclusively on the thermodynamic properties and possible phase transitions associated with the physical acoustic horizons.

For convenience, we introduce the dimensionless quantity
\begin{equation}
\Delta_{\zeta}\equiv\sqrt{1-\frac{4}{\zeta}},\qquad\zeta\geq4.
\label{eq:Delta}
\end{equation}
The additional acoustic horizon condition becomes
\begin{equation}
f(r)\left[1-f(r)\right]=\frac{1}{\zeta},
\label{eq:achorizon}
\end{equation}
which yields
\begin{equation}
f(r)=\frac{1}{2}\left(1\pm\Delta_{\zeta}\right).
\label{eq:fbranches}
\end{equation}
Thus, two algebraic branches exist for $\zeta\geq4$, coinciding at $\zeta=4$. Introducing the dimensionless variable
\begin{equation}
u=\frac{q}{\sqrt{r^{2}+q^{2}}},
\label{eq:u}
\end{equation}
the background lapse function takes the form
\begin{equation}
f(u)=1-u^{4}+\frac{2M}{q}u^{3}+u^{2}-\frac{2M}{q}u.
\label{eq:fu}
\end{equation}
Consequently, the outer acoustic horizon is expressed as
\begin{equation}
r_{+}^{\mathrm{ac}}(M,q,\zeta)=q\,\frac{\sqrt{1-u_{\mathrm{out}}^{2}}}{u_{\mathrm{out}}},
\label{eq:rac}
\end{equation}
where $u_{\mathrm{out}}$ is the root associated with the outer physical acoustic horizon of
\begin{equation}
u^{4}-\frac{2M}{q}u^{3}-u^{2}+\frac{2M}{q}u-\frac{1}{2}\left(1-\Delta_{\zeta}\right)=0.
\label{eq:uquartic}
\end{equation}

\begin{figure*}[t]
\centering
\begin{minipage}[t]{0.48\textwidth}
\centering
\includegraphics[width=\textwidth]{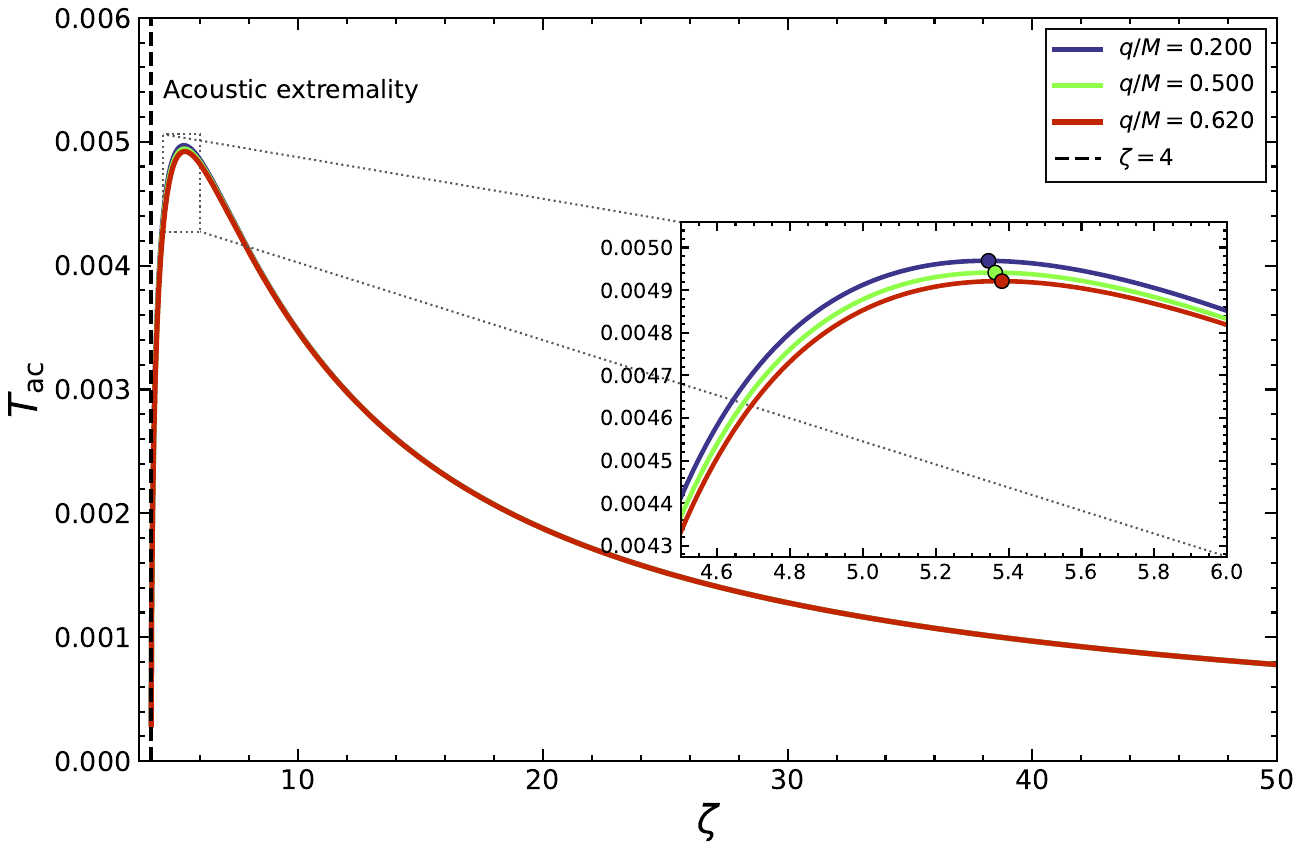}
\centerline{(a)}
\end{minipage}
\hfill
\begin{minipage}[t]{0.48\textwidth}
\centering
\includegraphics[width=\textwidth]{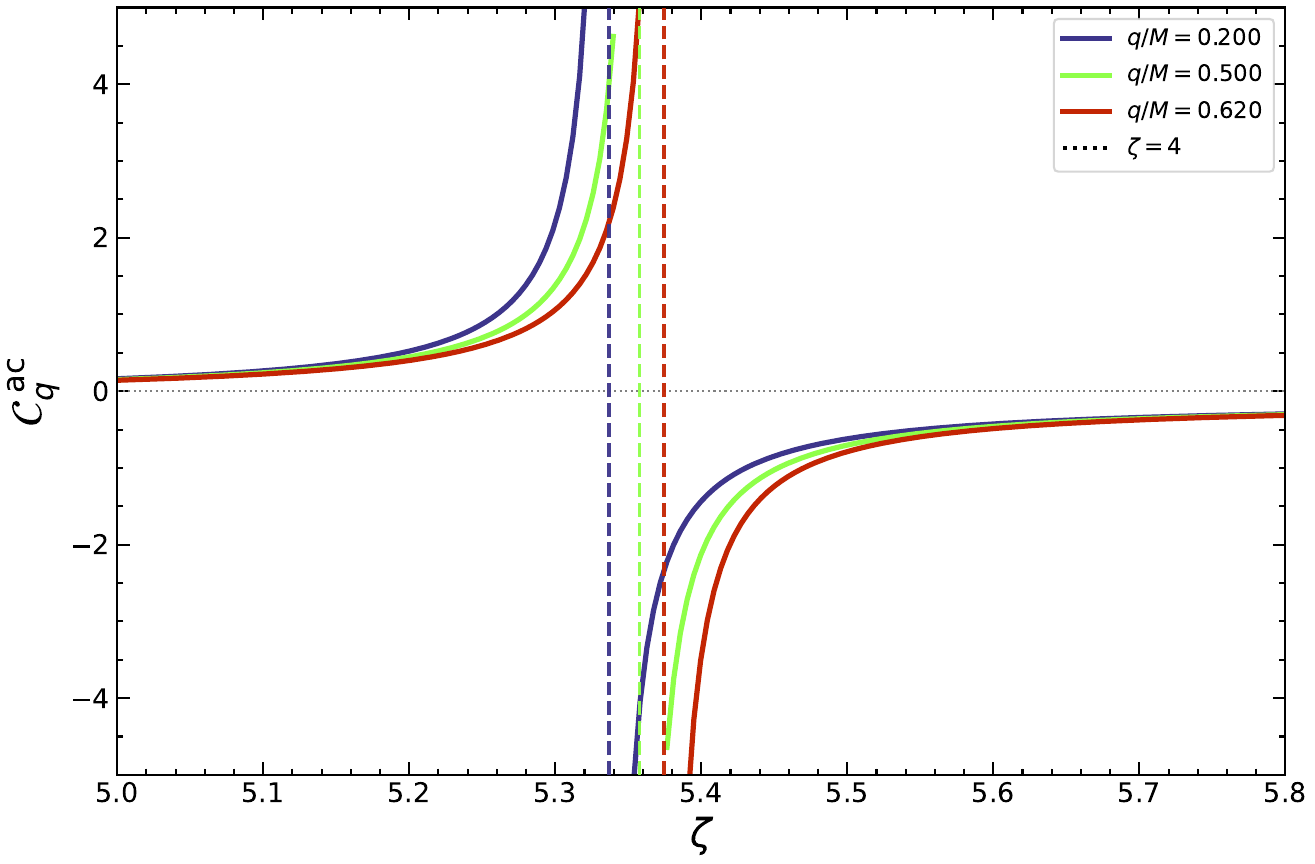}
\centerline{(b)}
\end{minipage}

\vspace{3mm}

\begin{minipage}[t]{0.48\textwidth}
\centering
\includegraphics[width=\textwidth]{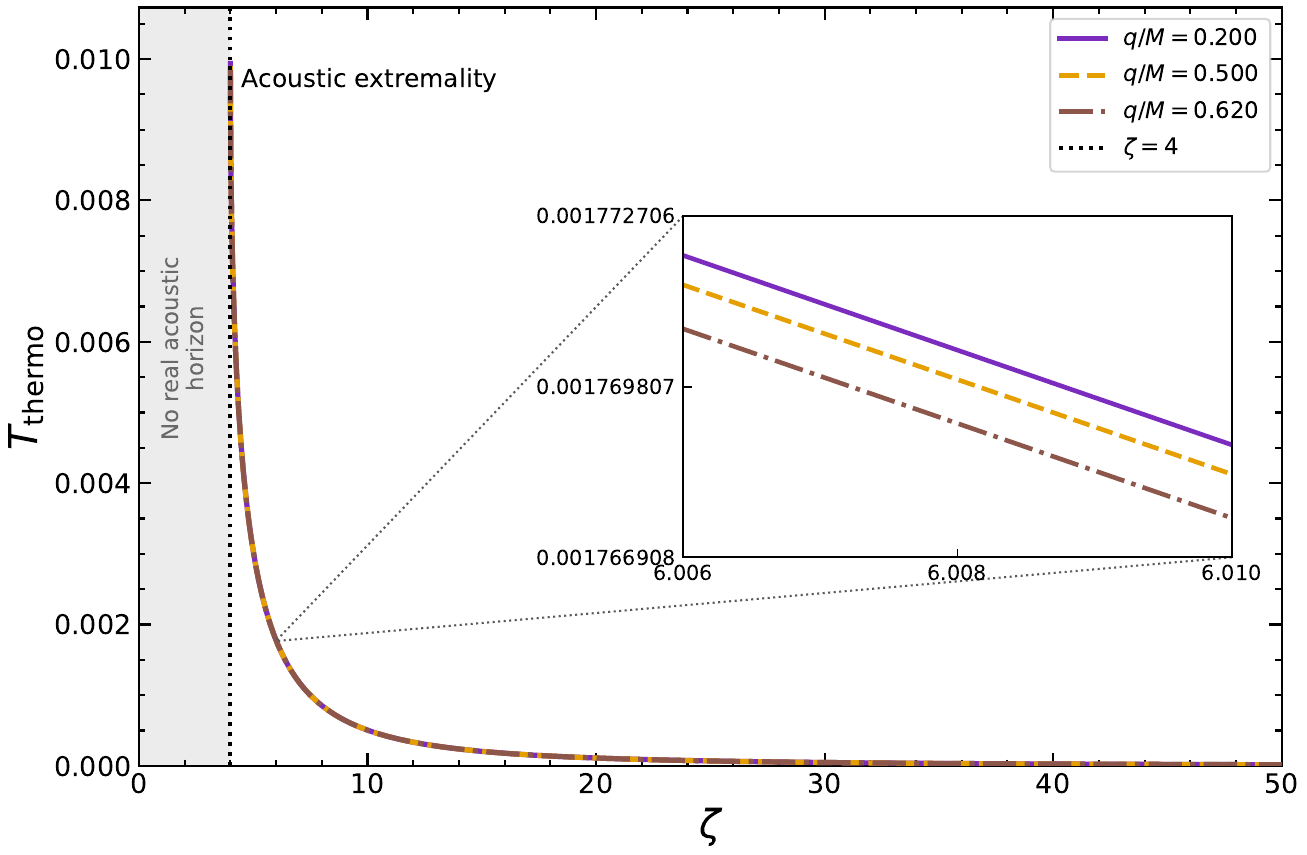}
\centerline{(c)}
\end{minipage}
\hfill
\begin{minipage}[t]{0.48\textwidth}
\centering
\includegraphics[width=\textwidth]{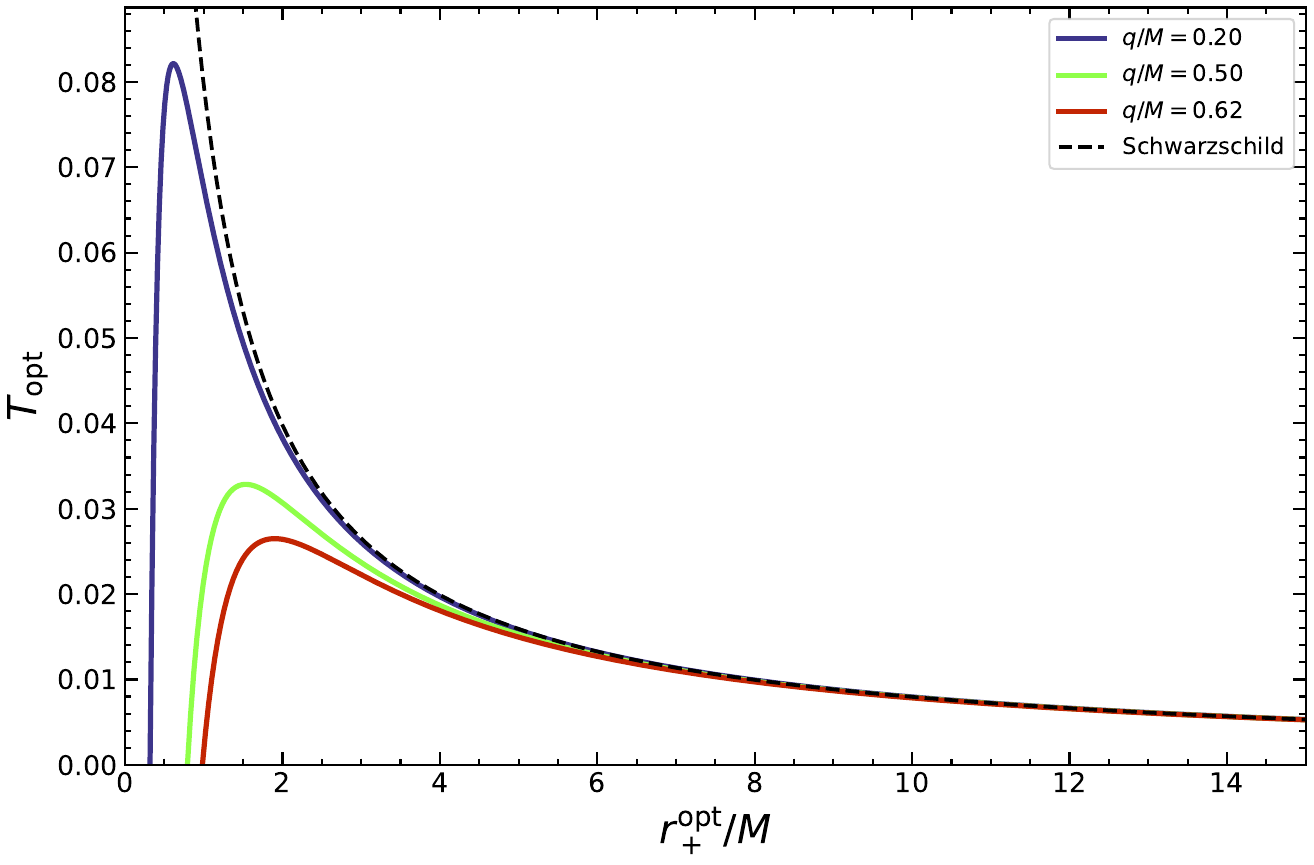}
\centerline{(d)}
\end{minipage}
\caption{Acoustic horizon thermodynamics as a function of $\zeta$ for different values of $q/M$. (a) Acoustic Hawking temperature $T_{\mathrm{ac}}$. (b) Acoustic heat capacity $C_{q}^{ac}$. (c) Thermodynamic temperature $T_{\mathrm{therm}}$. (d) Optical Hawking temperature $T_{\mathrm{opt}}$ as a function of the normalized optical horizon radius $r_{+}^{\mathrm{opt}}/M$ for different values of $q/M$.}
\label{fig:thermo}
\end{figure*}

Owing to the spherical symmetry of the acoustic geometry, the surface gravity and horizon area are given by
\begin{equation}
\kappa=\frac{F'(r_{+}^{\mathrm{ac}})}{2},\qquad A_{\mathrm{ac}}=4\pi\left(r_{+}^{\mathrm{ac}}\right)^{2}.
\label{eq:kappaA}
\end{equation}
Moreover, as discussed in Ref.~\cite{Vieira:2021ozg}, the outer acoustic horizon emits analogue Hawking radiation at a temperature given by
\begin{equation}
T_{\mathrm{ac}}=\frac{1}{4\pi}\left|F'(r_{+}^{\mathrm{ac}})\right|.
\label{eq:Tac}
\end{equation}
From this point onward, we denote this geometrically defined temperature, corresponding to the standard Hawking temperature of the acoustic horizon, by $T_{\mathrm{ac}}$. This notation distinguishes it from the Hawking temperature of the ABG background, denoted by $T_{\mathrm{opt}}$, and from the temperature defined through the thermodynamic scaling relations, denoted by $T_{\mathrm{therm}}$. Thus, combining Eqs.~\eqref{eq:horizoncond} and~\eqref{eq:Tac}, we obtain
\begin{equation}
\begin{split}
T_{\mathrm{ac}}=&\;\frac{\zeta}{8\pi}\Delta_{\zeta}\left(1+\Delta_{\zeta}\right)\left|\frac{2Mr\left(r^{2}-2q^{2}\right)}{\left(r^{2}+q^{2}\right)^{5/2}}\right.\\
&\left.+\frac{2q^{2}r\left(q^{2}-r^{2}\right)}{\left(r^{2}+q^{2}\right)^{3}}\right|_{r=r_{+}^{\mathrm{ac}}}.
\end{split}
\label{eq:TacABG}
\end{equation}
Following the Bekenstein--Hawking area prescription, as commonly adopted in the thermodynamic analysis of acoustic black holes~\cite{Shahzad:2024,Lekbich:2025a,Lekbich:2025b}, we associate an effective entropy with this horizon,
\begin{equation}
S_{\mathrm{ac}}=\frac{A_{\mathrm{ac}}}{4}=\pi\left(r_{+}^{\mathrm{ac}}\right)^{2}.
\label{eq:Sac}
\end{equation}
This area law provides the starting point for our effective thermodynamic analysis, although more general entropy prescriptions, including thermal fluctuation corrections, can also be considered~\cite{Shahzad:2024}. The acoustic heat capacity is defined along the family of horizons at fixed $M$ and $q$, with $\zeta$ acting as the varying parameter. It can be expressed as
\begin{equation}
C_{q}^{ac}=T_{\mathrm{ac}}\left(\frac{\partial S_{\mathrm{ac}}}{\partial T_{\mathrm{ac}}}\right)_{q}=\left.\frac{2\pi r_{+}^{\mathrm{ac}}}{\dfrac{2f'}{\Delta_{\zeta}(1-\Delta_{\zeta})}+\dfrac{f''}{f'}}\right|_{r=r_{+}^{\mathrm{ac}}},
\label{eq:Cqac}
\end{equation}
where the derivatives of $f$ are taken with respect to $r$, keeping $M$ and $q$ fixed. In particular, we have used the outer acoustic horizon condition $f(r_{+}^{\mathrm{ac}})=(1+\Delta_{\zeta})/2$. For completeness, the first and second derivatives of the background metric function are
\begin{equation}
f'(r)=\frac{2Mr(r^{2}-2q^{2})}{(r^{2}+q^{2})^{5/2}}+\frac{2q^{2}r(q^{2}-r^{2})}{(r^{2}+q^{2})^{3}},
\label{eq:fp}
\end{equation}
\begin{equation}
\begin{split}
f''(r)=&\;\frac{2Mr\left(-2r^{6}+9q^{2}r^{4}+9q^{4}r^{2}-2q^{6}\right)}{r(r^{2}+q^{2})^{9/2}}\\
&+\frac{2q^{2}\left(q^{4}-8q^{2}r^{2}+3r^{4}\right)}{(r^{2}+q^{2})^{4}}.
\end{split}
\label{eq:fpp}
\end{equation}
Figure~\ref{fig:thermo}(a) shows that the acoustic temperature exhibits a local maximum, which corresponds to the divergence of the acoustic heat capacity shown in Fig.~\ref{fig:thermo}(b), signaling a change in local thermodynamic stability. Furthermore, Fig.~\ref{fig:thermo}(d) displays the standard Hawking temperature of the ABG black hole, which we refer to throughout this work as the optical temperature. Interestingly, we observe that the acoustic temperature exhibits a behavior qualitatively similar to that of the optical temperature. To further characterize the thermodynamic structure of the acoustic solution, we can express the mass parameter of the ABG background in terms of the acoustic entropy and charge. Using the outer acoustic horizon condition, the mass can be written as
\begin{equation}
M(S_{\mathrm{ac}},q)=\frac{\left(S_{\mathrm{ac}}/\pi+q^{2}\right)^{3/2}}{4S_{\mathrm{ac}}/\pi}\left(1-\Delta_{\zeta}\right)+\frac{q^{2}}{2\sqrt{S_{\mathrm{ac}}/\pi+q^{2}}}.
\label{eq:Mass}
\end{equation}
This relation provides a mass representation of the acoustic horizon thermodynamics~\cite{Ladino:2026}, with $\zeta$ treated as a fixed dimensionless parameter. The corresponding differential relation reads
\begin{equation}
dM=T_{\mathrm{therm}}\,dS_{\mathrm{ac}}+\Phi\,dq,
\label{eq:firstlaw}
\end{equation}
where the thermodynamic temperature and the electric potential at the acoustic horizon are given by
\begin{equation}
\begin{split}
T_{\mathrm{therm}}\equiv&\left(\frac{\partial M}{\partial S_{\mathrm{ac}}}\right)_{q}=\frac{1}{8\sqrt{\pi}\,S_{\mathrm{ac}}^{2}\left(S_{\mathrm{ac}}+\pi q^{2}\right)^{3/2}}\\
&\times\Big[(1-\Delta_{\zeta})S_{\mathrm{ac}}^{3}-2\pi q^{2}S_{\mathrm{ac}}^{2}\\
&\quad+3(\Delta_{\zeta}-1)\pi^{2}q^{4}S_{\mathrm{ac}}+2(\Delta_{\zeta}-1)\pi^{3}q^{6}\Big],\\
\Phi\equiv&\left(\frac{\partial M}{\partial q}\right)_{S_{\mathrm{ac}}}=\frac{\sqrt{\pi}\,q}{4S_{\mathrm{ac}}\left(S_{\mathrm{ac}}+\pi q^{2}\right)^{3/2}}\\
&\times\Big[(7-3\Delta_{\zeta})S_{\mathrm{ac}}^{2}+(8-6\Delta_{\zeta})\pi q^{2}S_{\mathrm{ac}}\\
&\quad+3(1-\Delta_{\zeta})\pi^{2}q^{4}\Big].
\end{split}
\label{eq:Ttherm}
\end{equation}

\begin{figure*}[t]
\centering
\begin{minipage}[t]{0.48\textwidth}
\centering
\includegraphics[width=\textwidth]{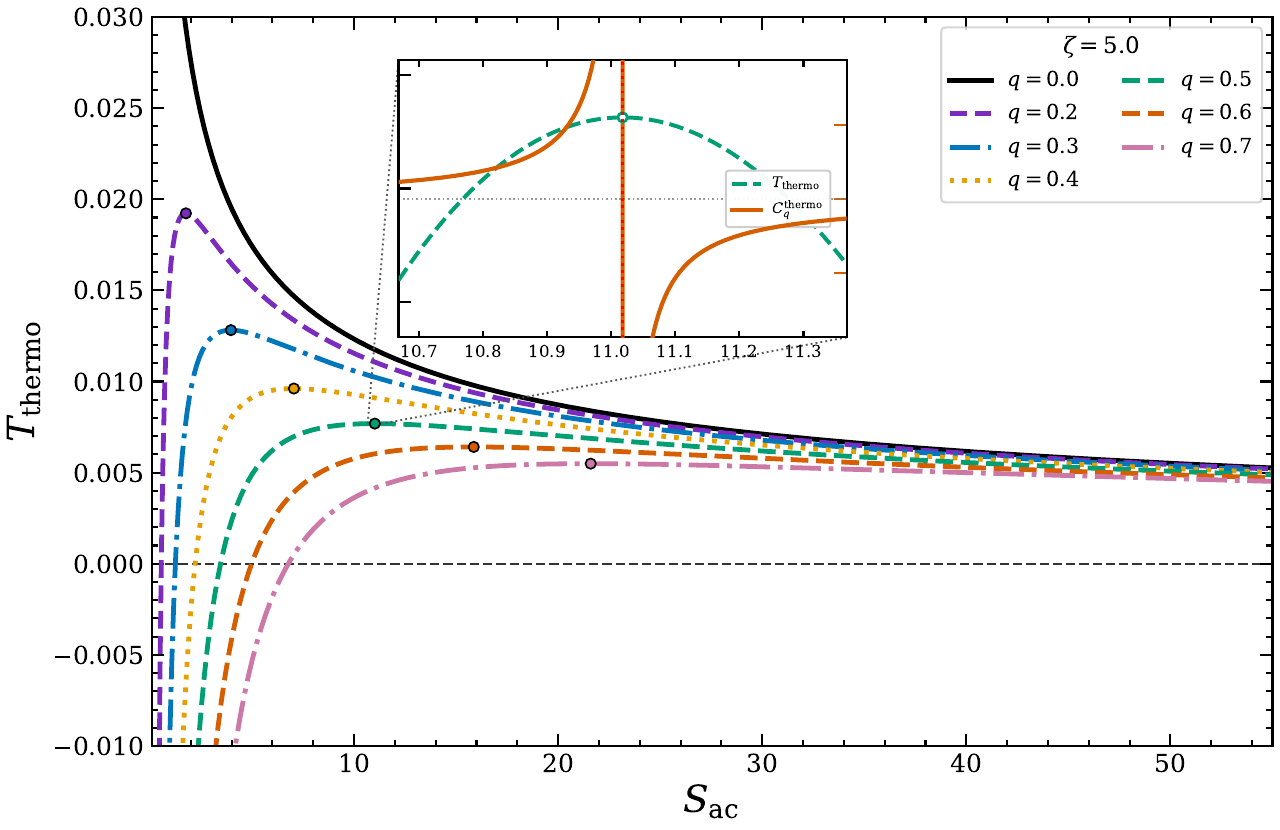}
\centerline{(a)}
\end{minipage}
\hfill
\begin{minipage}[t]{0.48\textwidth}
\centering
\includegraphics[width=\textwidth]{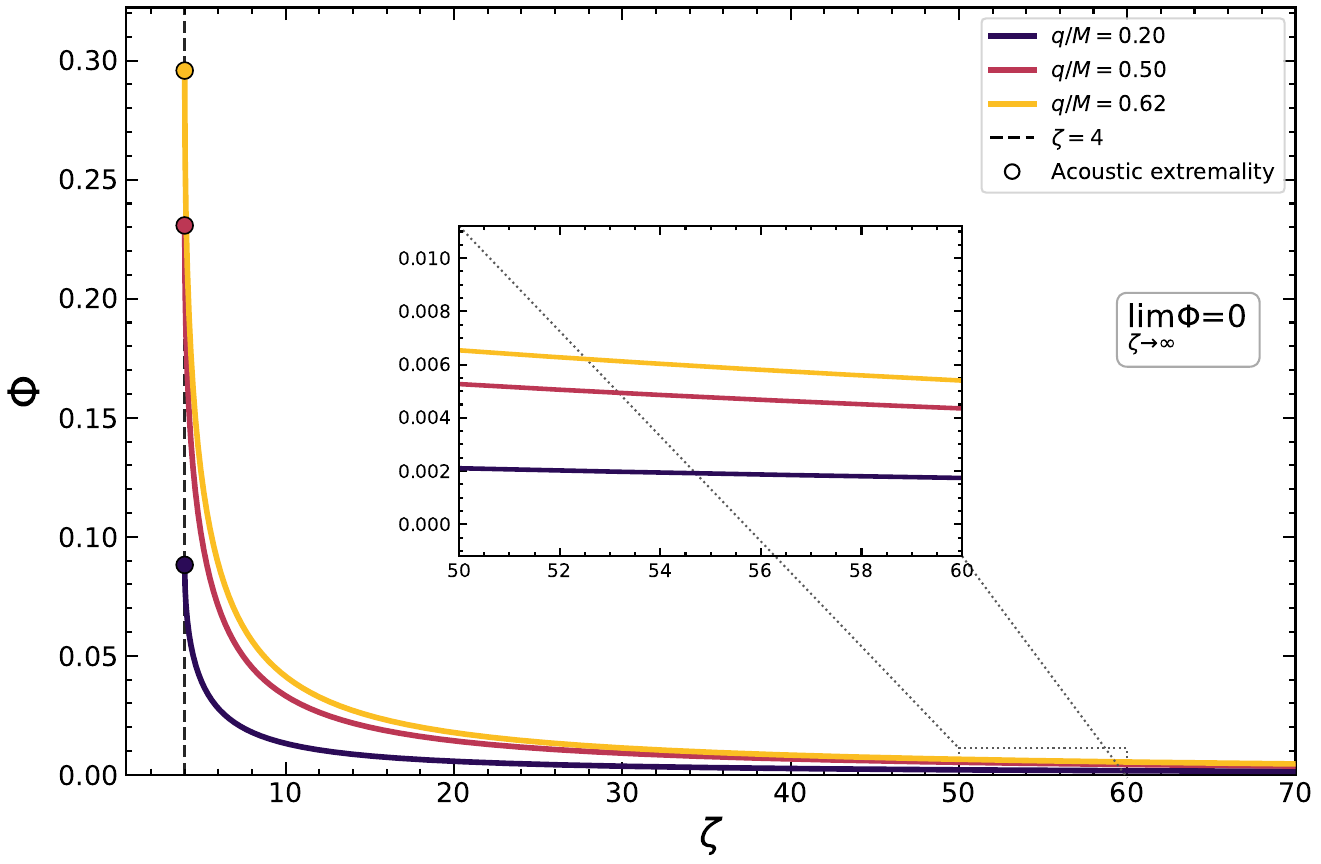}
\centerline{(b)}
\end{minipage}
\caption{Thermodynamic temperature $T_{\mathrm{therm}}$ versus $S_{\mathrm{ac}}$ for $\zeta=5$ (a), and electric potential $\Phi$ versus $\zeta$ (b), for different values of $q$.}
\label{fig:Tthermo}
\end{figure*}

The thermodynamic temperature is shown in Fig.~\ref{fig:thermo}(c) as a function of $\zeta$, exhibiting a monotonically decreasing behavior. In contrast, Fig.~\ref{fig:Tthermo}(a) shows that, when the entropy is used as the thermodynamic parameter in the fundamental relation~\eqref{eq:Mass}, $T_{\mathrm{therm}}$ exhibits a local maximum (Davies point) for $q\neq0$, whereas the Schwarzschild-like case ($q=0$) recovers a monotonically decreasing behavior. Furthermore, the mass representation satisfies the quasi-homogeneous scaling relation~\cite{Quevedo:2023}
\begin{equation}
M(\lambda^{2}S_{\mathrm{ac}},\lambda q)=\lambda M(S_{\mathrm{ac}},q),
\label{eq:scaling}
\end{equation}
where $\lambda$ is a positive scaling factor, with scaling weights $\nu_{M}=1$, $\nu_{S}=2$, and $\nu_{q}=1$. Consequently, Euler's theorem leads to the following Smarr-like relation
\begin{equation}
M=2T_{\mathrm{therm}}S_{\mathrm{ac}}+\Phi q.
\label{eq:Euler}
\end{equation}
It is worth emphasizing that the thermodynamic temperature $T_{\mathrm{therm}}$, obtained from the mass representation, does not generally coincide with the acoustic Hawking temperature $T_{\mathrm{ac}}$. Their ratio is given by
\begin{equation}
\frac{T_{\mathrm{ac}}}{T_{\mathrm{therm}}}=\frac{2\Delta_{\zeta}}{1-\Delta_{\zeta}}\left[\frac{(r_{+}^{\mathrm{ac}})^{2}}{(r_{+}^{\mathrm{ac}})^{2}+q^{2}}\right]^{3/2}.
\label{eq:ratio}
\end{equation}
This distinction is closely related to the issue discussed in Ref.~\cite{RomeroFigueroa:2026a}, where the Hawking temperature differs from that obtained through the first law. A similar discrepancy was reported for the Hawking temperature of the standard ABG solution in Ref.~\cite{Rahmatov:2026}, suggesting that this may be a more general feature of black hole solutions in nonlinear electrodynamics.

Additionally, Fig.~\ref{fig:Tthermo}(b) shows the electric potential $\Phi$ as a function of $\zeta$ for different values of $q/M$. Using the outer acoustic horizon defined in Eq.~\eqref{eq:rac} and the parameter $\Delta_{\zeta}$ introduced in Eq.~\eqref{eq:Delta}, we find that $\Phi$ vanishes as $\zeta\to\infty$. Indeed, Eqs.~\eqref{eq:fABG} and~\eqref{eq:rac} imply that $f(r_{+}^{\mathrm{ac}})\to1$, and the asymptotic behavior of the ABG metric then gives $r_{+}^{\mathrm{ac}}\sim2M\zeta$. Consequently, since $\Phi\sim q/r_{+}^{\mathrm{ac}}$ for large horizon radii, we obtain $\lim_{\zeta\to\infty}\Phi=0$. In the opposite limit, $\zeta\to4^{+}$, we have $\Delta_{\zeta}\to0$, so the two acoustic branches coincide, corresponding to an extremal acoustic horizon. In this case, the electric potential approaches a finite, nonzero value.

\subsection{Smarr formula for the ABG acoustic black hole from the Komar integral}
\label{subsec:Komar}

Next, we derive the Smarr relation using the Komar integral and compare it with the thermodynamic approach presented above. For the static, spherically symmetric acoustic geometry described by Eq.~\eqref{eq:acmetric},
\begin{equation}
ds_{ac}^{2}=-F(r)dt^{2}+\frac{dr^{2}}{F(r)}+r^{2}d\Omega^{2},
\label{eq:acmetric2}
\end{equation}
where $F(r)$ is given by Eq.~\eqref{eq:FABG}, the Komar mass can be expressed as~\cite{Bardeen:1973gs}
\begin{equation}
M_{K}=-\frac{1}{4\pi}\oint_{\infty}dS_{\mu\nu}\nabla^{\mu}\xi^{\nu},
\label{eq:Komar}
\end{equation}
where $\xi^{\mu}=(\partial_{t})^{\mu}$ is the timelike Killing vector, normalized at infinity. Applying the divergence theorem, we obtain
\begin{equation}
M_{K}=-\frac{1}{4\pi}\oint_{H}dS_{\mu\nu}\nabla^{\mu}\xi^{\nu}-\frac{1}{4\pi}\int_{\Sigma}dS_{\mu}R^{\mu}{}_{\nu}\xi^{\nu}.
\label{eq:Komar2}
\end{equation}
Here, $H$ denotes the outer acoustic horizon, located at $r_{+}^{\mathrm{ac}}$, as given in Eq.~\eqref{eq:rac}. The quantities $dS_{\mu\nu}$ and $dS_{\mu}$ denote the surface and volume elements, respectively, on the hypersurface $\Sigma$ of the acoustic spacetime. Furthermore, using the surface gravity and acoustic horizon area given in Eq.~\eqref{eq:kappaA}, together with Einstein's equations,
\begin{equation}
R_{\mu\nu}=8\pi\left(T_{\mu\nu}-\frac{1}{2}Tg_{\mu\nu}\right),\qquad T=T^{\mu}{}_{\mu},
\label{eq:Einstein}
\end{equation}
where $T_{\mu\nu}$ is the effective energy-momentum tensor associated with the acoustic geometry, the Komar identity~\eqref{eq:Komar2} can be rewritten as
\begin{equation}
M_{K}=\frac{\kappa A_{\mathrm{ac}}}{4\pi}+\int_{\Sigma}dS_{\mu}\left(2T^{\mu}{}_{\nu}-T\delta^{\mu}{}_{\nu}\right)\xi^{\nu}.
\label{eq:Komar3}
\end{equation}
To identify the conserved mass and electric charge entering the acoustic Komar relation, we examine the asymptotic behavior of the acoustic metric~\eqref{eq:acmetric2}. In particular, the asymptotic expansion allows us to identify the contributions associated with the mass and charge parameters of the ABG background. In the limit $r\to\infty$, the ABG metric function~\eqref{eq:fABG} admits the asymptotic expansion
\begin{equation}
f(r)=1-\frac{2M}{r}+\frac{q^{2}}{r^{2}}+\mathcal{O}(r^{-3}).
\label{eq:fasym}
\end{equation}
Substituting this expansion into the acoustic lapse function~\eqref{eq:FABG}, we obtain
\begin{equation}
F(r)=1-\frac{2M(1+\zeta)}{r}+\frac{q^{2}(1+\zeta)+8\zeta M^{2}}{r^{2}}+\mathcal{O}(r^{-3}).
\label{eq:Fasym}
\end{equation}
Comparing this expression with the asymptotic form of the Reissner--Nordstr\"om metric,
\begin{equation}
F(r)=1-\frac{2M_{K}}{r}+\frac{Q_{\zeta}^{2}}{r^{2}}+\mathcal{O}(r^{-3}),
\label{eq:FRN}
\end{equation}
we identify the conserved mass and define the effective charge $Q_{\zeta}$ through the corresponding asymptotic coefficients. This yields
\begin{equation}
M_{K}\equiv M(1+\zeta),\qquad Q_{\zeta}^{2}\equiv q^{2}(1+\zeta)+8\zeta M^{2}.
\label{eq:MKQ}
\end{equation}
Thus, the acoustic geometry is characterized asymptotically by the Komar mass $M_{K}$ and the effective charge $Q_{\zeta}$, which incorporates both the background charge and the corrections induced by the acoustic parameter $\zeta$. To characterize the electromagnetic contribution associated with the acoustic geometry, we introduce the corresponding effective radial electric field, defined in terms of the acoustic lapse function as
\begin{equation}
E_{\mathrm{ac}}(r)=\frac{1}{2Q_{\zeta}}\left[1-F(r)+\frac{r^{2}}{2}F''(r)\right].
\label{eq:Eac}
\end{equation}
Substituting the asymptotic expansion~\eqref{eq:FRN} into this expression, we obtain
\begin{equation}
E_{\mathrm{ac}}(r)\sim\frac{Q_{\zeta}}{r^{2}},\qquad r\to\infty.
\label{eq:Eacasym}
\end{equation}
Consequently, the effective charge can also be identified through the electric flux at spatial infinity,
\begin{equation}
Q_{\zeta}=\frac{1}{4\pi}\oint_{S_{\infty}^{2}}F^{\mu\nu}dS_{\mu\nu}=\lim_{r\to\infty}r^{2}E_{\mathrm{ac}}(r),
\label{eq:Qflux}
\end{equation}
where $F^{\mu\nu}$ is the electromagnetic field-strength tensor associated with the acoustic configuration. Using the surface gravity and acoustic horizon area given in Eq.~\eqref{eq:kappaA}, together with the acoustic Hawking temperature in Eq.~\eqref{eq:Tac}, we obtain
\begin{equation}
\frac{\kappa A_{\mathrm{ac}}}{4\pi}=2T_{\mathrm{ac}}S_{\mathrm{ac}}.
\label{eq:kappaAT}
\end{equation}
Thus, substituting Eq.~\eqref{eq:kappaAT} into the Komar identity~\eqref{eq:Komar3}, we obtain, for the electrically charged acoustic configuration,
\begin{equation}
M_{K}=2T_{\mathrm{ac}}S_{\mathrm{ac}}+\frac{1}{4\pi}\int_{\Sigma}dS_{\mu}\frac{Q_{\zeta}}{r^{2}}E_{\mathrm{ac}}(r)-\frac{1}{2}\int_{\Sigma}dS_{\mu}T\delta^{\mu}{}_{\nu}\xi^{\nu}.
\label{eq:Komar4}
\end{equation}
The corresponding electric potential, chosen to vanish at infinity, is defined as
\begin{equation}
\Phi_{H}=\int_{r_{+}}^{\infty}E_{\mathrm{ac}}(r)\,dr.
\label{eq:PhiH}
\end{equation}
We also introduce the Hayward work density~\cite{Hayward:1997jp},
\begin{equation}
\omega_{\mathrm{ac}}=\frac{T}{2}.
\label{eq:workdensity}
\end{equation}
Thus, the Komar relation can be written as
\begin{equation}
M_{K}=2T_{\mathrm{ac}}S_{\mathrm{ac}}+\Phi_{H}Q_{\zeta}-\int_{V}\omega_{\mathrm{ac}}\,dV.
\label{eq:Komar5}
\end{equation}
The trace of the effective energy-momentum tensor is related to the Ricci scalar through the trace of Einstein's equations:
\begin{equation}
T=-\frac{R_{\mathrm{ac}}}{8\pi}=\frac{1}{8\pi}\left[F''+\frac{4}{r}F'+\frac{2(F-1)}{r^{2}}\right].
\label{eq:trace}
\end{equation}
Thus, the work density becomes
\begin{equation}
\omega_{\mathrm{ac}}(r)=\frac{1}{16\pi}\left[F''+\frac{4}{r}F'+\frac{2(F-1)}{r^{2}}\right].
\label{eq:work2}
\end{equation}
Using $dV=4\pi r^{2}dr$, the volume integral is
\begin{equation}
\begin{split}
W_{\mathrm{ac}}&=\int_{r_{+}}^{\infty}\omega_{\mathrm{ac}}\,dV\\
&=\frac{1}{4}\int_{r_{+}}^{\infty}\left[r^{2}F''+4rF'+2(F-1)\right]dr.
\end{split}
\label{eq:Wac}
\end{equation}
Finally, using $M_{K}=M(1+\zeta)$, the Komar--Smarr relation for the acoustic ABG black hole can be written as
\begin{equation}
M(1+\zeta)=2T_{\mathrm{ac}}S_{\mathrm{ac}}+\Phi_{H}Q_{\zeta}-W_{\mathrm{ac}}.
\label{eq:KomarSmarr}
\end{equation}
The last term represents the contribution associated with the non-vanishing trace of the effective energy-momentum tensor. In the limit $\zeta\to0$, the acoustic metric reduces to the background ABG geometry, and the contribution corresponding to the work done by the background is recovered. Consequently, the Komar--Smarr relation reduces to the standard Smarr relation for the ABG black hole. However, the thermodynamic conjugates defined through the Euler approach, $T_{\mathrm{therm}}=\partial M/\partial S_{\mathrm{ac}}$ and $\Phi=\partial M/\partial q$, do not reduce to the standard ABG Hawking temperature and electric potential, respectively.

\subsection{{Thermodynamic topology of the outer acoustic horizon}}
\label{subsec:topology}

{A complementary and global characterization of the phase structure is provided by the thermodynamic topology approach, in which black-hole solutions are regarded as defects of a vector field constructed from the generalized off-shell free energy~\cite{Wei:2022dzw,Wei:2021vdx}. By means of Duan's $\phi$-mapping topological current theory~\cite{Duan:1979ucg,Duan:1984ws}, each defect carries an integer winding number whose sign encodes local thermodynamic stability, while the sum of all winding numbers, the topological number $W$, is a property of the whole family of solutions that depends only on the behavior of the temperature in the small and large black-hole limits~\cite{Wei:2022dzw}. On this basis, black-hole solutions have been organized into a small number of universal topological classes~\cite{Wei:2024gfz,Wu:2022whe,Wu:2024asq}, and the approach has also been applied to regular black holes~\cite{Wang:2024zlq}. In what follows we apply it to the outer acoustic horizon $r_{+}^{\mathrm{ac}}$ in the ensemble of fixed $(q,\zeta)$, which is the ensemble underlying the mass representation of Eq.~\eqref{eq:Mass}, with the area entropy $S_{\mathrm{ac}}=\pi (r_{+}^{\mathrm{ac}})^{2}$ of Eq.~\eqref{eq:Sac}.}

{The first step is to select the temperature that enters the construction, since three temperatures appear in the problem. The optical temperature $T_{\mathrm{opt}}$ belongs to the horizon of the ABG background, which is not the boundary from which phonons are emitted, so it plays no role in the thermodynamics of the acoustic horizon. Both $T_{\mathrm{ac}}$ and $T_{\mathrm{therm}}$ are evaluated at $r_{+}^{\mathrm{ac}}$. Along the family of outer acoustic horizons, $f(r_{+}^{\mathrm{ac}})=(1+\Delta_{\zeta})/2$, the mass parameter can be eliminated with Eq.~\eqref{eq:Mass}, and writing $r\equiv r_{+}^{\mathrm{ac}}$ the two temperatures take the closed forms}
\begin{equation}
{T_{\mathrm{ac}}(r)=\frac{\Delta_{\zeta}\left(r^{2}-2q^{2}\right)}{4\pi r\left(r^{2}+q^{2}\right)}-\frac{\zeta\,\Delta_{\zeta}\left(1+\Delta_{\zeta}\right)q^{2}r^{3}}{8\pi\left(r^{2}+q^{2}\right)^{3}},}
\label{eq:topo_Tac}
\end{equation}
\begin{equation}
{\begin{split}T_{\mathrm{therm}}(r)=&\,\frac{\left(1-\Delta_{\zeta}\right)\left(r^{2}-2q^{2}\right)\sqrt{r^{2}+q^{2}}}{8\pi r^{4}}\\&-\frac{q^{2}}{4\pi\left(r^{2}+q^{2}\right)^{3/2}},\end{split}}
\label{eq:topo_Ttherm}
\end{equation}
{whose ratio reproduces Eq.~\eqref{eq:ratio}. The decisive difference appears at the acoustic extremality $\zeta\to4^{+}$. There $\Delta_{\zeta}\to0$, the inner and outer acoustic horizons coalesce and the surface gravity of the acoustic horizon vanishes; accordingly, $T_{\mathrm{ac}}\to0$ for every $r$, whereas $T_{\mathrm{therm}}$ remains finite. The temperature obtained from $\partial M/\partial S_{\mathrm{ac}}$ therefore does not reproduce the thermal behavior of a degenerate acoustic horizon. The origin of this mismatch is that $M$ is a parameter of the background which also enters the effective source of the acoustic geometry, through $m_{\mathrm{ac}}(r)$ in Eq.~\eqref{eq:mac}, so that it cannot be identified with the internal energy of the acoustic horizon. This is the same situation encountered for regular black holes sourced by nonlinear electrodynamics, where the first law acquires a correction factor once the mass parameter appears in the energy--momentum tensor~\cite{Ma:2014qma}. Following that prescription, we keep the area law and the acoustic Hawking temperature, and define the thermodynamic energy of the acoustic horizon through}
\begin{equation}
{\begin{split}&dE_{\mathrm{ac}}\equiv\Xi\,dM=T_{\mathrm{ac}}\,dS_{\mathrm{ac}},\\&\Xi\equiv\frac{T_{\mathrm{ac}}}{T_{\mathrm{therm}}}=\frac{2\Delta_{\zeta}}{1-\Delta_{\zeta}}\left[\frac{r^{2}}{r^{2}+q^{2}}\right]^{3/2},\end{split}}
\label{eq:topo_firstlaw}
\end{equation}
{at fixed $(q,\zeta)$. Since $\Xi>0$ for $\zeta>4$, $E_{\mathrm{ac}}$ and $M$ are monotonically related along the family, and $T_{\mathrm{ac}}$ becomes the temperature conjugate to $S_{\mathrm{ac}}$.}

{The generalized off-shell free energy of the acoustic horizon is then~\cite{York:1986it,Wei:2022dzw}}
\begin{equation}
{\mathcal{F}=E_{\mathrm{ac}}-\frac{S_{\mathrm{ac}}}{\tau},}
\label{eq:topo_F}
\end{equation}
{where $\tau$ is the inverse temperature of a cavity enclosing the acoustic horizon, regarded as a free parameter. The vector field}
\begin{equation}
{\begin{split}&\phi=\left(\phi^{r},\phi^{\Theta}\right)=\left(\frac{\partial\mathcal{F}}{\partial r},\,-\cot\Theta\csc\Theta\right),\\&\phi^{r}=2\pi r\left(T_{\mathrm{ac}}(r)-\frac{1}{\tau}\right),\end{split}}
\label{eq:topo_phi}
\end{equation}
{is defined on the parameter space $(r,\Theta)$ with $0\leq\Theta\leq\pi$. The component $\phi^{\Theta}$ diverges at $\Theta=0,\pi$, so the field points outward on these boundaries, and all its zeros lie at $\Theta=\pi/2$ with $\tau=1/T_{\mathrm{ac}}(r)$. Each zero is therefore an on-shell outer acoustic horizon in equilibrium with the cavity. Introducing the unit vector $n^{a}=\phi^{a}/\Vert\phi\Vert$, the topological current}
\begin{equation}
{j^{\mu}=\frac{1}{2\pi}\,\epsilon^{\mu\nu\rho}\epsilon_{ab}\,\partial_{\nu}n^{a}\partial_{\rho}n^{b},\qquad \mu,\nu,\rho=0,1,2,}
\label{eq:topo_current}
\end{equation}
{with $x^{\mu}=(\tau,r,\Theta)$, is identically conserved and satisfies $j^{0}=\delta^{2}(\phi)\,J^{0}(\phi/x)$, where $J^{0}$ is the Jacobian of the map $(r,\Theta)\mapsto\phi$~\cite{Duan:1979ucg,Duan:1984ws}. The charge enclosed in a region $\Sigma$ is}
\begin{equation}
{W=\int_{\Sigma}j^{0}\,d^{2}x=\sum_{i}w_{i}=\frac{1}{2\pi}\sum_{i}\Omega_{i}(2\pi),}
\label{eq:topo_W}
\end{equation}
{where $\Omega_{i}(\vartheta)$ is the deflection angle of $\phi$ along a closed contour $C_{i}$ that encloses only the $i$-th zero, parametrized as $r=a\cos\vartheta+r_{i}$, $\Theta=b\sin\vartheta+\pi/2$. Because $\partial_{\Theta}\phi^{\Theta}|_{\Theta=\pi/2}=1$, the winding number of a zero reduces to}
\begin{equation}
{\begin{split}&w_{i}=\mathrm{sign}\left[\frac{dT_{\mathrm{ac}}}{dr}\right]_{r_{i}}=\mathrm{sign}\left[C^{\mathrm{ac}}_{q,\zeta}\right]_{r_{i}},\\&C^{\mathrm{ac}}_{q,\zeta}\equiv T_{\mathrm{ac}}\left(\frac{\partial S_{\mathrm{ac}}}{\partial T_{\mathrm{ac}}}\right)_{q,\zeta}=\frac{2\pi r\,T_{\mathrm{ac}}}{dT_{\mathrm{ac}}/dr},\end{split}}
\label{eq:topo_w}
\end{equation}
{so that $w_{i}=+1$ ($-1$) identifies a locally stable (unstable) acoustic horizon. Only the sign of the Jacobian enters Eq.~\eqref{eq:topo_w}, and the additive constant left undetermined in $E_{\mathrm{ac}}$ by Eq.~\eqref{eq:topo_firstlaw} plays no role.}

\begin{figure*}[t]
\centering
\includegraphics[width=0.32\textwidth]{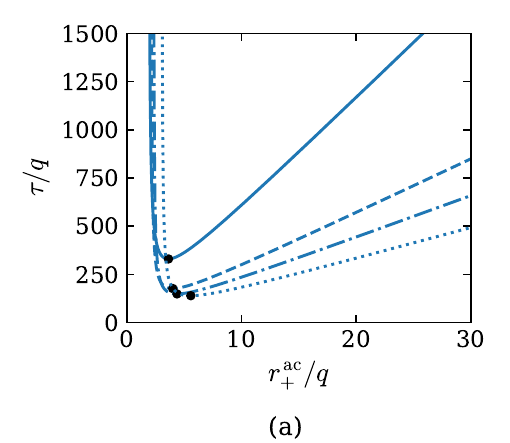}\hfill
\includegraphics[width=0.32\textwidth]{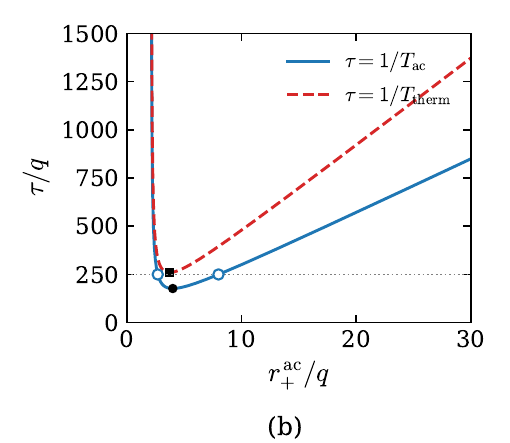}\hfill
\includegraphics[width=0.32\textwidth]{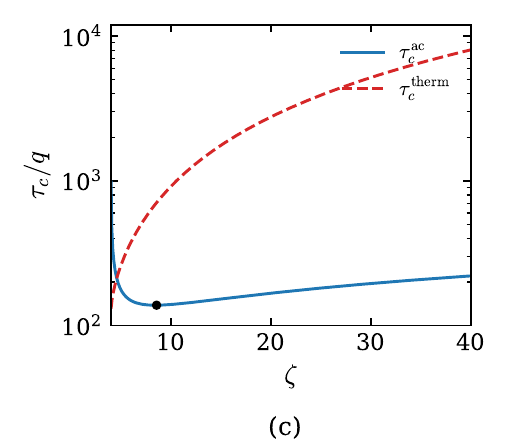}
\caption{{(a) Zero points of the vector field~\eqref{eq:topo_phi} in the $(r_{+}^{\mathrm{ac}}/q,\tau/q)$ plane for $\zeta=4.2$ (solid), $5$ (dashed), $6$ (dash-dotted) and $10$ (dotted); the dots mark the generation points $(r_{c},\tau_{c})$. (b) Comparison, for $\zeta=5$, of the curves obtained with the acoustic Hawking temperature and with the thermodynamic temperature; the dot and the square mark the respective generation points, and the open circles indicate the two equilibrium acoustic horizons at $\tau=250\,q$ (dotted horizontal line). (c) Generation point $\tau_{c}/q$ as a function of $\zeta$ for both temperatures; the dot marks the minimum of $\tau_{c}^{\mathrm{ac}}$ at $\zeta_{\ast}\simeq8.44$.}}
\label{fig:topo_tau}
\end{figure*}

\begin{figure*}[t]
\centering
\includegraphics[width=0.42\textwidth]{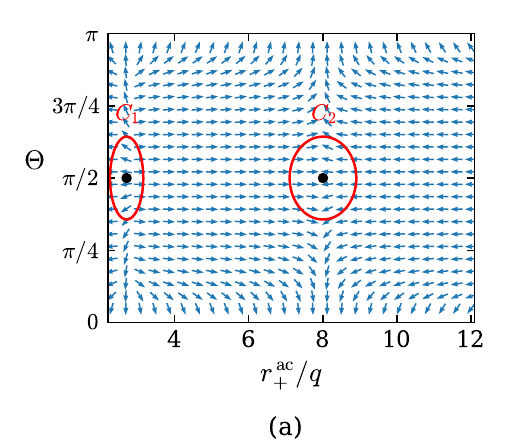}\qquad
\includegraphics[width=0.42\textwidth]{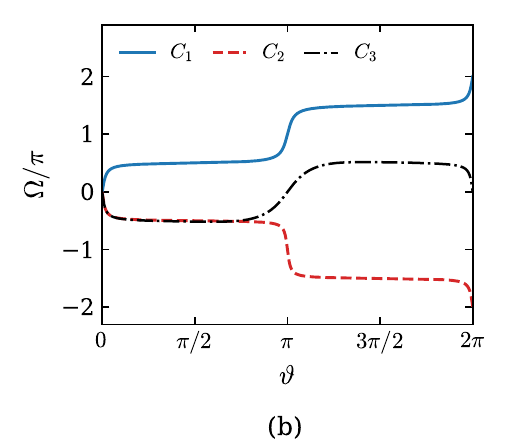}
\caption{{(a) Normalized vector field $n=\phi/\Vert\phi\Vert$ in the $(r_{+}^{\mathrm{ac}}/q,\Theta)$ plane for $\zeta=5$ and $\tau=250\,q$; for visibility, $\phi^{r}$ has been multiplied by a positive constant, which leaves the winding numbers unchanged. The black dots are the zero points at $r_{1}=2.710\,q$ and $r_{2}=8.008\,q$, enclosed by the contours $C_{1}$ and $C_{2}$. (b) Deflection angle $\Omega(\vartheta)$ along $C_{1}$, $C_{2}$, and a contour $C_{3}$ enclosing both zero points, giving $w_{1}=+1$, $w_{2}=-1$ and $W=0$.}}
\label{fig:topo_field}
\end{figure*}

{The structure of the zeros follows from Eq.~\eqref{eq:topo_Tac}. The acoustic temperature vanishes at the radius $r_{\mathrm{ext}}$ given by $(1-\Delta_{\zeta})(x-2)(1+x)^{2}=2x^{2}$, with $x=r_{\mathrm{ext}}^{2}/q^{2}$. At this point $f'(r_{+}^{\mathrm{ac}})=0$, i.e., the minimum of the background lapse function reaches the value $(1+\Delta_{\zeta})/2$ and the outer acoustic horizon becomes degenerate. In the $(q/M,\zeta)$ plane this condition traces the boundary between the regions with two and no acoustic zeros in Fig.~\ref{fig:EC}(a); in particular, for $\zeta\to4^{+}$ it gives $q/M\simeq1.09$, the lowest point of that boundary. For $r>r_{\mathrm{ext}}$ the temperature increases, reaches a single maximum at $r_{c}$, and decays as $T_{\mathrm{ac}}\simeq\Delta_{\zeta}/(4\pi r)$ for $r\gg q$, so that $\tau=1/T_{\mathrm{ac}}$ diverges at both ends of the branch, as shown in Fig.~\ref{fig:topo_tau}(a). For $\tau>\tau_{c}\equiv1/T_{\mathrm{ac}}(r_{c})$ there are two acoustic horizons in equilibrium with the cavity: a small one on the rising part of $T_{\mathrm{ac}}$, with $w=+1$, and a large one on the decaying part, with $w=-1$. For $\tau<\tau_{c}$ there are none, and $(\tau_{c},r_{c})$ is a generation point where the pair of defects is created. The total topological number is therefore}
\begin{equation}
{W=+1-1=0 .}
\label{eq:topo_W0}
\end{equation}
{The normalized vector field for $\zeta=5$ and $\tau=250\,q$ is displayed in Fig.~\ref{fig:topo_field}(a). Its two zeros are located at $r_{1}=2.710\,q$ and $r_{2}=8.008\,q$, and the deflection angle along the contours $C_{1}$ and $C_{2}$ yields $\Omega_{1}(2\pi)=2\pi$ and $\Omega_{2}(2\pi)=-2\pi$, while a contour $C_{3}$ enclosing both zeros gives $\Omega_{3}(2\pi)=0$ [Fig.~\ref{fig:topo_field}(b)].}
{Equation~\eqref{eq:topo_Tac} is quasi-homogeneous, $T_{\mathrm{ac}}(r;q,\zeta)=q^{-1}\,\mathcal{T}(r/q;\zeta)$, so the background charge only rescales $r$ and $\tau$, and the number and nature of the defects are the same for every $q\neq0$. The tuning parameter modifies $r_{\mathrm{ext}}$, $r_{c}$ and $\tau_{c}$, but for every $\zeta>4$ the temperature has a single maximum on the physical branch, and the classification $W=0$, with a stable innermost state and an unstable outermost state, holds throughout. The outer acoustic horizon thus belongs to the class $W^{0+}$ of Ref.~\cite{Wei:2024gfz}, the same class as the Reissner--Nordstr\"om black hole and as the ABG background itself, whose optical temperature also vanishes at extremality, $q=q_{\mathrm{ext}}$, and decreases at large radii. In the neutral limit $q\to0$, Eq.~\eqref{eq:topo_Tac} reduces to $T_{\mathrm{ac}}=\Delta_{\zeta}/(4\pi r)$, the small stable branch disappears, and a single unstable defect remains, $W=-1$, which is the class $W^{1-}$ of the Schwarzschild black hole. Consequently, the electric charge of the background is the only parameter that changes the topological class of the acoustic horizon, while the acoustic flow controls its quantitative features. At $\zeta=4$, $T_{\mathrm{ac}}$ vanishes identically, every outer acoustic horizon is degenerate, and no isolated defects exist, so the topological classification is defined precisely on the open range $\zeta>4$ where the inner and outer acoustic horizons are distinct.}

{The dependence of the generation point on the tuning parameter, shown in Fig.~\ref{fig:topo_tau}(c), carries a genuinely acoustic signature. Since $T_{\mathrm{ac}}\propto\Delta_{\zeta}$, $\tau_{c}$ diverges as $\zeta\to4^{+}$, while for large $\zeta$ the outer acoustic horizon is pushed outward and $\tau_{c}$ grows again. As a result, $\tau_{c}$ attains a minimum, $\tau_{c}\simeq138.3\,q$ at $\zeta_{\ast}\simeq8.44$, which corresponds to the highest temperature, $T_{\mathrm{ac}}\simeq7.23\times10^{-3}\,q^{-1}$, that a locally stable outer acoustic horizon can reach. This value of the tuning parameter therefore singles out the flow configuration that maximizes the analogue Hawking temperature attainable on the stable branch. The construction based on $T_{\mathrm{therm}}$ leads instead to a generation point that increases monotonically with $\zeta$ and remains finite at $\zeta\to4^{+}$. Because $\Xi>0$, both temperatures vanish at $r_{\mathrm{ext}}$ and both display a single maximum, so that the topological number $W=0$ is common to the two descriptions; however, the equilibrium states selected at a given $\tau$ differ. For $\zeta=5$ and $\tau=250\,q$, the acoustic temperature admits the two horizons found above, whereas the thermodynamic one admits none, since $\tau_{c}^{\mathrm{therm}}\simeq260.0\,q$ [Fig.~\ref{fig:topo_tau}(b)]. The location and the $\zeta$-dependence of the generation point are thus fixed by the acoustic Hawking temperature, which is the quantity accessible through the analogue Hawking radiation of the flow.}

\section{Geometrothermodynamics and probing black hole microstructure}
\label{sec:GTD}

In this section, we employ the formalism of geometrothermodynamics (GTD)~\cite{Quevedo:2006xk} to investigate the thermodynamic microstructure of the acoustic black hole. GTD provides a Legendre-invariant geometric framework in which thermodynamic interactions are encoded in the curvature of the equilibrium space. In particular, curvature singularities may be associated with phase transitions and thermodynamic instabilities~\cite{Ladino:2024,Ladino:2026,Ladino:2025}. Recent developments have further explored the connections between GTD, black-hole horizon microstructure, and the characterization of black-hole shadows~\cite{Quevedo:2026review,Ahmed:2026}. We briefly introduce the geometric framework and subsequently apply it to the acoustic horizon. For comprehensive reviews of GTD, we refer the reader to Ref.~\cite{Quevedo:2006xk} and, in particular, to Ref.~\cite{Quevedo:2023} for its extension to quasi-homogeneous thermodynamic systems.

In GTD, Legendre invariance is implemented by introducing a $(2n+1)$-dimensional thermodynamic phase space $\mathcal{T}$, coordinatized by $Z^{A}=\{\Psi,E^{a},I_{a}\}$, where $\Psi$ is the thermodynamic potential, $E^{a}$ are the extensive variables, and $I_{a}$ are their conjugate variables. The phase space is endowed with the canonical contact 1-form
\begin{equation}
\Theta_{G}=d\Psi-I_{a}dE^{a},
\label{eq:contact}
\end{equation}
and a Legendre-invariant metric $G$. The triplet $(\mathcal{T},\Theta_{G},G)$ defines the geometric structure of the thermodynamic phase space. Thermodynamic equilibrium states are represented by an $n$-dimensional submanifold $\mathcal{E}$, defined through the embedding $\varphi:\mathcal{E}\to\mathcal{T}$, which satisfies the equilibrium condition
\begin{equation}
\varphi^{*}(\Theta_{G})=0.
\label{eq:equilibrium}
\end{equation}
This condition naturally incorporates the first law of thermodynamics, while the pullback of the phase-space metric induces the equilibrium-space metric $g=\varphi^{*}(G)$. For a quasi-homogeneous fundamental relation $\Psi=\Psi(E^{a})$, there exist three Legendre-invariant metrics that lead to the following equilibrium-space geometries:
\begin{align}
g^{I}_{ab}&=\nu_{\Psi}\Psi\,\delta_{a}{}^{c}\frac{\partial^{2}\Psi}{\partial E^{b}\partial E^{c}},\label{eq:gI}\\
g^{II}_{ab}&=\nu_{\Psi}\Psi\,\eta_{a}{}^{c}\frac{\partial^{2}\Psi}{\partial E^{b}\partial E^{c}},\label{eq:gII}\\
g^{III}&=\sum_{a=1}^{n}\nu_{a}\left(\delta_{ad}E^{d}\frac{\partial\Psi}{\partial E^{a}}\right)\delta^{ab}\frac{\partial^{2}\Psi}{\partial E^{b}\partial E^{c}}\,dE^{a}dE^{c},\label{eq:gIII}
\end{align}
where $\eta_{ab}=\mathrm{diag}(-1,1,\ldots,1)$, $\nu_{\Psi}$ is the degree of homogeneity of the thermodynamic potential, and $\nu_{a}$ are the corresponding scaling weights entering the Euler relation. Since the fundamental relation~\eqref{eq:Mass} satisfies the quasi-homogeneous scaling relation~\eqref{eq:scaling} and the Euler relation~\eqref{eq:Euler}, with $M_{,S_{\mathrm{ac}}}=T_{\mathrm{therm}}$, the GTD metrics~\eqref{eq:gI}--\eqref{eq:gIII} can be applied to the two-dimensional equilibrium space $(S,q)$. Substituting $M=M(S,q)$, we obtain
\begin{align}
g^{I}&=M\left(M_{,SS}\,dS^{2}+M_{,qq}\,dq^{2}+2M_{,Sq}\,dS\,dq\right),\label{eq:gI2}\\
g^{II}&=M\left(-M_{,SS}\,dS^{2}+M_{,qq}\,dq^{2}\right),\label{eq:gII2}\\
g^{III}&=(2TS)M_{,SS}\,dS^{2}+(q\Phi)M_{,qq}\,dq^{2}\\ \nonumber&+(M)M_{,Sq}\,dS\,dq.\label{eq:gIII2}
\end{align}
Here, the comma denotes partial differentiation with respect to the thermodynamic variables, e.g., $M_{,ab}=\partial^{2}M/\partial E^{a}\partial E^{b}$, where $E^{a}=(S,q)$. For compactness, we henceforth use $S$ and $T$ to denote the acoustic horizon entropy and thermodynamic temperature, respectively. The associated Ricci scalars $\mathcal{R}^{I}$, $\mathcal{R}^{II}$, and $\mathcal{R}^{III}$ encode the geometric properties of thermodynamic interactions, as proposed in Refs.~\cite{Ladino:2024,Ladino:2025}. In this work, we focus exclusively on the geometry induced by $g^{II}$, since different GTD metrics can be related through changes in the thermodynamic representation, thereby describing equivalent geometric representations of the same thermodynamic system (see Ref.~\cite{Ladino:2026} for details). The $g^{II}$ metric is diagonal in the thermodynamic coordinates $(S,q)$ and can be written as
\begin{equation}
g^{II}=E(S,q)\,dS^{2}+G(S,q)\,dq^{2},
\label{eq:gIIEG}
\end{equation}
where
\begin{equation}
E=-MM_{,SS},\qquad G=MM_{,qq}.
\label{eq:EG}
\end{equation}
The corresponding Ricci scalar is obtained from the contraction $\mathcal{R}^{II}=g^{ij}R_{ij}$ and, for a two-dimensional diagonal metric, reads
\begin{widetext}
\begin{equation}
\mathcal{R}^{II}=-\frac{1}{2E^{2}G^{2}}\left[2EG\left(E_{,qq}+G_{,SS}\right)-EE_{,q}G_{,q}-E\left(G_{,S}\right)^{2}-GE_{,S}G_{,S}-G\left(E_{,q}\right)^{2}\right].
\label{eq:RII}
\end{equation}
Substituting the fundamental relation~\eqref{eq:Mass} into Eq.~\eqref{eq:RII}, and introducing the dimensionless entropy $x\equiv S/(\pi q^{2})$, we obtain
\begin{equation}
\mathcal{R}^{II}=\frac{8\,{q}\,(1+x)^{3/2}}{M^{3}}\,\frac{\mathcal{P}(x,\zeta)}{\zeta^{2}\mathcal{A}(x,\zeta)^{2}\mathcal{B}(x,\zeta)^{2}}.
\label{eq:RIIx}
\end{equation}
The functions in the denominator are
\begin{align}
\mathcal{A}(x,\zeta)&=(3\Delta_{\zeta}-7)x^{3}+(12\Delta_{\zeta}-10)x^{2}+(15\Delta_{\zeta}-15)x+6\Delta_{\zeta}-6,\label{eq:A}\\
\mathcal{B}(x,\zeta)&=(1-\Delta_{\zeta})x^{4}+(2\Delta_{\zeta}-8)x^{3}+(15\Delta_{\zeta}-15)x^{2}+(20\Delta_{\zeta}-20)x+8\Delta_{\zeta}-8.\label{eq:B}
\end{align}
Here, $\Delta_{\zeta}$ is defined in Eq.~\eqref{eq:Delta}. The numerator polynomial is expressed as
\begin{equation}
\mathcal{P}(x,\zeta)=P_{0}(x)+\Delta_{\zeta}P_{\Delta}(x)+\zeta\Delta_{\zeta}P_{\zeta\Delta}(x)+\zeta P_{\zeta}(x)+\zeta^{2}P_{\zeta^{2}}(x)+\zeta^{2}\Delta_{\zeta}P_{\Delta\zeta^{2}}(x),
\label{eq:Pcal}
\end{equation}
where
\begin{align}
P_{0}(x)=&\;69x^{13}+1392x^{12}+9513x^{11}+32556x^{10}+59466x^{9}+39600x^{8}-73350x^{7}-236664x^{6}\nonumber\\
&-331983x^{5}-293664x^{4}-174819x^{3}-69012x^{2}-16512x-1824,\label{eq:P0}\\
P_{\Delta}(x)=&-9x^{13}-198x^{12}-1485x^{11}-5652x^{10}-11970x^{9}-11988x^{8}+5454x^{7}+36720x^{6}\nonumber\\
&+59211x^{5}+55530x^{4}+33471x^{3}+12852x^{2}+2880x+288,\label{eq:PD}\\
P_{\zeta\Delta}(x)=&\;55x^{13}+1072x^{12}+6741x^{11}+20808x^{10}+32844x^{9}+10848x^{8}-66564x^{7}-164676x^{6}\nonumber\\
&-212835x^{5}-181256x^{4}-107057x^{3}-43116x^{2}-10752x-1248,\label{eq:PzD}\\
P_{\zeta}(x)=&-105x^{13}-2062x^{12}-12075x^{11}-34996x^{10}-50500x^{9}-4860x^{8}+131116x^{7}+292816x^{6}\nonumber\\
&+364893x^{5}+305546x^{4}+179887x^{3}+73188x^{2}+18624x+2208,\label{eq:Pz}\\
P_{\zeta^{2}}(x)=&\;25x^{13}+495x^{12}+2651x^{11}+7106x^{10}+8833x^{9}-2970x^{8}-32231x^{7}-64062x^{6}\nonumber\\
&-76013x^{5}-62145x^{4}-36415x^{3}-15036x^{2}-3936x-480,\label{eq:Pz2}\\
P_{\Delta\zeta^{2}}(x)=&-25x^{13}-495x^{12}-2651x^{11}-7106x^{10}-8833x^{9}+2964x^{8}+32231x^{7}+64062x^{6}\nonumber\\
&+76013x^{5}+62145x^{4}+36415x^{3}+15036x^{2}+3936x+480.\label{eq:PDz2}
\end{align}
\end{widetext}
The scalar curvature~\eqref{eq:RIIx} describes the thermodynamic geometry associated with the $g^{II}$ metric. Its singularities are determined by the zeros of the denominator, whereas the zeros of $\mathcal{P}(x,\zeta)$ correspond to vanishing thermodynamic curvature. To clarify the thermodynamic significance of these singularities, we examine two response functions derived from the fundamental relation. The thermal heat capacity at fixed $q$ is given by
\begin{equation}
C_{q}\equiv T\left(\frac{\partial S}{\partial T}\right)_{q}=\frac{T}{M_{,SS}}=2\pi q^{2}\,\frac{x(1+x)\mathcal{N}(x,\zeta)}{\mathcal{B}(x,\zeta)},
\label{eq:Cq}
\end{equation}
where
\begin{equation}
\mathcal{N}(x,\zeta)=(\Delta_{\zeta}-1)x^{3}+{2}x^{2}-3(\Delta_{\zeta}-1)x-2(\Delta_{\zeta}-1).
\label{eq:N}
\end{equation}
Similarly, the electric susceptibility at constant entropy is defined as
\begin{equation}
\kappa_{S}\equiv\left(\frac{\partial q}{\partial\Phi}\right)_{S}=\frac{1}{M_{,qq}}={-\frac{4qx(1+x)^{5/2}}{\mathcal{A}(x,\zeta)}},
\label{eq:kappaS}
\end{equation}
where $\Phi$ is the electric potential defined in Eq.~\eqref{eq:Ttherm}, and the functions $\mathcal{A}(x,\zeta)$ and $\mathcal{B}(x,\zeta)$ are given in Eqs.~\eqref{eq:A}--\eqref{eq:B}. {Since $\mathcal{N}(x,\zeta)$ is, up to a sign, the numerator of the thermodynamic temperature, the heat capacity vanishes exactly where $T=0$.} Thus, the zeros of $\mathcal{B}(x,\zeta)$ and $\mathcal{A}(x,\zeta)$ determine the divergences of the heat capacity and $\kappa_{S}$, respectively. Since both functions also appear in the denominator of $\mathcal{R}^{II}$, the singularities of the thermodynamic curvature are directly related to the divergences of these response functions.

\begin{figure*}[t]
\centering
\begin{minipage}[t]{0.48\textwidth}
\centering
\includegraphics[width=\textwidth]{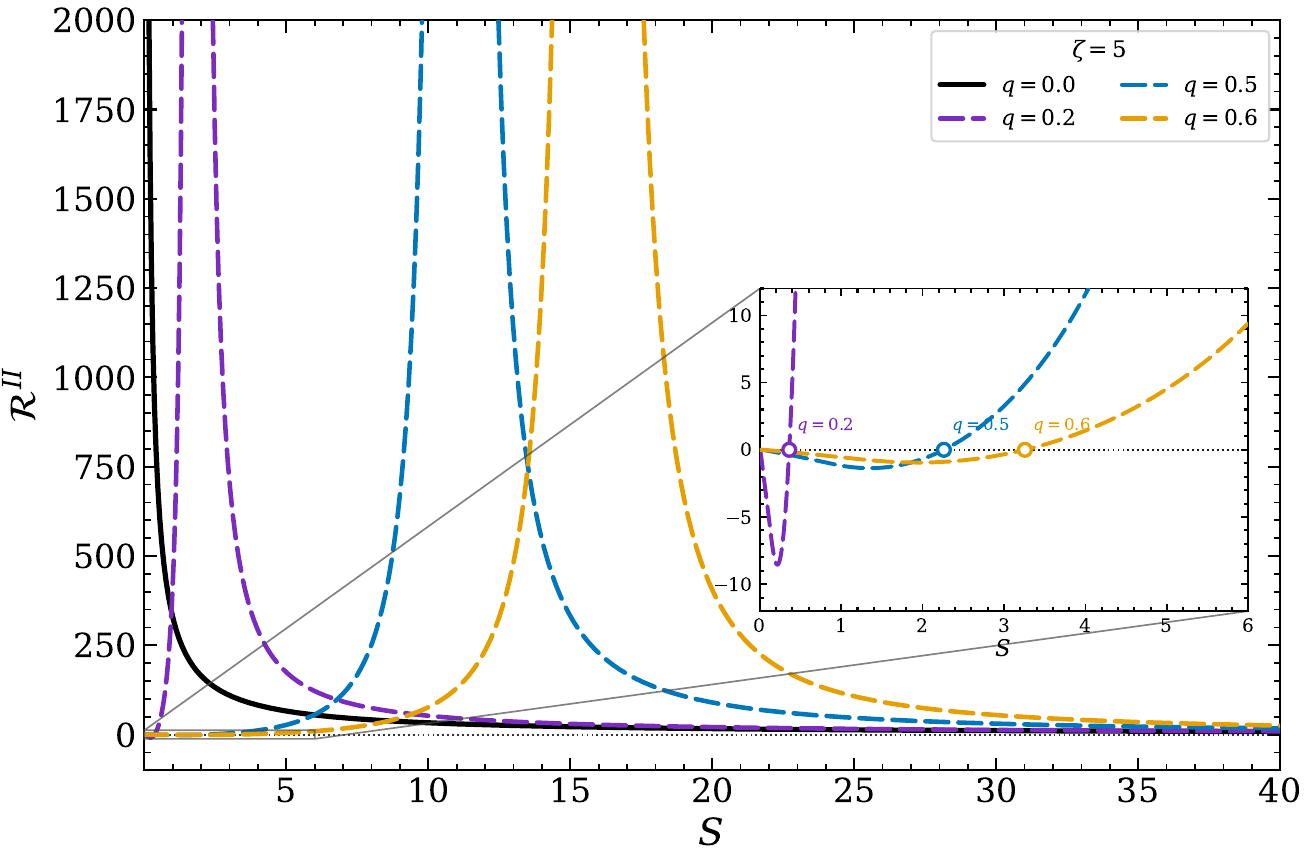}
\centerline{(a)}
\end{minipage}
\hfill
\begin{minipage}[t]{0.48\textwidth}
\centering
\includegraphics[width=\textwidth]{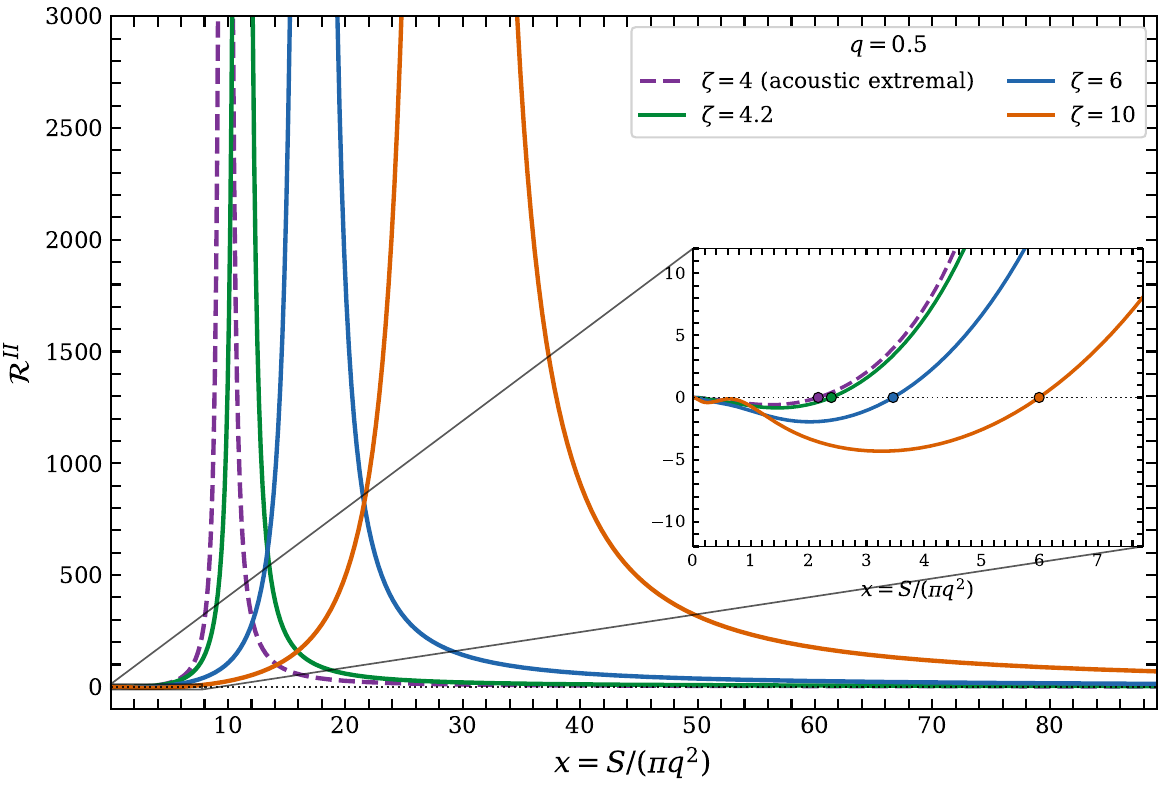}
\centerline{(b)}
\end{minipage}

\vspace{3mm}

\begin{minipage}[t]{0.48\textwidth}
\centering
\includegraphics[width=\textwidth]{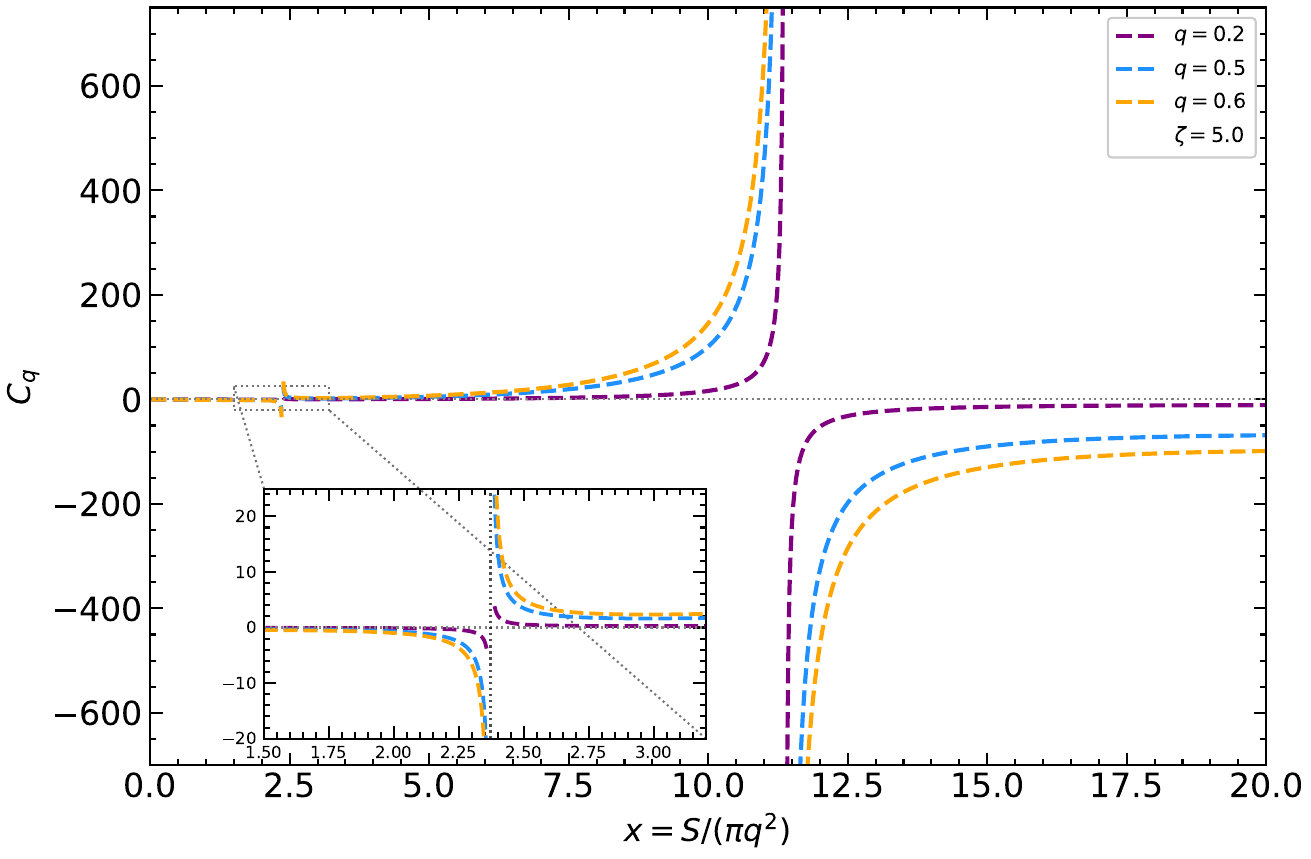}
\centerline{(c)}
\end{minipage}
\hfill
\begin{minipage}[t]{0.48\textwidth}
\centering
\includegraphics[width=\textwidth]{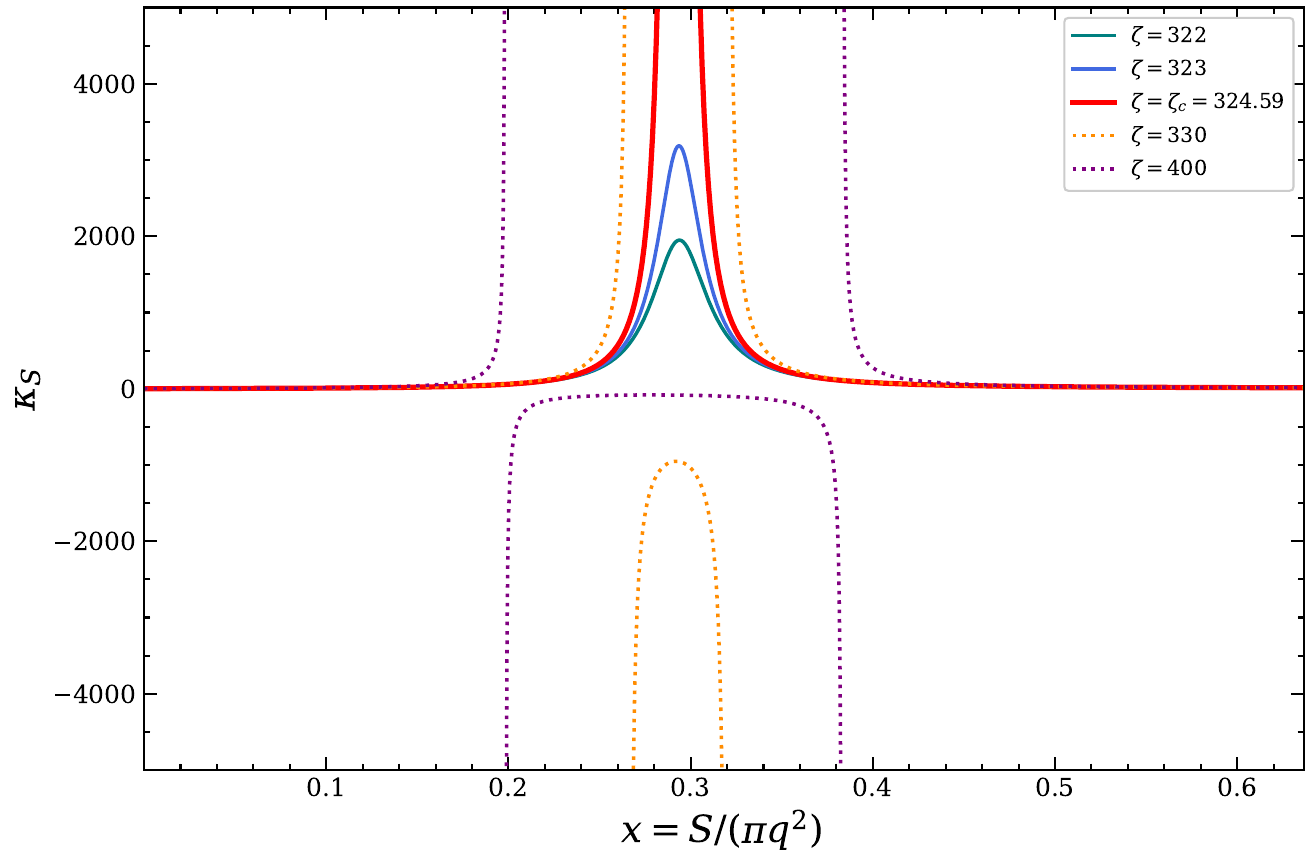}
\centerline{(d)}
\end{minipage}
\caption{Geometric and thermodynamic properties of the acoustic black hole: (a) $\mathcal{R}^{II}$ versus $S$ for varying $q$ at fixed $\zeta$; (b) $\mathcal{R}^{II}$ versus $x=S/(\pi q^2)$ for varying $\zeta$ at fixed $q$; (c) $C_q$ versus $x$ for varying $q$; and (d) $\kappa_S$ versus $x$ for varying $\zeta$.}
\label{fig:GTD}
\end{figure*}

Figures~\ref{fig:GTD}(a) and~\ref{fig:GTD}(b) illustrate the dependence of the curvature on $S$ for varying $q$ and $\zeta$, respectively. In Fig.~\ref{fig:GTD}(a), the thermodynamic instability persists for every $q\neq0$. Similarly, varying $\zeta$ preserves the same qualitative behavior, producing only a displacement of the curvature profiles. These results show that tuning the acoustic parameter $\zeta$ does not introduce new singularities in the physically relevant equilibrium space, {in agreement with the thermodynamic topology of Sec.~\ref{subsec:topology}, where the background charge alone fixes the topological class of the acoustic horizon.}

A complementary perspective is provided by Fig.~\ref{fig:GTD}(c), which displays the heat capacity $C_{q}$. Its divergences exhibit a one-to-one correspondence with those of the GTD Ricci scalar, further supporting the connection between thermodynamic instabilities and curvature singularities. At low entropy, both quantities exhibit an additional divergence, which corresponds to states with negative thermodynamic temperature, $T<0$. Finally, Fig.~\ref{fig:GTD}(d) shows the behavior of the electric susceptibility. For $\zeta\gtrsim324$, additional divergences emerge, indicating a richer structure of the response function. These divergences are absent in the original ABG black hole, indicating that they are induced by the tuning parameter $\zeta$ and constitute a purely acoustic-geometry effect, and they are also identified by the GTD formalism, although they correspond to states characterized by $T<0$.

\begin{figure*}[t]
\centering
\begin{minipage}[t]{0.48\textwidth}
\centering
\includegraphics[width=\textwidth]{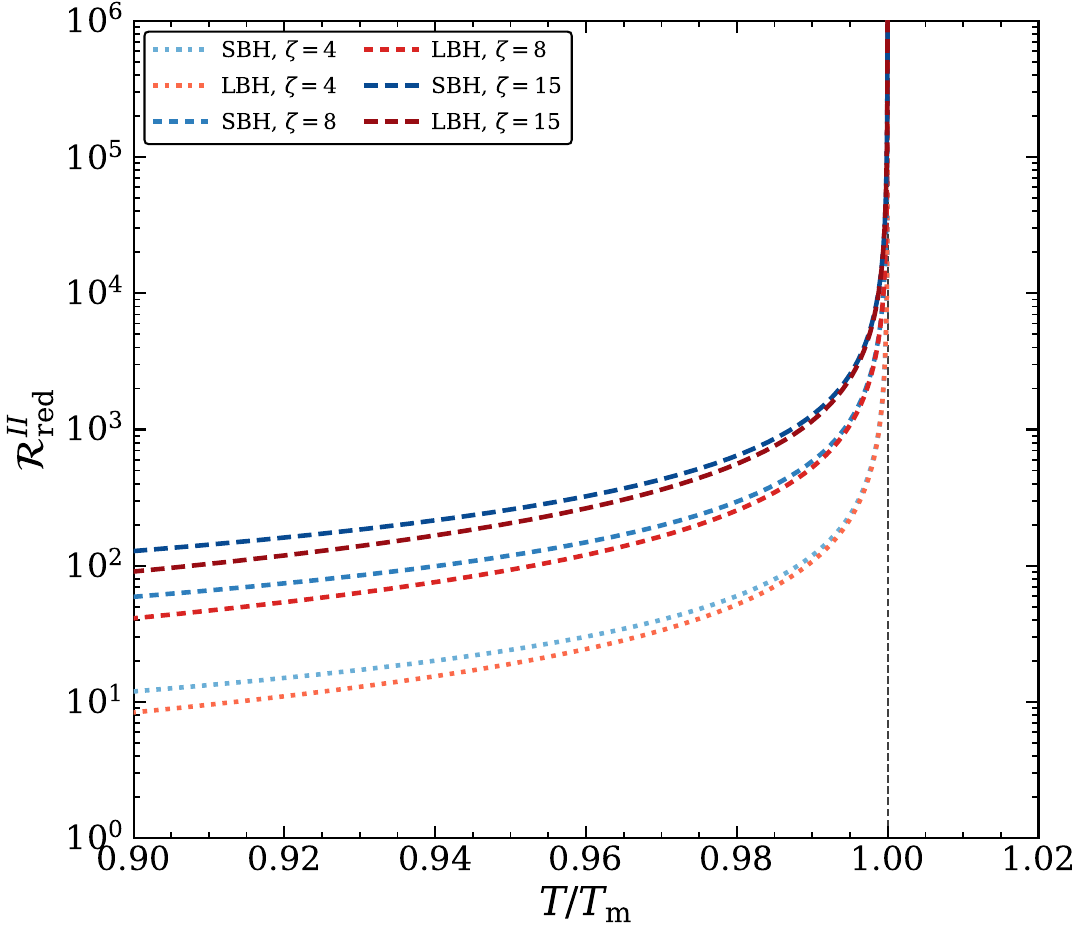}
\centerline{(a)}
\end{minipage}
\hfill
\begin{minipage}[t]{0.48\textwidth}
\centering
\includegraphics[width=\textwidth]{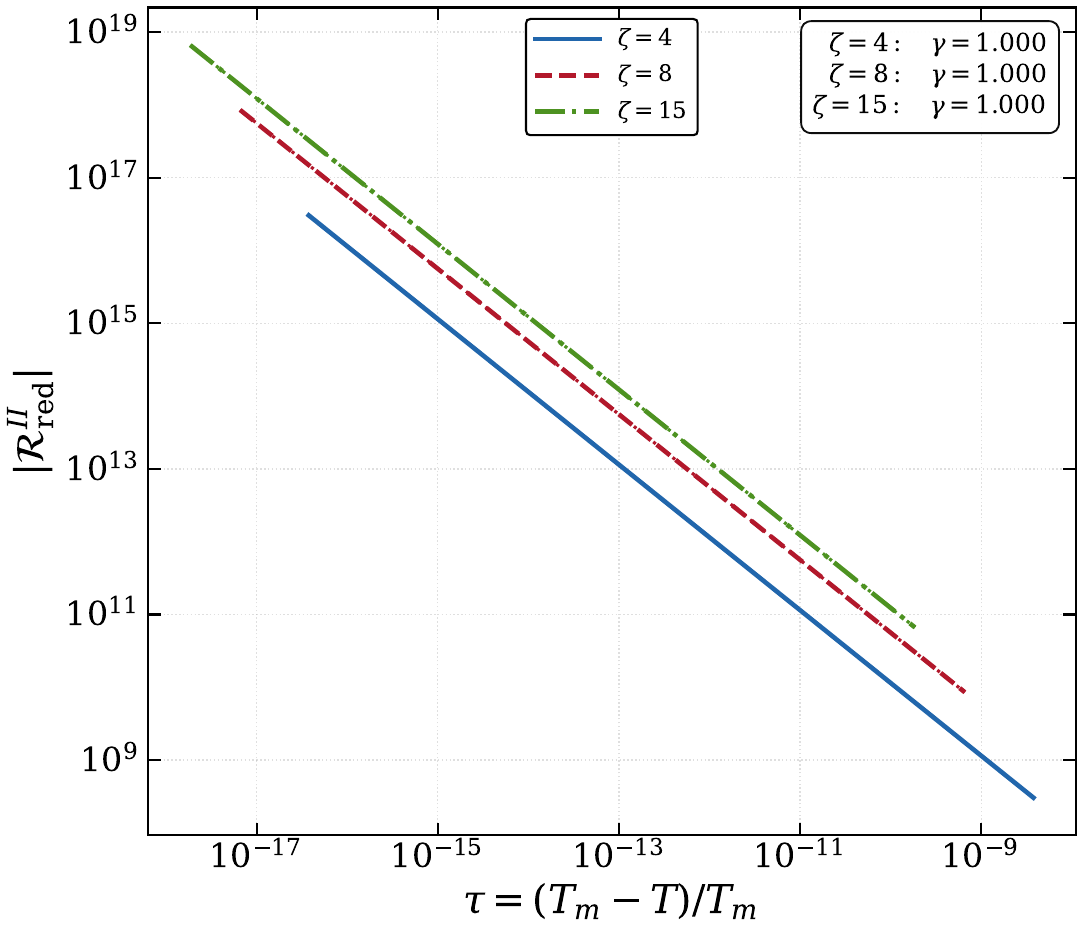}
\centerline{(b)}
\end{minipage}

\vspace{3mm}

\begin{minipage}[t]{0.48\textwidth}
\centering
\includegraphics[width=\textwidth]{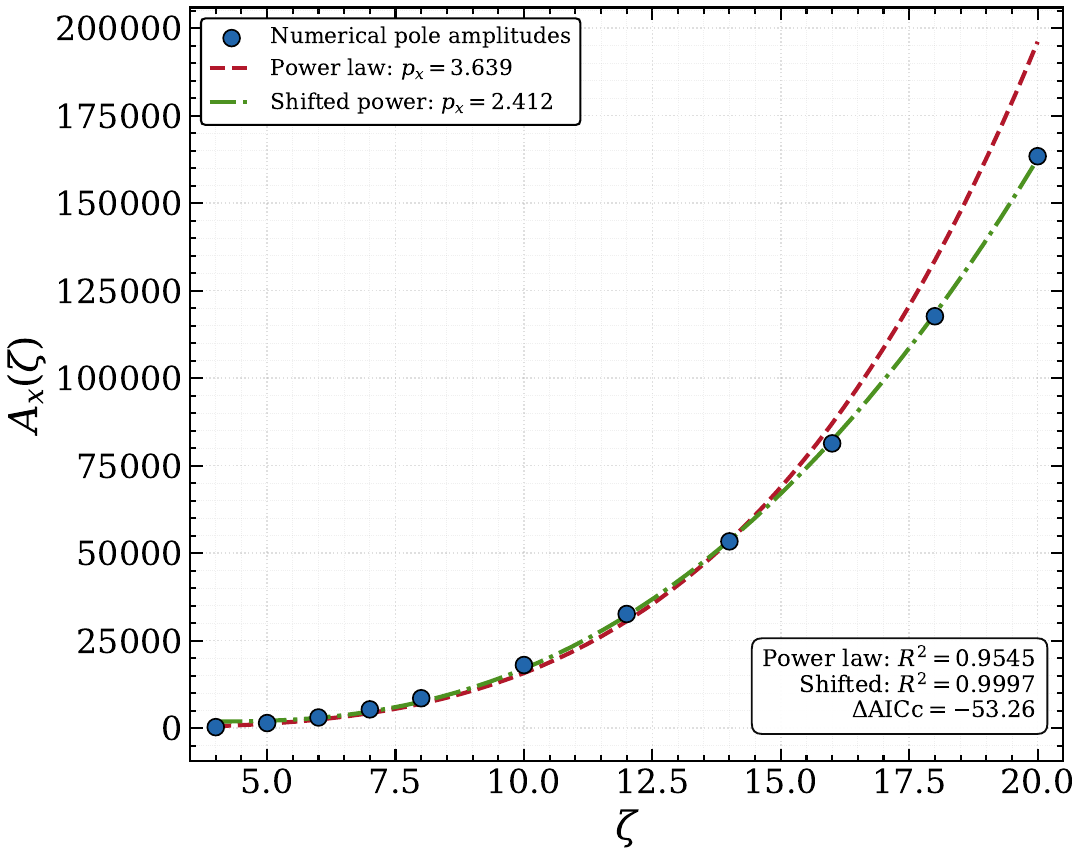}
\centerline{(c)}
\end{minipage}
\hfill
\begin{minipage}[t]{0.48\textwidth}
\centering
\includegraphics[width=\textwidth]{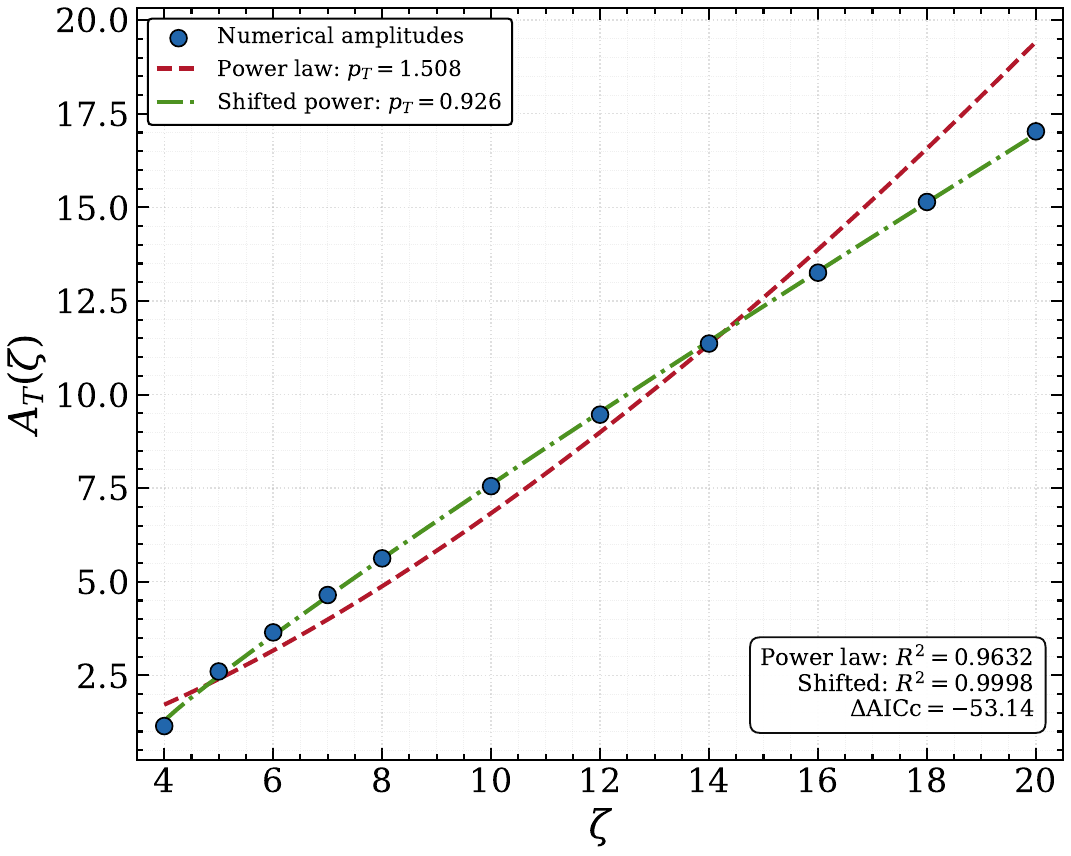}
\centerline{(d)}
\end{minipage}
\caption{Critical behavior of the GTD Ricci scalar and its associated amplitudes. (a) Reduced Ricci scalar $\mathcal{R}^{II}_{\mathrm{red}}$ as a function of $T/T_{m}$ for different values of $\zeta$, considering the SBH and LBH branches. (b) Log-log plot of $|\mathcal{R}^{II}_{\mathrm{red}}|$ as a function of the reduced temperature $\tau=(T_{m}-T)/T_{m}$, showing the critical exponent $\gamma=1$. (c) Critical pole amplitude $A_{x}(\zeta)$ and (d) temperature amplitude $A_{T}(\zeta)$, together with their power-law and shifted power-law fits.}
\label{fig:critical}
\end{figure*}

Finally, we characterize the critical behavior of the thermodynamic curvature in the vicinity of the spinodal point, $x=x_{m}$, where $x_{m}$ denotes the location of the local maximum of the thermodynamic temperature, $T_{m}=T(x_{m})$. This point also corresponds to the divergence of the thermal heat capacity. Figure~\ref{fig:critical}(a) shows the reduced GTD curvature as a function of the normalized temperature $T/T_{m}$ for different values of $\zeta$, considering both the small black hole (SBH) and large black hole (LBH) branches~\cite{Ladino:2026}. Following the approach first proposed in Ref.~\cite{RomeroFigueroa:2026b}, in the vicinity of the spinodal point, the GTD curvature exhibits a power-law divergence of the form
\begin{equation}
\mathcal{R}^{II}_{\mathrm{red}}\sim A_{x}(\zeta)\left|x-x_{m}\right|^{-m},
\label{eq:pole}
\end{equation}
\begin{table*}[t]
\caption{Summary of the critical exponents and amplitude scaling laws obtained from the GTD curvature near the spinodal point.}
\label{tab:critical}
\begin{ruledtabular}
\begin{tabular}{lcc}
Quantity & Functional form & Exponent\\
\hline
Pole order & $\mathcal{R}^{II}_{\mathrm{red}}\sim A_{x}(\zeta)|x-x_{m}|^{-m}$ & $m=2$\\
Temperature scaling & $\mathcal{R}^{II}_{\mathrm{red}}\sim A_{T}(\zeta)\tau^{-\gamma}$ & $\gamma=1$\\
$A_{x}(\zeta)$ & $B_{x}\zeta^{p_{x}}$ & $p_{x}=3.639$\\
$A_{x}(\zeta)$ & $A_{x,c}+B_{x}(\zeta-4)^{p_{x}}$ & $p_{x}=2.412$\\
$A_{T}(\zeta)$ & $B_{T}\zeta^{p_{T}}$ & $p_{T}=1.508$\\
$A_{T}(\zeta)$ & $A_{T,c}+B_{T}(\zeta-4)^{p_{T}}$ & $p_{T}=0.926$\\
\end{tabular}
\end{ruledtabular}
\end{table*}

where $m$ is the pole exponent and $A_{x}(\zeta)$ is the corresponding critical amplitude. The Laurent expansion of the scalar curvature~\eqref{eq:RIIx} around the spinodal point yields $m=2$, corresponding to a second-order pole. To express this divergence in terms of temperature, we introduce the reduced temperature
\begin{equation}
\tau=\frac{T_{m}-T}{T_{m}}.
\label{eq:taured}
\end{equation}
Since this maximum is nondegenerate, the temperature admits the expansion
\begin{equation}
T_{m}-T\simeq-\frac{1}{2}T''(x_{m})\left(x-x_{m}\right)^{2},
\label{eq:Texp}
\end{equation}
which leads to
\begin{equation}
\tau\simeq C(\zeta)\left(x-x_{m}\right)^{2},\qquad C(\zeta)=-\frac{T''(x_{m})}{2T_{m}}.
\label{eq:Czeta}
\end{equation}
Consequently, the GTD curvature can be expressed in terms of the reduced temperature as
\begin{equation}
\mathcal{R}^{II}_{\mathrm{red}}\sim A_{T}(\zeta)\,\tau^{-\gamma},
\label{eq:gammalaw}
\end{equation}
where $A_{T}(\zeta)$ is the critical amplitude in the temperature representation and $\gamma$ is the corresponding critical exponent. Comparing Eqs.~\eqref{eq:pole} and~\eqref{eq:Czeta}, we obtain
\begin{equation}
\gamma=\frac{m}{2}=1.
\label{eq:gamma}
\end{equation}
Independently, a numerical log-log analysis of the curvature as a function of the reduced temperature, shown in Fig.~\ref{fig:critical}(b), yields $\gamma=1$ for all considered values of $\zeta$, thus providing an independent numerical confirmation of the analytical result.

Figures~\ref{fig:critical}(c) and~\ref{fig:critical}(d) display the critical amplitudes $A_{x}(\zeta)$ and $A_{T}(\zeta)$, respectively. To characterize their dependence on the acoustic tuning parameter, we consider both simple and shifted power-law fits, whose functional forms and corresponding exponents are summarized in Table~\ref{tab:critical}. Regardless of the fitting model, both amplitudes exhibit a clear increasing behavior with $\zeta$. This result indicates that the strength of the GTD curvature divergence becomes progressively larger as the acoustic tuning parameter increases. Such a dependence provides an important fingerprint of the acoustic geometry, revealing that $\zeta$ controls the intensity of the curvature singularity. In contrast, the critical exponents $m=2$ and $\gamma=1$ remain unchanged, showing that the acoustic tuning parameter modifies the amplitude of the divergence without affecting its underlying critical scaling.

\section{Conclusions}
\label{sec:conclusions}

{We have constructed acoustic charged black holes on the regular Ay\'on-Beato--Garc\'{\i}a spacetime and analyzed them as effective geometries, from their horizon structure to the energy content of their effective source and their thermodynamics. The acoustic metric inherits the regular de Sitter core of the background and displays up to six horizons, of which the inner and outer acoustic horizons are physical and coalesce at the acoustic extremality. The flow itself, however, is not hydrodynamically regular at the center, so that our results isolate the consequences of geometric regularity on the acoustic counterpart and provide a benchmark for future hydrodynamically regular constructions.}

{The central result concerns the energy conditions of the effective source of the acoustic geometry. Two general identities relate the energy conditions of the acoustic source to those of any background at its horizons and at the points where the mass function vanishes, and an exact root-counting method based on Sturm sequences maps the regions of the charge--tuning-parameter plane where the weak and dominant energy conditions hold at every radius. For horizonless backgrounds, the ABG acoustic geometry satisfies both conditions in an almost vertical strip that includes the regular center, and the acoustic flow restores the dominant energy condition that the ABG background violates at large distances. This behavior is specific to the regular background: on Schwarzschild backgrounds the null energy condition fails near the optical horizon for every tuning parameter, and on horizonless Reissner--Nordstr\"om backgrounds the dominant condition fails wherever the mass function vanishes. For black-hole backgrounds, the ABG region of validity extends to larger tuning parameters and, in units of the extremal charge, to smaller charges than its Reissner--Nordstr\"om counterpart.}

{On the thermodynamic side, the outer acoustic horizon displays a Davies-type maximum of its temperature, a quasi-homogeneous mass representation with its associated Smarr relation, and a Komar--Smarr relation in which the trace of the effective source contributes a work term. The acoustic Hawking temperature differs from the temperature conjugate to the area entropy in the mass representation, a feature shared with regular black holes sourced by nonlinear electrodynamics. Geometrothermodynamics captures the phase structure through curvature singularities that track the divergences of the heat capacity and of the electric susceptibility. Near the spinodal point the curvature diverges with exponents that are independent of the tuning parameter, while the critical amplitudes grow with it, so that the acoustic flow controls the strength of the divergence without altering its universality.}

{Finally, regarding the outer acoustic horizons as topological defects of a generalized free energy built with the acoustic Hawking temperature, every charged configuration contains a small stable and a large unstable acoustic horizon, which places the system in the same topological class as the Reissner--Nordstr\"om black hole and the ABG background, whereas the neutral limit belongs to the Schwarzschild class. The background charge is therefore the only parameter that changes the topological class, and the tuning parameter determines the generation point of the defects, which attains its lowest value at an intermediate flow configuration and thereby fixes the highest temperature reachable by a locally stable acoustic horizon. Extending this program to other regular backgrounds, and to flows that are regular from the hydrodynamic point of view, will make it possible to separate the universal features of acoustic thermodynamics from those induced by the specific nonlinear electrodynamics source.}

\begin{acknowledgments}
L.B. acknowledges support from DIUFRO through  the project: DI24-0087. S.F. was supported by ANID-Subdirecci\'on de Capital Humano/Mag\'ister Nacional/2026-22262207. CRF acknowledges support from Conahcyt-Mexico, grant No. 4003366.
J.R.V. is partially supported by the Centro de F\'{i}sica Te\'{o}rica de Valpara\'{i}so (CeFiTeV).
\end{acknowledgments}

\appendix
\section{Acoustic black hole in a curved spacetime}
\label{app:acoustic}

Following Ref.~\cite{Ge:2019our} we consider the Gross-Pitaevskii equation to describe a superfluid in a curved spacetime. The Gross-Pitaevskii action that describes a complex scalar field $\phi$ is given by~\cite{Gross:1961,Pitaevskii:1961}
\begin{equation}
S=\int d^{4}x\sqrt{-g}\left(g^{\mu\nu}\partial_{\mu}\phi^{*}\partial_{\nu}\phi+m^{2}|\phi|^{2}-\frac{b}{2}|\phi|^{4}\right),
\label{eq:GPaction}
\end{equation}
where $b$ is a coupling constant, $m^{2}$ is a parameter that depends on the temperature as $m^{2}\sim(T-T_{c})$, $T$ is the temperature of the superfluid and $T_{c}$ is the critical temperature of phase transitions. The metric of the static background spacetime where the scalar field $\phi$ (the fluid) propagates is assumed to be of the following form
\begin{equation}
ds_{b}^{2}=g_{tt}dt^{2}+g_{rr}dr^{2}+g_{\vartheta\vartheta}d\vartheta^{2}+g_{\phi\phi}d\phi^{2},
\label{eq:bgmetric}
\end{equation}
where
\begin{equation}
-g_{tt}=g_{rr}^{-1}=f(r)=1-\frac{2m(r)}{r},
\label{eq:fm}
\end{equation}
$m(r)$ is the mass function defined by the background spacetime and
\begin{equation}
g_{\vartheta\vartheta}=r^{2}\quad\text{and}\quad g_{\phi\phi}=r^{2}\sin^{2}\vartheta.
\label{eq:angular}
\end{equation}
Writing the scalar field in polar form
\begin{equation}
\phi=\sqrt{\rho(\vec{x},t)}\,e^{i\theta(\vec{x},t)}
\label{eq:polar}
\end{equation}
allows us to rewrite the Lagrangian density as
\begin{equation}
\begin{split}
\mathcal{L}=&\sqrt{-g}\left(g^{\mu\nu}\partial_{\mu}\sqrt{\rho}\,\partial_{\nu}\sqrt{\rho}+\rho\,g^{\mu\nu}\partial_{\mu}\theta\partial_{\nu}\theta\right.\\
&\left.+m^{2}\rho-\frac{b}{2}\rho^{2}\right).
\end{split}
\label{eq:Lagrangian}
\end{equation}
So the equations of motion are
\begin{equation}
\begin{split}
&\partial_{\mu}\left(\sqrt{-g}g^{\mu\nu}\partial_{\nu}\sqrt{\rho}\right)-\sqrt{\rho}\sqrt{-g}g^{\mu\nu}\partial_{\mu}\theta\partial_{\nu}\theta\\
&-m^{2}\sqrt{-g}\sqrt{\rho}+b\sqrt{-g}\rho^{3/2}=0,
\end{split}
\label{eq:EOM1}
\end{equation}
\begin{equation}
\partial_{\mu}\left(\sqrt{-g}g^{\mu\nu}\rho\,\partial_{\nu}\theta\right)=0.
\label{eq:continuity}
\end{equation}
The acoustic black hole metric can be obtained by considering fluctuations $(\rho_{1},\theta_{1})$ around the background $(\rho_{0},\theta_{0})$, then $\rho=\rho_{0}+\epsilon\rho_{1}$ and $\theta=\theta_{0}+\epsilon\theta_{1}$. The first term of Eq.~\eqref{eq:EOM1} can be neglected~\cite{Anacleto:2023}, resulting in the following leading-order equation
\begin{equation}
b\rho_{0}=-\partial^{\nu}\theta_{0}\partial_{\nu}\theta_{0}+m^{2}.
\label{eq:leading}
\end{equation}
Considering the case in which $T=T_{c}$, that is, $m^{2}=0$, from Eq.~\eqref{eq:EOM1} we also obtain a sub-leading order equation
\begin{equation}
\frac{b\rho_{1}}{2}=-g^{\mu\nu}\partial_{\mu}\theta_{0}\partial_{\nu}\theta_{1}.
\label{eq:subleading}
\end{equation}
If it is replaced in Eq.~\eqref{eq:continuity} we get
\begin{equation}
\begin{split}
&\frac{b}{2}\partial_{\mu}\left(\sqrt{-g}g^{\mu\nu}\left(\rho_{1}\partial_{\nu}\theta_{0}+\rho_{0}\partial_{\nu}\theta_{1}\right)\right)\\
&=\partial_{\mu}\left(\sqrt{-g}g^{\mu\nu}\left(-\partial_{\nu}\theta_{0}\partial^{\lambda}\theta_{0}\partial_{\lambda}\theta_{1}+\frac{b\rho_{0}}{2}\partial_{\nu}\theta_{1}\right)\right)=0.
\end{split}
\label{eq:fluct}
\end{equation}
This last equation takes the form of a Klein-Gordon equation
\begin{equation}
\partial_{\mu}\left(\sqrt{-\mathcal{G}}\,\mathcal{G}^{\mu\nu}\partial_{\nu}\theta_{1}\right)=0,
\label{eq:KG}
\end{equation}
where $\mathcal{G}$ is the determinant of the metric tensor $\mathcal{G}^{\mu\nu}$ which establishes the form of the propagation of the phase fluctuation. Hence, considering the fluid four-velocity as $v_{\mu}=(-\partial_{t}\theta_{0},\partial_{i}\theta_{0})$, with $i=r,\vartheta,\phi$, and that the speed of sound is defined as $c_{s}^{2}=b\rho_{0}/2$, we can write
\begin{widetext}
\begin{equation}
\sqrt{-\mathcal{G}}\,\mathcal{G}^{\mu\nu}=\sqrt{-g}\left(\begin{array}{c|c}
g^{tt}\left(c_{s}^{2}-v_{t}v^{t}\right) & v^{i}v^{t}\\ \hline
v^{i}v^{t} & g^{ii}\left(c_{s}^{2}\delta^{ij}-v_{i}v^{j}\right)
\end{array}\right),
\label{eq:Gupper}
\end{equation}
which means that
\begin{equation}
\mathcal{G}_{\mu\nu}=\frac{c_{s}}{\sqrt{c_{s}^{2}-v_{\mu}v^{\mu}}}\left(\begin{array}{c|c}
g_{tt}\left(c_{s}^{2}-v^{2}\right) & -v_{i}v_{t}\\ \hline
-v_{i}v_{t} & g_{ii}\left(c_{s}^{2}-v_{\mu}v^{\mu}\right)\delta^{ij}+v_{i}v_{j}
\end{array}\right).
\label{eq:Glower}
\end{equation}
By assuming that $v_{\vartheta}=v_{\phi}=0$ one obtains
\begin{equation}
\begin{split}
\mathcal{G}_{\mu\nu}dx^{\mu}dx^{\nu}=&\frac{c_{s}}{\sqrt{c_{s}^{2}-v_{\mu}v^{\mu}}}\Big[g_{tt}\left(c_{s}^{2}-v_{r}v^{r}\right)dt^{2}-2v_{r}v_{t}\,dt\,dr\\
&+g_{rr}\left(c_{s}^{2}-v_{t}v^{t}\right)dr^{2}+g_{\vartheta\vartheta}\left(c_{s}^{2}-v_{\mu}v^{\mu}\right)d\vartheta^{2}\\
&+g_{\phi\phi}\left(c_{s}^{2}-v_{\mu}v^{\mu}\right)d\phi^{2}\Big].
\end{split}
\label{eq:Gline}
\end{equation}
At this point, we can derive the line element of a static acoustic black hole in the spacetime background~\eqref{eq:bgmetric} by assuming that $v_{\vartheta}=v_{\phi}=0$ and making the change of coordinates
\begin{equation}
dt\to dt+\frac{v_{t}v_{r}}{g_{tt}\left(c_{s}^{2}-v_{r}v^{r}\right)}\,dr.
\label{eq:coordchange}
\end{equation}
Thus we find
\begin{equation}
\begin{split}
ds_{ac}^{2}=&\;\mathcal{G}_{\mu\nu}dx^{\mu}dx^{\nu}\\
=&\;c_{s}\sqrt{c_{s}^{2}-v_{\mu}v^{\mu}}\Bigg[\frac{c_{s}^{2}-v_{r}v^{r}}{c_{s}^{2}-v_{\mu}v^{\mu}}\,g_{tt}dt^{2}+\frac{c_{s}^{2}}{c_{s}^{2}-v_{r}v^{r}}\,g_{rr}dr^{2}\\
&+g_{\vartheta\vartheta}d\vartheta^{2}+g_{\phi\phi}d\phi^{2}\Bigg].
\end{split}
\label{eq:acfull}
\end{equation}
By rescaling and using Eq.~\eqref{eq:leading} when $T=T_{c}$ one obtains
\begin{equation}
ds_{ac}^{2}=(1-v_{r}v^{r})g_{tt}dt^{2}+\frac{1}{1-v_{r}v^{r}}g_{rr}dr^{2}+r^{2}\left(d\vartheta^{2}+\sin^{2}\vartheta\, d\phi^{2}\right),
\label{eq:acrescaled}
\end{equation}
\end{widetext}
\noindent where we have also set $\sqrt{3}\,c_{s}^{2}=1$. With the velocities~\eqref{eq:vt} and~\eqref{eq:vr}, Eq.~\eqref{eq:acrescaled} gives the acoustic line element~\eqref{eq:acmetric} with the metric function~\eqref{eq:Fgeneral}. Acoustic horizons exist only for $\zeta\geq4$.

\bibliography{refs}

@article{Unruh:1980cg,
  author  = {Unruh, W. G.},
  title   = {Experimental black hole evaporation},
  journal = {Phys. Rev. Lett.},
  volume  = {46},
  pages   = {1351--1353},
  year    = {1981},
  doi     = {10.1103/PhysRevLett.46.1351}
}

@article{Hawking:1974rv,
  author  = {Hawking, S. W.},
  title   = {Black hole explosions},
  journal = {Nature},
  volume  = {248},
  pages   = {30--31},
  year    = {1974},
  doi     = {10.1038/248030a0}
}

@article{Solnyshkov:2019,
  author  = {Solnyshkov, D. D. and Leblanc, C. and Koniakhin, S. V. and Bleu, O. and Malpuech, G.},
  title   = {Quantum analogue of a {Kerr} black hole and the {Penrose} effect in a {Bose-Einstein} condensate},
  journal = {Phys. Rev. B},
  volume  = {99},
  pages   = {214511},
  year    = {2019},
  doi     = {10.1103/PhysRevB.99.214511}
}

@article{Zhang:2023,
  author  = {Zhang, R. and Lv, C. and Zhou, Q.},
  title   = {Analogue Black Holes in Reactive Molecules},
  journal = {Chin. Phys. Lett.},
  volume  = {40},
  pages   = {050401},
  year    = {2023},
  doi     = {10.1088/0256-307X/40/5/050401}
}

@article{Morresi:2020,
  author  = {Morresi, T. and Binosi, D. and Simonucci, S. and Piergallini, R. and Roche, S. and Pugno, N. M. and Taioli, S.},
  title   = {Exploring event horizons and {Hawking} radiation through deformed graphene membranes},
  journal = {2D Mater.},
  volume  = {7},
  pages   = {041006},
  year    = {2020},
  doi     = {10.1088/2053-1583/aba448}
}

@article{Liu:2020,
  author  = {Liu, H. and Sun, J. and Song, C. and Huang, H. and Liu, F. and Meng, S.},
  title   = {Fermionic Analogue of High Temperature {Hawking} Radiation in Black Phosphorus},
  journal = {Chin. Phys. Lett.},
  volume  = {37},
  pages   = {067101},
  year    = {2020},
  doi     = {10.1088/0256-307X/37/6/067101}
}

@article{Garay:1999sk,
  author  = {Garay, L. J. and Anglin, J. R. and Cirac, J. I. and Zoller, P.},
  title   = {Black holes in {Bose-Einstein} condensates},
  journal = {Phys. Rev. Lett.},
  volume  = {85},
  pages   = {4643--4647},
  year    = {2000},
  doi     = {10.1103/PhysRevLett.85.4643}
}

@article{Barcelo:2001ca,
  author  = {Barcel\'o, C. and Liberati, S. and Visser, M.},
  title   = {Towards the observation of {Hawking} radiation in {Bose-Einstein} condensates},
  journal = {Int. J. Mod. Phys. A},
  volume  = {18},
  pages   = {3735},
  year    = {2003},
  doi     = {10.1142/S0217751X0301615X}
}

@article{Fedichev:2003id,
  author  = {Fedichev, P. O. and Fischer, U. R.},
  title   = {{Gibbons-Hawking} effect in the sonic de {Sitter} space-time of an expanding {Bose-Einstein}-condensed gas},
  journal = {Phys. Rev. Lett.},
  volume  = {91},
  pages   = {240407},
  year    = {2003},
  doi     = {10.1103/PhysRevLett.91.240407}
}

@article{Visser:2004zs,
  author  = {Visser, M. and Weinfurtner, S.},
  title   = {Massive {Klein-Gordon} equation from a {BEC}-based analogue spacetime},
  journal = {Phys. Rev. D},
  volume  = {72},
  pages   = {044020},
  year    = {2005},
  doi     = {10.1103/PhysRevD.72.044020}
}

@article{Volovik:2002ci,
  author  = {Volovik, G. E.},
  title   = {Black hole horizon and metric singularity at the brane separating two sliding superfluids},
  journal = {JETP Lett.},
  volume  = {76},
  pages   = {240--244},
  year    = {2002},
  note    = {[Pisma Zh. Eksp. Teor. Fiz. \textbf{76}, 296 (2002)]},
  doi     = {10.1134/1.1520613}
}

@article{Jacobson:1998ms,
  author  = {Jacobson, T. and Volovik, G. E.},
  title   = {Event horizons and ergoregions in $^{3}${He}},
  journal = {Phys. Rev. D},
  volume  = {58},
  pages   = {064021},
  year    = {1998},
  doi     = {10.1103/PhysRevD.58.064021}
}

@article{Ge:2010eu,
  author  = {Ge, X.-H. and Sin, S.-J.},
  title   = {Acoustic black holes for relativistic fluids},
  journal = {JHEP},
  volume  = {06},
  pages   = {087},
  year    = {2010},
  doi     = {10.1007/JHEP06(2010)087}
}

@article{Anacleto:2010cr,
  author  = {Anacleto, M. A. and Brito, F. A. and Passos, E.},
  title   = {Acoustic Black Holes from {Abelian Higgs} Model with {Lorentz} Symmetry Breaking},
  journal = {Phys. Lett. B},
  volume  = {694},
  pages   = {149--157},
  year    = {2010},
  doi     = {10.1016/j.physletb.2010.09.045}
}

@article{Anacleto:2011bv,
  author  = {Anacleto, M. A. and Brito, F. A. and Passos, E.},
  title   = {Supersonic Velocities in Noncommutative Acoustic Black Holes},
  journal = {Phys. Rev. D},
  volume  = {85},
  pages   = {025013},
  year    = {2012},
  doi     = {10.1103/PhysRevD.85.025013}
}

@article{Ge:2010wx,
  author  = {Ge, X.-H. and Wu, S.-F. and Wang, Y. and Yang, G.-H. and Shen, Y.-G.},
  title   = {Acoustic black holes from supercurrent tunneling},
  journal = {Int. J. Mod. Phys. D},
  volume  = {21},
  pages   = {1250038},
  year    = {2012},
  doi     = {10.1142/S0218271812500381}
}

@article{Giovanazzi:2004zv,
  author  = {Giovanazzi, S.},
  title   = {{Hawking} radiation in sonic black holes},
  journal = {Phys. Rev. Lett.},
  volume  = {94},
  pages   = {061302},
  year    = {2005},
  doi     = {10.1103/PhysRevLett.94.061302}
}

@article{Yu:2017bnv,
  author  = {Yu, C. and Sun, J.-R.},
  title   = {Note on acoustic black holes from black {D3}-brane},
  journal = {Int. J. Mod. Phys. D},
  volume  = {28},
  number  = {07},
  pages   = {1950095},
  year    = {2019},
  doi     = {10.1142/S0218271819500950}
}

@article{Liao:2019,
  author  = {Liao, L. and van der Wurff, E. C. I. and van Oosten, D. and Stoof, H. T. C.},
  title   = {Proposal for an analog {Schwarzschild} black hole in condensates of light},
  journal = {Phys. Rev. A},
  volume  = {99},
  pages   = {023850},
  year    = {2019},
  doi     = {10.1103/PhysRevA.99.023850}
}

@article{Volovik:2016kid,
  author  = {Volovik, G. E.},
  title   = {Black hole and {Hawking} radiation by type-{II} {Weyl} fermions},
  journal = {JETP Lett.},
  volume  = {104},
  pages   = {645--648},
  year    = {2016},
  doi     = {10.1134/S0021364016210050}
}

@article{Drori:2018ivu,
  author  = {Drori, J. and Rosenberg, Y. and Bermudez, D. and Silberberg, Y. and Leonhardt, U.},
  title   = {Observation of Stimulated {Hawking} Radiation in an Optical Analogue},
  journal = {Phys. Rev. Lett.},
  volume  = {122},
  pages   = {010404},
  year    = {2019},
  doi     = {10.1103/PhysRevLett.122.010404}
}

@article{CohenCobos:2024,
  author  = {Cohen-Cobos, D. and Sanders, K. and DeGroot, L. and Guarnera, H. and Leary, C. and Lindner, J. F. and Manz, N.},
  title   = {Chemistry does general relativity: reaction-diffusion waves can model gravitational lensing},
  journal = {Front. Phys.},
  volume  = {11},
  pages   = {1315966},
  year    = {2024},
  doi     = {10.3389/fphy.2023.1315966}
}

@article{Lahav:2009wx,
  author  = {Lahav, O. and Itah, A. and Blumkin, A. and Gordon, C. and Steinhauer, J.},
  title   = {Realization of a sonic black hole analogue in a {Bose-Einstein} condensate},
  journal = {Phys. Rev. Lett.},
  volume  = {105},
  pages   = {240401},
  year    = {2010},
  doi     = {10.1103/PhysRevLett.105.240401}
}

@article{MunozdeNova:2018fxv,
  author  = {Mu\~noz de Nova, J. R. and Golubkov, K. and Kolobov, V. I. and Steinhauer, J.},
  title   = {Observation of thermal {Hawking} radiation and its temperature in an analogue black hole},
  journal = {Nature},
  volume  = {569},
  pages   = {688--691},
  year    = {2019},
  doi     = {10.1038/s41586-019-1241-0}
}

@article{Kolobov:2019qfs,
  author  = {Kolobov, V. I. and Golubkov, K. and Mu\~noz de Nova, J. R. and Steinhauer, J.},
  title   = {Observation of stationary spontaneous {Hawking} radiation and the time evolution of an analogue black hole},
  journal = {Nature Phys.},
  volume  = {17},
  pages   = {362--367},
  year    = {2021},
  doi     = {10.1038/s41567-020-01076-0}
}

@article{Nguyen:2015,
  author  = {Nguyen, H. S. and Gerace, D. and Carusotto, I. and Sanvitto, D. and Galopin, E. and Lema\^{\i}tre, A. and Sagnes, I. and Bloch, J. and Amo, A.},
  title   = {Acoustic Black Hole in a Stationary Hydrodynamic Flow of Microcavity Polaritons},
  journal = {Phys. Rev. Lett.},
  volume  = {114},
  pages   = {036402},
  year    = {2015},
  doi     = {10.1103/PhysRevLett.114.036402}
}

@article{Rousseaux:2007is,
  author  = {Rousseaux, G. and Mathis, C. and Ma\"{\i}ssa, P. and Philbin, T. G. and Leonhardt, U.},
  title   = {Observation of negative-frequency waves in a water tank: a classical analogue to the {Hawking} effect?},
  journal = {New J. Phys.},
  volume  = {10},
  pages   = {053015},
  year    = {2008},
  doi     = {10.1088/1367-2630/10/5/053015}
}

@article{Ge:2019our,
  author  = {Ge, X.-H. and Nakahara, M. and Sin, S.-J. and Tian, Y. and Wu, S.-F.},
  title   = {Acoustic black holes in curved spacetime and the emergence of analogue {Minkowski} spacetime},
  journal = {Phys. Rev. D},
  volume  = {99},
  number  = {10},
  pages   = {104047},
  year    = {2019},
  doi     = {10.1103/PhysRevD.99.104047}
}

@article{Gross:1961,
  author  = {Gross, E. P.},
  title   = {Structure of a quantized vortex in boson systems},
  journal = {Nuovo Cim.},
  volume  = {20},
  pages   = {454--477},
  year    = {1961},
  doi     = {10.1007/BF02731494}
}

@article{Pitaevskii:1961,
  author  = {Pitaevskii, L. P.},
  title   = {Vortex lines in an imperfect {Bose} gas},
  journal = {Sov. Phys. JETP},
  volume  = {13},
  pages   = {451},
  year    = {1961}
}

@article{Anacleto:2023,
  author  = {Anacleto, M. A. and Brito, F. A. and Passos, E.},
  title   = {Modified metrics of acoustic black holes: A review},
  journal = {Phys. Sci. Biophys. J.},
  volume  = {7},
  pages   = {000245},
  year    = {2023},
  eprint  = {2306.03077},
  archivePrefix = {arXiv},
  doi     = {10.23880/psbj-16000245}
}

@article{Guo:2020blq,
  author  = {Guo, H. and Liu, H. and Kuang, X.-M. and Wang, B.},
  title   = {Acoustic black hole in {Schwarzschild} spacetime: quasi-normal modes, analogous {Hawking} radiation and shadows},
  journal = {Phys. Rev. D},
  volume  = {102},
  pages   = {124019},
  year    = {2020},
  doi     = {10.1103/PhysRevD.102.124019}
}

@article{Ling:2021vgk,
  author  = {Ling, R. and Guo, H. and Liu, H. and Kuang, X.-M. and Wang, B.},
  title   = {Shadow and near-horizon characteristics of the acoustic charged black hole in curved spacetime},
  journal = {Phys. Rev. D},
  volume  = {104},
  number  = {10},
  pages   = {104003},
  year    = {2021},
  doi     = {10.1103/PhysRevD.104.104003}
}

@article{Vieira:2021ozg,
  author  = {Vieira, H. S. and Destounis, K. and Kokkotas, K. D.},
  title   = {Slowly-rotating curved acoustic black holes: Quasinormal modes, {Hawking-Unruh} radiation, and quasibound states},
  journal = {Phys. Rev. D},
  volume  = {105},
  number  = {4},
  pages   = {045015},
  year    = {2022},
  doi     = {10.1103/PhysRevD.105.045015}
}

@article{Pal:2022,
  author  = {Pal, K. and Pal, K. and Sarkar, T.},
  title   = {Analogue Metric in a Black-Bounce Background},
  journal = {Universe},
  volume  = {8},
  number  = {4},
  pages   = {197},
  year    = {2022},
  doi     = {10.3390/universe8040197}
}

@article{Wang:2020,
  author  = {Wang, Q.-B. and Ge, X.-H.},
  title   = {Geometry outside of acoustic black holes in (2+1)-dimensional spacetime},
  journal = {Phys. Rev. D},
  volume  = {102},
  number  = {10},
  pages   = {104009},
  year    = {2020},
  doi     = {10.1103/PhysRevD.102.104009}
}

@article{Vieira:2021xqw,
  author  = {Vieira, H. S. and Kokkotas, K. D.},
  title   = {Quasibound states of {Schwarzschild} acoustic black holes},
  journal = {Phys. Rev. D},
  volume  = {104},
  number  = {2},
  pages   = {024035},
  year    = {2021},
  doi     = {10.1103/PhysRevD.104.024035}
}

@article{Qiao:2023,
  author  = {Qiao, C.-K. and Zhou, M.},
  title   = {The gravitational bending of acoustic {Schwarzschild} black hole},
  journal = {Eur. Phys. J. C},
  volume  = {83},
  number  = {4},
  pages   = {271},
  year    = {2023},
  doi     = {10.1140/epjc/s10052-023-11376-3}
}

@article{Ditta:2023,
  author  = {Ditta, A. and Xia, T. and Yasir, M.},
  title   = {Particle motion and lensing with plasma of acoustic {Schwarzschild} black hole},
  journal = {Int. J. Mod. Phys. A},
  volume  = {38},
  number  = {06n07},
  pages   = {2350041},
  year    = {2023},
  doi     = {10.1142/S0217751X23500410}
}

@article{Kanzi:2023,
  author  = {Kanzi, S. and Sakall{\i}, \.{I}.},
  title   = {Fermionic Greybody Factors in {Schwarzschild} Acoustic Black Holes},
  journal = {Universe},
  volume  = {9},
  number  = {2},
  pages   = {108},
  year    = {2023},
  doi     = {10.3390/universe9020108}
}

@article{Molla:2023,
  author  = {Molla, N. U. and Debnath, U.},
  title   = {Gravitational Lensing of Acoustic Charged Black Holes},
  journal = {Astrophys. J.},
  volume  = {947},
  number  = {1},
  pages   = {14},
  year    = {2023},
  doi     = {10.3847/1538-4357/acb6f2}
}

@article{Santos:2025sun,
    author = "Santos, Luis C. N. and Vieira, H. S. and da Silva, Franciele M. and Bezerra, V. B.",
    title = "{The sound of quintessence: analogue Kiselev acoustic black holes}",
    journal = "Eur. Phys. J. C",
    volume = "85",
    number = "9",
    pages = "1036",
    year = "2025",
     doi = "10.1140/epjc/s10052-025-14789-4"
}

@article{Cheng:2025bnj,
    author = "Cheng, Yu-Ye and Sun, Jia-Rui",
    title = "{Island of an acoustic black hole in Schwarzschild spacetime}",
    journal = "Phys. Rev. D",
    volume = "113",
    number = "6",
    pages = "064030",
    year = "2026",
    doi = "10.1103/k1gn-zbz2"
}

@article{Hui:2026tsn,
    author = "Hui, Zhong-Yi and Cheng, Yu-Ye and Sun, Jia-Rui",
    title = "{Acoustic black hole in hayward spacetime: shadow, quasinormal modes and analogue Hawking radiation*}",
    journal = "Chin. Phys. C",
    volume = "50",
    number = "8",
    pages = "085110",
    year = "2026",
    doi = "10.1088/1674-1137/ae7282"
}

@article{Singh:2024qfw,
    author = "Singh, Balbeer and Padhi, Nibedita and Nayak, Rashmi R.",
    title = "{Circular orbits and chaos bound in slow-rotating curved acoustic black holes}",
    journal = "Eur. Phys. J. C",
    volume = "85",
    number = "5",
    pages = "570",
    year = "2025",
    doi = "10.1140/epjc/s10052-025-14311-w"
}

@article{Mukherjee:2025gmr,
    author = "Mukherjee, Puja and Debnath, Ujjal and Saha, Pameli",
    title = "{Study of mass accretion of fluids flow near the horizon of charged acoustic black hole}",
    journal = "Eur. Phys. J. C",
    volume = "85",
    number = "3",
    pages = "308",
    year = "2025",
    doi = "10.1140/epjc/s10052-025-14015-1"
}

@article{Lekbich:2025yni,
    author = "Lekbich, H. and El Boukili, A. and Chacha, M. and Mansour, N. and Ouadoudi, N. and Ezzaki, I. and Benami, A.",
    title = "{On the acoustic accelerating Schwarzschild black hole: Solutions, thermodynamics and stability}",
    journal = "Mod. Phys. Lett. A",
    volume = "40",
    number = "23",
    pages = "2550081",
    year = "2025",
    doi = "10.1142/S0217732325500816"
}

@article{AyonBeato:1998ub,
  author  = {Ay\'on-Beato, E. and Garc\'{\i}a, A.},
  title   = {Regular black hole in general relativity coupled to nonlinear electrodynamics},
  journal = {Phys. Rev. Lett.},
  volume  = {80},
  pages   = {5056--5059},
  year    = {1998},
  doi     = {10.1103/PhysRevLett.80.5056}
}

@article{Bronnikov:2000vy,
  author  = {Bronnikov, K. A.},
  title   = {Regular magnetic black holes and monopoles from nonlinear electrodynamics},
  journal = {Phys. Rev. D},
  volume  = {63},
  pages   = {044005},
  year    = {2001},
  doi     = {10.1103/PhysRevD.63.044005}
}

@article{Salazar:1987,
  author  = {Salazar, I. H. and Garc\'{\i}a, A. and Pleba\'nski, J.},
  title   = {Duality Rotations and Type {D} Solutions to {Einstein} Equations With Nonlinear Electromagnetic Sources},
  journal = {J. Math. Phys.},
  volume  = {28},
  pages   = {2171--2181},
  year    = {1987},
  doi     = {10.1063/1.527430}
}

@misc{Bronnikov:2022ofk,
  author  = {Bronnikov, K. A.},
  title   = {Regular black holes sourced by nonlinear electrodynamics},
  year    = {2022},
  eprint  = {2211.00743},
  archivePrefix = {arXiv},
  primaryClass  = {gr-qc}
}

@article{Lan:2023cvz,
  author  = {Lan, C. and Yang, H. and Guo, Y. and Miao, Y.-G.},
  title   = {Regular Black Holes: A Short Topic Review},
  journal = {Int. J. Theor. Phys.},
  volume  = {62},
  number  = {9},
  pages   = {202},
  year    = {2023},
  doi     = {10.1007/s10773-023-05454-1}
}

@article{Canate:2023,
  author  = {Ca\~nate, P. and Perez Bergliaffa, S. E.},
  title   = {Transforming singular black holes into regular black holes sourced by nonlinear electrodynamics},
  journal = {Annals Phys.},
  volume  = {454},
  pages   = {169358},
  year    = {2023},
  doi     = {10.1016/j.aop.2023.169358}
}

@article{AyonBeato:1999rg,
  author  = {Ay\'on-Beato, E. and Garc\'{\i}a, A.},
  title   = {New regular black hole solution from nonlinear electrodynamics},
  journal = {Phys. Lett. B},
  volume  = {464},
  pages   = {25},
  year    = {1999},
  doi     = {10.1016/S0370-2693(99)01038-2}
}

@article{Dymnikova:2004zc,
  author  = {Dymnikova, I.},
  title   = {Regular electrically charged structures in nonlinear electrodynamics coupled to general relativity},
  journal = {Class. Quant. Grav.},
  volume  = {21},
  pages   = {4417--4429},
  year    = {2004},
  doi     = {10.1088/0264-9381/21/18/009}
}

@article{Balart:2014jia,
  author  = {Balart, L. and Vagenas, E. C.},
  title   = {Regular black hole metrics and the weak energy condition},
  journal = {Phys. Lett. B},
  volume  = {730},
  pages   = {14--17},
  year    = {2014},
  doi     = {10.1016/j.physletb.2014.01.024}
}

@article{Balart:2014cga,
  author  = {Balart, L. and Vagenas, E. C.},
  title   = {Regular black holes with a nonlinear electrodynamics source},
  journal = {Phys. Rev. D},
  volume  = {90},
  number  = {12},
  pages   = {124045},
  year    = {2014},
  doi     = {10.1103/PhysRevD.90.124045}
}

@article{Culetu:2015,
  author  = {Culetu, H.},
  title   = {On a regular charged black hole with a nonlinear electric source},
  journal = {Int. J. Theor. Phys.},
  volume  = {54},
  number  = {8},
  pages   = {2855--2863},
  year    = {2015},
  doi     = {10.1007/s10773-015-2521-6}
}

@article{Rodrigues:2017,
  author  = {Rodrigues, M. E. and Junior, E. L. B. and de Sousa Silva, M. V.},
  title   = {Using dominant and weak energy conditions for build new classes of regular black holes},
  journal = {JCAP},
  volume  = {02},
  pages   = {059},
  year    = {2018},
  doi     = {10.1088/1475-7516/2018/02/059}
}

@article{Sajadi:2021,
  author  = {Sajadi, S. N. and Jahani Poshteh, M. B. and Hendi, S. H.},
  title   = {Instability of regular electric black hole},
  journal = {Nucl. Phys. B},
  volume  = {972},
  pages   = {115567},
  year    = {2021},
  doi     = {10.1016/j.nuclphysb.2021.115567}
}

@article{Asl:2021,
  author  = {Asl, B. B. and Hendi, S. H. and Sajadi, S. N.},
  title   = {Complexity conjecture of regular electric black holes},
  journal = {Phys. Rev. D},
  volume  = {104},
  number  = {10},
  pages   = {104034},
  year    = {2021},
  doi     = {10.1103/PhysRevD.104.104034}
}

@inproceedings{Bardeen:1968,
  author    = {Bardeen, J. M.},
  title     = {Non-singular general-relativistic gravitational collapse},
  booktitle = {Proceedings of the International Conference GR5},
  address   = {Tbilisi, U.S.S.R.},
  pages     = {174},
  year      = {1968}
}

@article{AyonBeato:2000zs,
  author  = {Ay\'on-Beato, E. and Garc\'{\i}a, A.},
  title   = {The {Bardeen} model as a nonlinear magnetic monopole},
  journal = {Phys. Lett. B},
  volume  = {493},
  pages   = {149--152},
  year    = {2000},
  doi     = {10.1016/S0370-2693(00)01125-4}
}

@book{Hawking:1973uf,
  author    = {Hawking, S. W. and Ellis, G. F. R.},
  title     = {The Large Scale Structure of Space-Time},
  publisher = {Cambridge University Press},
  year      = {2023},
  doi       = {10.1017/9781009253161}
}

@article{Maeda:2018hqu,
  author  = {Maeda, H. and Martinez, C.},
  title   = {Energy conditions in arbitrary dimensions},
  journal = {PTEP},
  volume  = {2020},
  number  = {4},
  pages   = {043E02},
  year    = {2020},
  doi     = {10.1093/ptep/ptaa009}
}

@article{Maeda:2021jdc,
  author  = {Maeda, H.},
  title   = {Quest for realistic non-singular black-hole geometries: regular-center type},
  journal = {JHEP},
  volume  = {11},
  pages   = {108},
  year    = {2022},
  doi     = {10.1007/JHEP11(2022)108}
}

@article{Frolov:2016pav,
  author  = {Frolov, V. P.},
  title   = {Notes on nonsingular models of black holes},
  journal = {Phys. Rev. D},
  volume  = {94},
  number  = {10},
  pages   = {104056},
  year    = {2016},
  doi     = {10.1103/PhysRevD.94.104056}
}

@article{Sebastiani:2022,
  author  = {Sebastiani, L. and Zerbini, S.},
  title   = {Some Remarks on Non-Singular Spherically Symmetric Space-Times},
  journal = {Astronomy},
  volume  = {1},
  number  = {2},
  pages   = {99--125},
  year    = {2022},
  doi     = {10.3390/astronomy1020010}
}

@article{Lan:2023,
  author  = {Lan, C. and Miao, Y.-G. and Zang, Y.-X.},
  title   = {Regular black holes with improved energy conditions and their analogues in fluids},
  journal = {Chin. Phys. C},
  volume  = {47},
  number  = {5},
  pages   = {052001},
  year    = {2023},
  doi     = {10.1088/1674-1137/acc1cd}
}

@article{Toshmatov:2017kmw,
  author  = {Toshmatov, B. and Bambi, C. and Ahmedov, B. and Abdujabbarov, A. and Stuchl\'{\i}k, Z.},
  title   = {Energy conditions of non-singular black hole spacetimes in conformal gravity},
  journal = {Eur. Phys. J. C},
  volume  = {77},
  number  = {8},
  pages   = {542},
  year    = {2017},
  doi     = {10.1140/epjc/s10052-017-5112-2}
}

@article{Rahmatov:2026,
  author  = {Rahmatov, B. and Murodov, S. and Umarov, O. and Zaripov, O. and Jabborov, A. and Karshiboev, S.},
  title   = {Thermodynamic Phase Structure and Geodesic {QPOs} of the {Ay\'on-Beato--Garc\'{\i}a} Regular Black Hole},
  journal = {Annals Phys.},
  volume  = {494},
  pages   = {170619},
  year    = {2026},
  doi     = {10.1016/j.aop.2026.170619}
}

@article{Shahzad:2024,
  author  = {Shahzad, M. R. and Abbas, G. and Zhu, T. and Ali, R. H. and Ashraf, A.},
  title   = {Phase Transitions and Thermal Properties of the Charged Acoustic Black Hole},
  journal = {Phys. Dark Univ.},
  volume  = {46},
  pages   = {101694},
  year    = {2024},
  doi     = {10.1016/j.dark.2024.101694}
}

@article{Lekbich:2025a,
  author  = {Lekbich, H. and El Boukili, A. and Chacha, M. and Mansour, N. and Ouadoudi, N. and Ezzaki, I. and Benami, A.},
  title   = {On the Acoustic Accelerating {Schwarzschild} Black Hole: Solutions, Thermodynamics and Stability},
  journal = {Mod. Phys. Lett. A},
  volume  = {40},
  pages   = {2550081},
  year    = {2025},
  doi     = {10.1142/S0217732325500816}
}

@article{Lekbich:2025b,
  author  = {Lekbich, H. and El Boukili, A. and Mansour, N. and Chacha, M. and Ouadoudi, N. and Ezzaki, I. and Benami, A.},
  title   = {Acoustic Black Hole in Noncommutative Space: Solutions and Thermodynamical Analysis},
  journal = {Int. J. Mod. Phys. D},
  volume  = {34},
  pages   = {2550031},
  year    = {2025},
  doi     = {10.1142/S0218271825500312}
}

@article{Quevedo:2023,
  author  = {Quevedo, H. and Quevedo, M. N.},
  title   = {Unified Representation of Homogeneous and Quasi-Homogeneous Systems in Geometrothermodynamics},
  journal = {Phys. Lett. B},
  volume  = {838},
  pages   = {137678},
  year    = {2023},
  doi     = {10.1016/j.physletb.2023.137678}
}

@article{RomeroFigueroa:2026a,
  author  = {Romero-Figueroa, C. E. and Villanueva, J. R.},
  title   = {Dark-Sector Effects on the Phase Structure of Nonlinear Magnetic {AdS} Black Holes},
  journal = {Phys. Dark Univ.},
  volume  = {54},
  pages   = {102472},
  year    = {2026},
  doi     = {10.1016/j.dark.2026.102472}
}

@article{Bardeen:1973gs,
  author  = {Bardeen, J. M. and Carter, B. and Hawking, S. W.},
  title   = {The four laws of black hole mechanics},
  journal = {Commun. Math. Phys.},
  volume  = {31},
  pages   = {161--170},
  year    = {1973},
  doi     = {10.1007/BF01645742}
}

@article{Hayward:1997jp,
  author  = {Hayward, S. A.},
  title   = {Unified first law of black hole dynamics and relativistic thermodynamics},
  journal = {Class. Quant. Grav.},
  volume  = {15},
  pages   = {3147--3162},
  year    = {1998},
  doi     = {10.1088/0264-9381/15/10/017}
}

@article{Quevedo:2006xk,
  author  = {Quevedo, H.},
  title   = {Geometrothermodynamics},
  journal = {J. Math. Phys.},
  volume  = {48},
  pages   = {013506},
  year    = {2007},
  doi     = {10.1063/1.2409524}
}

@article{Ladino:2024,
  author  = {Ladino, J. M. and Romero-Figueroa, C. E. and Quevedo, H.},
  title   = {Phase transitions, shadows, and microstructure of {Reissner--Nordstr\"om--Anti-de-Sitter} black holes from a geometrothermodynamic perspective},
  journal = {Nucl. Phys. B},
  volume  = {1009},
  pages   = {116734},
  year    = {2024},
  doi     = {10.1016/j.nuclphysb.2024.116734}
}

@article{Ladino:2026,
  author  = {Ladino, J. M. and Romero-Figueroa, C. E. and Quevedo, H.},
  title   = {Probing black hole thermodynamics and microstructure via the shadow of {Sagittarius A}$^{\ast}$},
  journal = {Eur. Phys. J. C},
  volume  = {86},
  pages   = {748},
  year    = {2026},
  doi     = {10.1140/epjc/s10052-026-16014-2}
}

@article{Ladino:2025,
  author  = {Ladino, J. M. and Romero-Figueroa, C. E. and Quevedo, H.},
  title   = {Phase transitions, shadows, and microstructure of {Kerr--Anti-de Sitter} black holes from geometrothermodynamics},
  journal = {Nucl. Phys. B},
  volume  = {1018},
  pages   = {117031},
  year    = {2025},
  doi     = {10.1016/j.nuclphysb.2025.117031}
}

@article{Quevedo:2026review,
  author  = {Quevedo, H. and Ladino, J. M. and Romero-Figueroa, C. E. and Zaldivar, S. A.},
  title   = {Geometrothermodynamics of Black Hole Shadows: A Review},
  journal = {Entropy},
  volume  = {28},
  number  = {11},
  pages   = {1284},
  year    = {2026},
  doi     = {10.3390/e28111284}
}

@article{Ahmed:2026,
  author  = {Ahmed, F. and Romero-Figueroa, C. E. and Quevedo, H.},
  title   = {Shadow and thermodynamics of deformed {Schwarzschild--AdS} black hole with a cloud of strings embedded in perfect fluid dark matter},
  journal = {Phys. Dark Univ.},
  volume  = {53},
  pages   = {102377},
  year    = {2026},
  doi     = {10.1016/j.dark.2026.102377}
}

@article{RomeroFigueroa:2026b,
  author  = {Romero-Figueroa, C. E. and Quevedo, H.},
  title   = {Quasi-homogeneous thermodynamics and microscopic structure of a quantum-corrected {FLRW} universe},
  journal = {Nucl. Phys. B},
  volume  = {1029},
  pages   = {117529},
  year    = {2026},
  doi     = {10.1016/j.nuclphysb.2026.117529}
}

@article{Lan:2022,
  author  = {Lan, C. and Miao, Y.-G. and Zang, Y.-X.},
  title   = {Acoustic regular black hole in fluid and its similarity and diversity to a conformally related black hole},
  journal = {Eur. Phys. J. C},
  volume  = {82},
  pages   = {231},
  year    = {2022},
  doi     = {10.1140/epjc/s10052-022-10200-8}
}

@article{Canate:2021,
  author  = {Ca\~nate, P. and Sultana, J. and Kazanas, D.},
  title   = {Gravitational analog of the canonical acoustic black hole in {Einstein-scalar-Gauss-Bonnet} theory},
  journal = {Class. Quant. Grav.},
  volume  = {38},
  pages   = {125002},
  year    = {2021},
  doi     = {10.1088/1361-6382/abf97f}
}

@article{Wei:2022dzw,
  author  = {Wei, S.-W. and Liu, Y.-X. and Mann, R. B.},
  title   = {Black hole solutions as topological thermodynamic defects},
  journal = {Phys. Rev. Lett.},
  volume  = {129},
  pages   = {191101},
  year    = {2022},
  doi     = {10.1103/PhysRevLett.129.191101}
}

@article{Wei:2021vdx,
  author  = {Wei, S.-W. and Liu, Y.-X.},
  title   = {Topology of black hole thermodynamics},
  journal = {Phys. Rev. D},
  volume  = {105},
  pages   = {104003},
  year    = {2022},
  doi     = {10.1103/PhysRevD.105.104003}
}

@article{Duan:1979ucg,
  author  = {Duan, Y.-S. and Ge, M.-L.},
  title   = {{SU(2)} gauge theory and electrodynamics of {N} moving magnetic monopoles},
  journal = {Sci. Sin.},
  volume  = {9},
  pages   = {1072},
  year    = {1979}
}

@techreport{Duan:1984ws,
  author      = {Duan, Y.-S.},
  title       = {The structure of the topological current},
  institution = {SLAC},
  number      = {SLAC-PUB-3301},
  year        = {1984}
}

@article{Wei:2024gfz,
  author  = {Wei, S.-W. and Liu, Y.-X. and Mann, R. B.},
  title   = {Universal topological classifications of black hole thermodynamics},
  journal = {Phys. Rev. D},
  volume  = {110},
  pages   = {L081501},
  year    = {2024},
  doi     = {10.1103/PhysRevD.110.L081501}
}

@article{Wu:2022whe,
  author  = {Wu, D.},
  title   = {Topological classes of rotating black holes},
  journal = {Phys. Rev. D},
  volume  = {107},
  pages   = {024024},
  year    = {2023},
  doi     = {10.1103/PhysRevD.107.024024}
}

@article{Wu:2024asq,
  author  = {Wu, D. and Liu, W. and Wu, S.-Q. and Mann, R. B.},
  title   = {Novel topological classes in black hole thermodynamics},
  journal = {Phys. Rev. D},
  volume  = {111},
  pages   = {L061501},
  year    = {2025},
  doi     = {10.1103/PhysRevD.111.L061501}
}

@article{Wang:2024zlq,
  author  = {Wang, S.-W. and Wu, S.-P. and Wei, S.-W.},
  title   = {Are regular black holes from pure gravity classified within the same thermodynamical topology?},
  journal = {Phys. Lett. B},
  volume  = {864},
  pages   = {139402},
  year    = {2025},
  doi     = {10.1016/j.physletb.2025.139402}
}

@article{York:1986it,
  author  = {York, Jr., J. W.},
  title   = {Black hole thermodynamics and the {Euclidean} {Einstein} action},
  journal = {Phys. Rev. D},
  volume  = {33},
  pages   = {2092},
  year    = {1986},
  doi     = {10.1103/PhysRevD.33.2092}
}

@article{Ma:2014qma,
  author  = {Ma, M.-S. and Zhao, R.},
  title   = {Corrected form of the first law of thermodynamics for regular black holes},
  journal = {Class. Quant. Grav.},
  volume  = {31},
  pages   = {245014},
  year    = {2014},
  doi     = {10.1088/0264-9381/31/24/245014}
}

\end{document}